\documentclass[11pt]{article}
\usepackage{amsmath,amsfonts,amssymb,amsthm,bbm,bm}
\usepackage{natbib,enumerate}

\makeatletter
\providecommand{\doi}[1]{}
\renewcommand{\doi}[1]{\@ifnextchar.{\@gobble}{}}
\makeatother

\usepackage{booktabs}
\usepackage[prependcaption,colorinlistoftodos,textsize=small]{todonotes}
\usepackage{algorithm}
\usepackage{algpseudocode}
\usepackage{tikz}
\usetikzlibrary{positioning, arrows.meta, backgrounds, calc}

\usepackage{geometry}
\usepackage{hyperref}
\usepackage{amsmath,amsthm,amssymb,marvosym,enumitem,makeidx,hyperref,graphicx,xcolor,enumerate,soul,verbatim}
\renewcommand{\le}{\leqslant}  
\renewcommand{\ge}{\geqslant}  

\newcommand{\bigO}{O}

\newcommand{\littleO}{o}

\newcommand{\norm}[1]{\left\lVert #1 \right\rVert}

\newcommand{\indistribution}{\rightsquigarrow}

\def\*#1{\mathbf{#1}} 
\def\set#1{\left\{ {#1} \right\}} 

\def\bG{{\mathbb G}}
\def\bQ{{\mathbb Q}}

\def\bR{{\mathbb R}}
\def\bE{{\mathbb E}}
\def\bP{{\mathbb P}}

\def\sE{{\mathcal E}}
\def\sF{{\mathcal F}}

\def\sH{{\mathcal H}}

\def\sK{{\mathcal K}}
\def\sL{{\mathcal L}}

\def\sO{{\mathcal O}}
\def\sP{{\mathcal P}}
\def\sQ{{\mathcal Q}}
\def\sR{{\mathcal R}}
\def\sS{{\mathcal S}}
\def\sT{{\mathcal T}}
\def\sU{{\mathcal U}}

\def\sX{{\mathcal X}}

\def\Var{\mathrm{Var}}
\def\Cov{\mathrm{Cov}}

\newtheoremstyle{breakstyle}
  {\topsep}   
  {\topsep}   
  {\itshape}  
  {}          
  {\bfseries} 
  {.}         
  {\newline}  
  {}          

\theoremstyle{breakstyle}
\newtheorem{theorem}{Theorem}[section]
\newtheorem{corollary}[theorem]{Corollary}
\newtheorem{lemma}[theorem]{Lemma}
\newtheorem{proposition}[theorem]{Proposition}

\newtheoremstyle{breakremark}
  {.5\topsep} {.5\topsep} 
  {\normalfont}           
  {}                      
  {\itshape}              
  {.}                     
  {\newline}              
  {}
\theoremstyle{breakremark}
\newtheorem{remark}{Remark}[section]

\newtheorem{definition}{Definition}[section]
\newtheorem{assumption}{Assumption}[section]
\newtheorem{exmp}{Example}[section]

\def\vp{{\varphi}}

\def\Pstar{{\bP}_0}
\def\Pk{{\Bar{\bP}_{0,k-1}}}
\def\Pkcon{{\bP_{0,k \mid k-1}}}
\def\Pkr{{\Bar{\bP}_{0,k(r)-1}}}
\def\Pkrcon{{\bP_{0,k(r) \mid k(r)-1}}}
\def\Qkrj{{\bQ^{(r)}_0}}
\def\Qk{{\Bar{\bQ}^{(r)}_{0,k(r)-1}}}
\def\Qkcon{{\bQ^{(r)}_{0,k(r)\mid k(r)-1}}}

\def\sPkcon{{\sP_{k\mid k-1}}}

\def\sPkconG{{\sO_{k\mid k-1}^{\betak}}}
\def\sQkrj{{\sQ^{(r)}}}
\def\sQk{{\Bar{\sQ}^{(r)}_{k(r)-1}}}
\def\sQkcon{{\sQ^{(r)}_{k(r)\mid k(r)-1}}}
\def\sQkcong{{\Tilde{\sO}_{k(r)\mid k(r)-1}^{\betakr}}}

\def\skcon{{s_{0,k \mid k-1}}}
\def\skrj{{\Bar{s}^{(r)}_{0,k-1}}}
\def\skrjcon{{s^{(r)}_{0,k \mid k-1}}}
\def\gkr{{g^{(r)}}}
\def\gkrzero{{g^{(r)}_0}}

\def\gkrj{{g^{(r)}}}
\def\gkrjzero{{g^{(r)}_0}}
\def\gkrjhat{{\hat{g}^{(r)}}}
\def\Gk{{G^{(k)}}}
\def\Gkzero{{G^{(k)}_0}}
\def\Gkrzero{{G^{(k,r)}_0}}
\def\Gkhat{{\hat{G}^{(k)}}}
\def\Ak{{\*A_0^{(k)}}}
\def\Bk{{\*B_0^{(k)}}}
\def\Sk{{\*S_0^{(k)}}}
\def\Bkr{{\*B_0^{(kr)}}}

\def\Sigmak{{\*\Sigma_0^{(k)}}}

\def\Omegak{{\*\Omega_0^{(k)}}}

\def\Omegakr{{\*\Omega_0^{(kr)}}}

\def\Omegakrj{{\*\Omega_0^{(r)}}}

\def\Lambdak{{\*\Lambda_0^{(k)}}}
\def\Lambdakhat{{\hat{\*\Lambda}^{(k)}}}

\def\Lambdakrhat{{\hat{\*\Lambda}^{(k(r),r)}}}
\def\Lambdakrj{{\*\Lambda_0^{(k(r),r)}}}
\def\Lambdakrjhat{{\hat{\*\Lambda}^{(k(r),r)}}}
\def\lambdakrj{{\lambda_0^{(r)}}}
\def\lambdakrjhat{{\hat{\lambda}^{(r)}}}
\def\Lambdaknonzero{{\*\Lambda^{(k)}}}

\def\Lambdakrjnonzero{{\*\Lambda^{(k,r)}}}

\def\betakr{{\beta^{(r)}}}
\def\betakrzero{{\beta^{(r)}_0}}
\def\betak{{B^{(k)}}}
\def\betakzero{{B_0^{(k)}}}
\def\betakhat{{\hat{B}^{(k)}}}
\def\betakrhat{{\hat{\beta}^{(r)}}}

\def\etak{{E^{(k)}}}
\def\etakzero{{E_0^{(k)}}}
\def\etakhat{{\hat{E}^{(k)}}}
\def\etakrj{{\eta^{(r)}}}

\def\etakrjzero{{\eta_0^{(r)}}}

\def\etakrjhat{{\hat{\eta}^{(r)}}}
\def\xbar{{\Bar{X}}}
\def\lxbar{{\Bar{x}}}
\def\lpzero{{\sL^2_{p,0}}}

\def\tanPkcon{{\sT_{\Pkcon}\left(\sPkcon\right)}}
\def\tanQkcon{{\sT_{\Qkcon}\left(\sQkcon\right)}}
\def\tanQk{{\sT_{\Qk}\left(\sQk\right)}}
\def\Target{{\text{T}}}
\def\Source{{\text{S}_{r}}}

\def\Qnkrj{{\bQ^{(r)}_{n_r}}}
\def\Gnkrj{{\bG^{(r)}_{n_r}}}

\title{Efficient borrowing from external data under exchangeability of conditional functionals}

\author{Zichun Xu\footnote{Department of Biostatistics, University of Washington},  \; Ali Shojaie$^{* \dagger }$, \; Daniela Witten\footnote{Department of Statistics, University of Washington} $^*$}

\begin{document}
\maketitle

\begin{abstract}
We study estimation and inference for a finite-dimensional parameter by borrowing information from  multiple heterogeneous data sources. Prior work in external borrowing requires that the source distributions align with the target distribution via shared conditional distributions or shared finite-dimensional parameters. However, these alignment conditions can be restrictive when heterogeneity across sources is more complex. In this work, we study efficient estimation when the target and source distributions share selected functionals of their conditional distributions, such as a conditional mean or conditional variance. Within this framework, we derive the semiparametric efficiency bound and characterize the efficiency gain attainable by borrowing from heterogeneous sources. We also provide a general construction of efficient estimators that incorporates all available data and accommodates flexible machine learning methods for nuisance estimation. We illustrate the theory in a variety of examples, including a causal effect estimation problem in which auxiliary outcomes enable more robust borrowing from multiple heterogeneous sources. We evaluate the finite-sample performance of the proposed estimator through numerical experiments and apply it to survey data to examine the association between statin use and fasting plasma glucose.
\end{abstract}


\section{Introduction}
\label{sec:intro}
The increasing availability of data across scientific studies has motivated the development of statistical methods for \emph{external borrowing}, which leverage external data sources to improve inference for parameters of a target population. For example, early-phase randomized controlled trials (RCTs) often have limited sample sizes, whereas external data from historical trials, external control cohorts, and observational studies may comprise substantially larger samples and can augment the information provided by the target RCT. Such data, however, are generally heterogeneous: their distributions may differ from that of the target population because of differences in enrollment criteria or data-collection mechanisms. Naively pooling the target and source data can therefore introduce bias and invalidate statistical inference.

In this paper, we introduce a flexible framework for external borrowing that can improve the efficiency of inference for a target parameter while accommodating potential heterogeneity between the target and source distributions. The key condition underlying our approach is \emph{conditional functional exchangeability}: selected functionals of a relevant conditional distribution, such as the conditional mean, are shared between the target and source populations. 

\subsection{Motivating case study}
\label{subsec:motivating_case}
The scientific motivation for our framework arises from the use of auxiliary outcomes in clinical research. It will be explored in detail in Section~\ref{sec:exmp}, and here we present only a brief overview. In many clinical studies, the primary outcome may be costly or slow to ascertain, requiring lengthy follow-up or specialized measurement protocols. By contrast, \emph{auxiliary outcomes} may be available earlier or at substantially lower cost \citep{prentice1989surrogate, fleming2012biomarkers}. We use the term ``auxiliary outcome" broadly to refer to any variable that is informative about the primary outcome. Examples include secondary clinical endpoints that provide complementary measures of efficacy, and machine-learning predictions of the primary outcome.

Formally, let $X=(U,A,S,Y)$ denote the observed data vector, where $U$ represents baseline covariates, $A$ the intervention, $S$ an auxiliary outcome, and $Y$ the primary outcome. The target study is typically a RCT or a well-designed observational study in which $Y$ is measured but the sample size is limited. Our estimand is the average treatment effect (ATE) of $A$ on $Y$ in the target population. To improve statistical efficiency, we consider borrowing information from the following two source datasets:
\begin{enumerate}
    \item[(S1)] 
    \emph{Studies measuring only the auxiliary outcome.} This source contains complete observations of $(U,A,S)$ but lacks $Y$, typically because collecting the primary outcome is difficult or costly. Examples include additional participants from the same cohort as the target study for whom $Y$ is unavailable, and external studies that measure the same auxiliary outcome but use a different primary endpoint. We allow for source--target differences in features such as the marginal distribution of $U$ and the treatment-assignment mechanism by imposing exchangeability only on the conditional mean of $S$ given $(U,A)$. Specifically, we assume that the conditional mean function $\bE[S\mid U=u,A=a]$, as a function of $(u,a)$, is shared across the target population and the S1 source population. This condition requires stability only of the conditional mean relationship between $S$ and $(U,A)$; other features of the target and source distribution may differ.
    \item[(S2)] \emph{Studies that measure both the primary and auxiliary outcome.} This source contains complete observations of $(U,A,S,Y)$ but may differ substantially from the target study. Examples include observational data subject to unmeasured confounding or historical data collected under different regimes. To borrow from such sources without introducing bias, we exploit the potentially stable conditional relationship between the primary and auxiliary outcomes. Specifically, we assume exchangeability of the conditional mean of $Y$ given $(U,A,S)$, so that $\bE[Y\mid U=u,A=a,S=s]$,  as a function of $(u,a,s)$, is shared across the target population and the S2 source population. This condition may be scientifically plausible when the conditional relationship between the auxiliary and primary outcomes is governed primarily by biological or physiological mechanisms that remain stable across study designs and populations.  
\end{enumerate}
Figure~\ref{fig:illustration} illustrates the ideas in this section. We will explore this case study in Section~\ref{sec:exmp}.

\subsection{Related literature}
Borrowing external data to improve statistical inference is not a recent idea. For example, semi-supervised learning can be viewed as the simplest form of external borrowing, in which the source consists of a single unlabeled dataset and there is no covariate shift \citep{zhang2019semi, azriel2022semi, angelopoulos2023prediction, xu2025unified, testa2025semiparametric, zou2026generalized}. In recent years, a more general framework known as \emph{data fusion} has become increasingly popular \citep{li2023efficient,qiu2024efficient,graham2024towards,li2025data}. Compared to the setting of external data borrowing considered in this paper where the entirety of $X$ is observed for the target data, data fusion considers a more general setting where $X$ for the target data is not directly available. Instead, different source distributions align with the target distribution through \emph{exchangeable conditional distributions}, which together enable the identification of the target distribution or the target parameter. Therefore, existing data fusion methods can be directly applied to borrow from external data. However, these methods requires that some conditional distributions are exactly or approximately transportable between the target and source distributions. In practice, this is usually difficult to justify scientifically, and is much stronger than the assumptions made in this paper. For example, in Section~\ref{subsec:motivating_case}, an alternative assumption commonly needed for data fusion for source data in category (S1) is that the entire conditional distribution of the auxiliary outcome conditional on the intervention and baseline covariates aligns with that of the target. Compared to conditional mean exchangeability required for our method, conditional distributional exchangeability is generally much stronger, because it additionally requires source invariance of conditional dispersion, skewness, tail behaviors and other distributional features. 

Another line of literature considers external borrowing under exchangeability of \emph{finite-dimensional functionals}. A common setup in this direction is to assume a linear model for both the target and source data, where the coefficients corresponding to a subset of the covariates, or a transformation of those coefficients, are shared across studies \citep{taylor2023data, choi2024robust}. Similar ideas of external borrowing through shared parameters of parametric models have also been extensively investigated from a Bayesian perspective \citep{hobbs2012commensurate, schmidli2014robust, ibrahim2015power, kaizer2018bayesian}. More recently, \cite{hu2022semiparametric} relaxed the parametric assumption and considered borrowing under the exchangeability of general finite-dimensional, pathwise differentiable functionals. We instead allow the exchangeable parameters to be functionals of the conditional distributions; hence they are infinite-dimensional. Extension to the infinite-dimensional setting poses technical difficulties, as pointwise evaluations of a conditional functional at fixed conditioning values need not be pathwise differentiable when the conditioning variables are continuous. Further, even when the conditional functional is pathwise differentiable as a Banach-valued parameter \citep{bickel1993efficient, luedtke2024one}, this condition alone is not sufficient to characterize the tangent space under conditional functional exchangeability. Section~\ref{sec:efficiency} gives sufficient conditions for the exchangeable conditional functionals under which we derive the efficiency bound. Our results thus incorporate finite-dimensional exchangeable functionals as a special case, and more importantly, enables researchers to formulate more flexible and scientifically plausible assumptions for external borrowing. For example, in Section~\ref{subsec:motivating_case}, for source data in the category (S2),  an exchangeability assumption on the conditional mean of the primary outcome conditional on the auxiliary outcome is more plausible than an exchangeable assumption on the marginal mean of the primary outcome. The former exploits the potentially stable conditional relationship between the primary and auxiliary outcomes, whereas the latter can be sensitive to differences in population composition and study design.

Finally, \cite{li2023improving} and follow-up work \citep{valancius2024causal, gao2025improving, karlsson2025robust} consider improving treatment effect estimation in a target RCT by borrowing from external controls under exchangeability of the conditional mean in the control arm. This line of work is closest to ours because it studies external borrowing under the exchangeability of a particular conditional functional. The argument in \cite{li2023improving} exploits the linearity of the conditional mean and does not directly extend to nonlinear conditional functionals. To our knowledge, we are the first to develop the efficiency theory for external borrowing under general exchangeable conditional.


\subsection{Our contributions}
In this paper, we bridge the gap in the existing literature by developing a general semiparametric efficiency framework for external borrowing under the exchangeability of conditional functionals. 

We establish the semiparametric efficiency bound for a finite-dimensional target parameter when the target and source distributions share selected functionals of their conditional distributions. Our main results apply to locally nonparametric conditional models and allow a broad class of smooth, potentially nonlinear exchangeable functionals. We accommodate multiple heterogeneous source datasets, each of which may align with a different aspect of the target distribution through a different functional. We show that the efficiency bound with both the target and source data is always at least as small as the efficiency bound with only the target data, thereby characterizing the potential gains from external borrowing. We also extend the efficiency bound under a class of semiparametric restrictions on the target and source conditional models.

Building on the efficiency bound, we provide a general construction of an efficient estimator that incorporates all available data. The estimator leverages both conditional Neyman orthogonality and functional exchangeability to debias nuisance estimation, using flexible machine learning estimation of all nuisance components, including the function-valued exchangeable parameters. The estimator also applies to the setting where the proportion of observations of the target samples relative to the combined target and source samples tends to $0$.

Finally, we demonstrate the performance of our estimator through simulations and a case study that analyzes the association between current statin use and fasting plasma glucose using the National Health and Nutrition Examination Survey (NHANES) data. In the Supplement, we provide two additional examples, including one that recovers the results of \cite{li2023improving} as a special case of our general theory.

\subsection{Notations}
For a positive integer $m$, write $[m]=\set{1,\ldots,m}$. For sets (models) $\mathcal{M}$ and $\mathcal{K}$ of marginal and conditional distributions, respectively, define $\mathcal{M}\otimes\mathcal{K}=\set{M \times H:M\in\mathcal{M},\,H\in\mathcal{K}}$. At a fixed conditioning value $h$, write $H(h)$ as the conditional distribution at that fixed conditioning value, and $\mathcal{K}(h)=\{H(h):H\in\mathcal{K}\}$ as the corresponding model for $H(h)$. We write $\sL^2_d(M)$ for the space of square-integrable $\bR^d$-valued
functions under $M$, omitting the subscript when $d=1$. With a slight abuse of notation, we use $\sL^2_0(M)$ to denote the subspace of $\sL^2(M)$ consisting of functions $f$ that have mean zero under $M$. For a fixed conditioning value $h$, $\sL^2_0(H(h))$ then denotes the space of functions that are square integrable and mean-zero under $H(h)$. With $M$ fixed, $\sL^2_0(H)$ denotes the subspace of $\sL^2(MH)$ consisting of functions $f$ for which $f$ has mean zero under $H(h)$ for $M$-almost every $h$.

\section{Problem set-up}
\label{sec:set-up}

We start by illustrating our idea in a simplified setting. Let $X \in \sX$ denote a vector-valued random variable representing the observed data. Suppose $X$ is partitioned into $K$ blocks, $X = (X_1, \ldots, X_K)^\top$. For $k \ge 2$, write $\xbar_{k-1} = (X_1, \ldots, X_{k-1})$, and set  $\xbar_{1} = X_1$. The \emph{target data} consists of $n$ independent and identically distributed (i.i.d.) observations of $X$ from the target distribution $\Pstar \in \sP$, where $\sP$ is a statistical model for $\Pstar$. For each $k \ge 2$, let $\Pkcon(\lxbar_{k-1})$ denote the conditional distribution of $X_k$ given $\Bar{X}_{k-1} = \lxbar_{k-1}$ under $\Pstar$, and let  $\Pk$ denote the marginal distribution of $\Bar{X}_{k-1}$ under $\Pstar$. Our inferential target is a finite-dimensional, pathwise differentiable parameter $\theta_0 = \theta(\Pstar)$ with efficient influence function $\vp(x;\Pstar)$ at $\Pstar$ relative to $\sP$. Suppose that, in addition to the target data from $\Pstar$, we also observe i.i.d. samples of $\xbar_k$, for fixed $k \in [K]$, from a source distribution $\bQ_0 \in \sQ$, where $\sQ$ is a statistical model for $\bQ_0$. We refer to this as the \emph{source data}. We let $\bQ_{0, k|k-1}(\lxbar_{k-1})$ and $\Bar{\bQ}_{0,k-1}$ denote the conditional distribution of $X_k$ given $\xbar_{k-1}=\lxbar_{k-1}$ and the marginal distribution of $\xbar_{k-1}$ under $\bQ_0$, respectively. We wish to use the source data to improve upon inference on $\theta_0$ using only the target data. To account for source data heterogeneity, we allow the target and source distributions, or their associated parameters, to differ, i.e. $\Pstar \ne \bQ_0$ and $\theta(\Pstar) \neq \theta(\bQ_0)$. Instead, we make the assumption that some functionals of the conditional distributions are exchangeable between the target and source distribution. Formally, consider the space of conditional distributions of $X_k$ given $\xbar_{k-1} = \lxbar_{k-1}$. Let $\beta(\cdot)$ be a functional on this space. For any conditional distribution $\bP_{k \mid k-1}(\lxbar_{k-1})$, $\beta\left(\bP_{k \mid k-1}\right)(\lxbar_{k-1})$ is a function-valued parameter that maps $\Bar{\sX}_{k-1}$, the support of $\xbar_{k-1}$, to a Euclidean space $\bR^p$. We say that $\beta(\cdot)$ is \emph{exchangeable} between the target distribution $\Pstar$ and source distribution $\bQ_0$ if
$$\beta\left(\bQ_{0,k\mid k-1}\right)(\lxbar_{k-1}) = \beta\left(\Pkcon\right)(\lxbar_{k-1})$$
holds $\Bar{\bQ}_{0,k-1}$-almost surely. In words, although the conditional laws $\Pkcon(\lxbar_{k-1})$ and $\bQ_{0, k \mid k-1}(\lxbar_{k-1})$ may differ, applying the functional $\beta(\cdot)$ to them yields the same function of $\lxbar_{k-1}$. Our goal is to exploit the availability of such source data to improve the inference on $\theta_0$, by taking advantage of the alignment of the functional $\beta(\cdot)$.

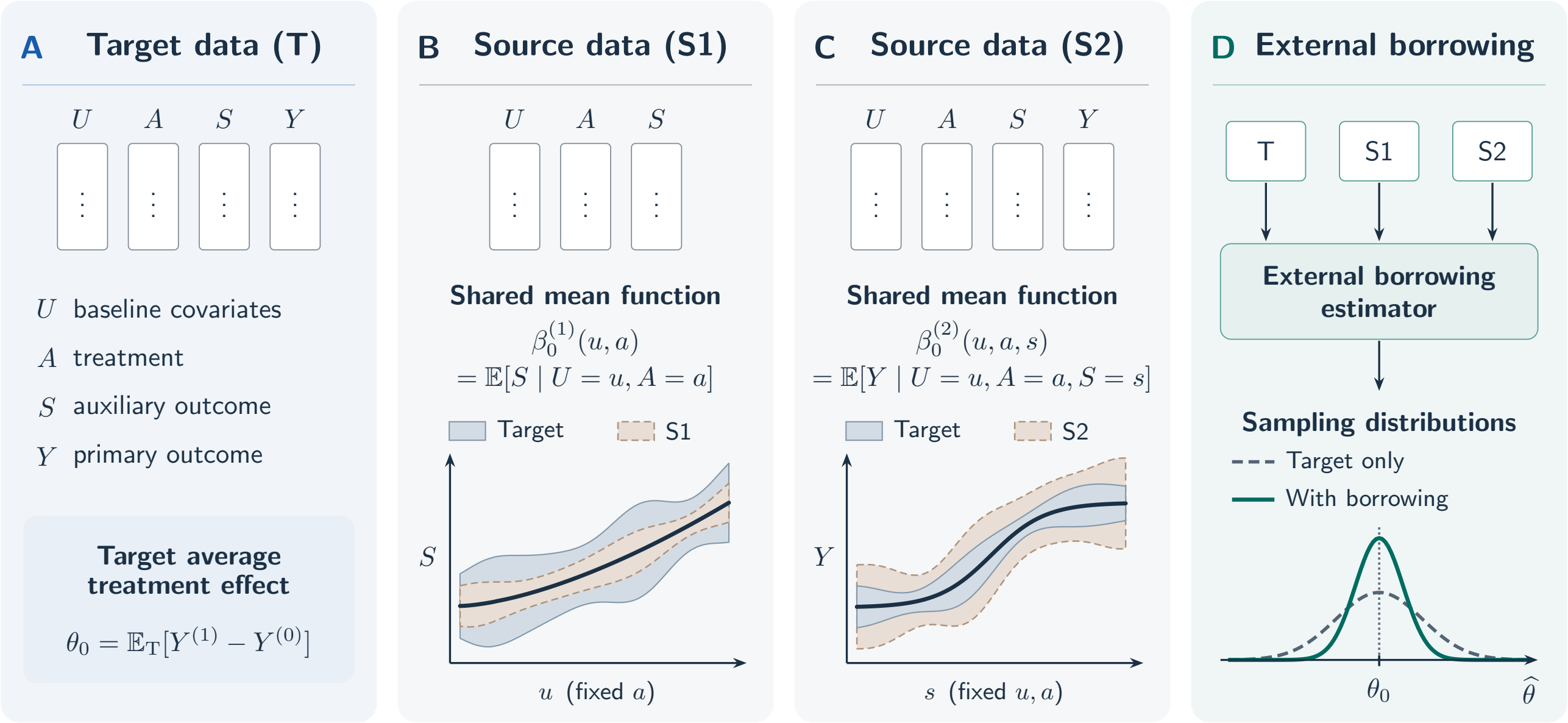
\begin{figure}[tbp]
\centering
\resizebox{\linewidth}{!}{%
\begin{tikzpicture}[
  x=1cm, y=1cm, font=\sffamily\fontsize{10}{12}\selectfont, inner sep=0pt,
  fbhead/.style={font=\sffamily\bfseries\fontsize{12}{14}\selectfont},
  fbbody/.style={font=\sffamily\fontsize{10}{12}\selectfont},
  fbsmall/.style={font=\sffamily\fontsize{9}{11}\selectfont},
  fbmatrix/.style={draw=fbInk!55,fill=white,rounded corners=1.5pt,
                   minimum width=.65cm,minimum height=1.38cm},
  fbarrow/.style={-{Stealth[length=5pt]},line width=.75pt,draw=fbInk},
  fbmean/.style={draw=fbInk,line width=1.5pt,line cap=round},
  fbtarget/.style={fill=fbTargetFill,fill opacity=.32,
                   draw=fbTargetEdge,line width=.48pt},
  fbsource/.style={fill=fbSourceFill,fill opacity=.32,
                   draw=fbSourceEdge,line width=.56pt,
                   dash pattern=on 2.6pt off 1.5pt},
  fbonly/.style={draw=fbInk!75,line width=1.25pt,
                 dash pattern=on 4pt off 2.1pt},
  fbborrow/.style={draw=fbTeal,line width=1.5pt}
]
\definecolor{fbInk}{HTML}{1B3045}
\definecolor{fbBlue}{HTML}{175DAB}
\definecolor{fbTargetEdge}{HTML}{8499AC}
\definecolor{fbSourceEdge}{HTML}{AE937B}
\definecolor{fbTargetFill}{HTML}{88A5BB}
\definecolor{fbSourceFill}{HTML}{CAA98A}
\definecolor{fbTeal}{HTML}{006C61}
\tikzset{every node/.append style={text=fbInk}}
\foreach \xpos/\letter/\heading/\tint/\accent in {
  0/A/Target data (T)/fbBlue!6/fbBlue,
  5.15/B/Source data (S1)/fbInk!4/fbInk,
  10.30/C/Source data (S2)/fbInk!4/fbInk,
  15.45/D/External borrowing/fbTeal!6/fbTeal}{
  \begin{scope}[shift={(\xpos,0)}]
    \fill[\tint,rounded corners=7pt] (-2.44,.60) rectangle (2.44,-8.76);
    \node[fbhead,anchor=west,text=\accent] at (-2.20,0) {\letter};
    \node[fbhead] at (.20,0) {\heading};
    \draw[\accent!32,line width=.5pt] (-2.16,-.49) -- (2.16,-.49);
  \end{scope}
}
\foreach \offset in {0,10.30}{
  \begin{scope}[shift={(\offset,0)}]
    \foreach \pos/\var in {-1.38/U,-.46/A,.46/S,1.38/Y}{
      \node at (\pos,-.93) {$\var$};
      \node[fbmatrix] at (\pos,-1.94) {$\vdots$};
    }
  \end{scope}
}
\foreach \pos/\var in {-.92/U,0/A,.92/S}{
  \node at ({5.15+\pos},-.93) {$\var$};
  \node[fbmatrix] at ({5.15+\pos},-1.94) {$\vdots$};
}
\foreach \yy/\var/\desc in {
  -3.39/U/baseline covariates,
  -4.03/A/treatment,
  -4.67/S/auxiliary outcome,
  -5.31/Y/primary outcome}{
  \node[fbbody] at (-1.84,\yy) {$\var$};
  \node[fbbody,anchor=west] at (-1.51,\yy) {\desc};
}
\fill[fbBlue!10,rounded corners=5pt] (-2.15,-6.08) rectangle (2.15,-8.25);
\node[fbbody,align=center] at (0,-6.78)
  {\textbf{Target average}\\[-1pt]\textbf{treatment effect}};
\node at (0,-7.72) {$\theta_0=\mathbb E_{\mathrm T}[Y^{(1)}-Y^{(0)}]$};
\def\fbFirst#1{.74+1.34*(#1)^1.55}
\def\fbSecond#1{.72+1.36/(1+exp(-10*((#1)-.5)))}
\def\fbTargetB#1{.475+.112*sin(760*(#1)-38)+.034*sin(1140*(#1)+22)}
\def\fbSourceB#1{.215+.058*sin(715*(#1)+27)+.021*cos(1050*(#1)-12)}
\def\fbTargetC#1{.215+.067*cos(755*(#1)+44)+.018*sin(1040*(#1)+25)}
\def\fbSourceC#1{.47+.107*cos(740*(#1)+18)+.039*sin(1180*(#1)-45)}
\def\fbBand#1#2{%
  \path[#1,line join=round]
    plot[domain=0:1,samples=85] ({.13+3.49*\x},{\fbcurve{\x}+(#2{\x})})
    -- plot[domain=1:0,samples=85] ({.13+3.49*\x},{\fbcurve{\x}-(#2{\x})})
    -- cycle;
}
\foreach \offset/\src/\response in {5.15/1/S,10.30/2/Y}{
  \begin{scope}[shift={(\offset,0)}]
    \node[fbbody] at (0,-3.21) {\textbf{Shared mean function}};
    \ifnum\src=1\relax
      \node at (0,-3.78) {$\beta_0^{(1)}(u,a)$};
      \node at (0,-4.31) {$=\mathbb E[S\mid U=u,A=a]$};
      \let\fbcurve\fbFirst
    \else
      \node at (0,-3.78) {$\beta_0^{(2)}(u,a,s)$};
      \node at (0,-4.31) {$=\mathbb E[Y\mid U=u,A=a,S=s]$};
      \let\fbcurve\fbSecond
    \fi
    \path[fbtarget] (-1.77,-5.10) rectangle (-1.30,-4.86);
    \node[fbsmall,anchor=west] at (-1.16,-4.98) {Target};
    \path[fbsource] (.42,-5.10) rectangle (.89,-4.86);
    \node[fbsmall,anchor=west] at (1.03,-4.98) {S\src};
    \begin{scope}[shift={(-1.76,-7.99)}]
      \draw[fbarrow] (0,0) -- (3.85,0);
      \draw[fbarrow] (0,0) -- (0,2.72);
      \node at (-.29,1.38) {$\response$};
      \ifnum\src=1\relax
        \node[fbsmall] at (1.91,-.39) {$u$\enspace (fixed $a$)};
      \else
        \node[fbsmall] at (1.91,-.39) {$s$\enspace (fixed $u,a$)};
      \fi
      \ifnum\src=1\relax
        \fbBand{fbtarget}{\fbTargetB}
        \fbBand{fill=fbInk!4,draw=none}{\fbSourceB}
        \fbBand{fbsource}{\fbSourceB}
      \else
        \fbBand{fbsource}{\fbSourceC}
        \fbBand{fill=fbInk!4,draw=none}{\fbTargetC}
        \fbBand{fbtarget}{\fbTargetC}
      \fi
      \draw[fbmean] plot[domain=0:1,samples=65]
        ({.13+3.49*\x},{\fbcurve{\x}});
    \end{scope}
  \end{scope}
}
\begin{scope}[shift={(15.45,0)}]
  \foreach \xx/\lab in {-1.47/T,0/S1,1.47/S2}{
    \node[fbbody,draw=fbTeal!68,fill=white,minimum width=1.03cm,
          minimum height=.77cm,rounded corners=2pt] at (\xx,-1.35) {\lab};
    \draw[fbarrow] (\xx,-1.76) -- (\xx,-2.52);
  }
  \node[fbbody,align=center,draw=fbTeal!65,fill=fbTeal!10,
        minimum width=4.12cm,minimum height=1.24cm,rounded corners=4pt]
        at (0,-3.17) {\textbf{External borrowing}\\\textbf{estimator}};
  \draw[fbarrow] (0,-3.81) -- (0,-4.46);
  \node[fbbody] at (0,-4.89) {\textbf{Sampling distributions}};
  \draw[fbonly] (-1.91,-5.38) -- (-1.36,-5.38);
  \node[fbsmall,anchor=west] at (-1.22,-5.38) {Target only};
  \draw[fbborrow] (-1.91,-5.87) -- (-1.36,-5.87);
  \node[fbsmall,anchor=west] at (-1.22,-5.87) {With borrowing};
  \begin{scope}[shift={(0,-7.95)}]
    \draw[fbInk!68,densely dotted,line width=.85pt] (0,0) -- (0,1.75);
    \draw[fbonly] plot[domain=-1.96:1.96,samples=101]
      (\x,{(.49/.56)*exp(-.5*(\x/.56)^2)});
    \draw[fbborrow] plot[domain=-1.96:1.96,samples=101]
      (\x,{(.49/.31)*exp(-.5*(\x/.31)^2)});
    \draw[fbarrow] (-2.06,0) -- (2.06,0);
    \draw[fbInk,thick] (0,.06) -- (0,-.08);
    \node at (0,-.39) {$\theta_0$};
    \node[anchor=east] at (2.04,-.39) {$\widehat\theta$};
  \end{scope}
\end{scope}
\end{tikzpicture}%
}
\caption{An illustration of the motivating case study of Section~\ref{subsec:motivating_case}.
The dark curves show the conditional mean functions shared by the target
and S1 (panel B) and by the target and S2 (panel C). The bands show the shared mean plus or minus one conditional
standard deviation for the target (solid boundary) and source (dashed
boundary). }
\label{fig:illustration}
\end{figure}

We now extend this simplified setting to the general case treated in the remainder of the paper. We allow multiple exchangeable functionals and multiple heterogeneous source distributions. Specifically, suppose that there are a total of $R \ge 1$ source datasets. For each $r \in [R]$, let $k(r) \in [K]$ denote the block of $X = (X_1, \ldots, X_K)^\top$ associated with the $r$th source. From this source, we observe $n_r$ i.i.d. samples of $\xbar_k$ from the source distribution $\Qkrj \in \sQkrj$, where $\sQkrj$ is a model for $\Qkrj$. The source is aligned with the target distribution $\Pstar$ through an exchangeable functional $\betakr(\cdot)$ of the conditional distribution of $X_{k(r)}$ given $\xbar_{k(r)-1}$. Thus, $r$ indexes the source dataset, and $k(r)$ identifies the conditional distribution on which the associated exchangeable functional is defined. 

For each $r \in [R]$, we use $\betakrzero:\Bar{\sX}_{k(r)-1} \to \bR^{p_{r}}$ to denote the function-valued parameter that $\betakr(\cdot)$ outputs when evaluated on $\Pkrcon\left(\lxbar_{k(r)-1}\right)$, i.e., $$\betakrzero\left(\lxbar_{k(r)-1}\right) := \betakr\left(\Pkrcon\right)\left(\lxbar_{k(r)-1}\right).$$
When $k(r) = 1$, $\beta^{(r)}(\cdot)$ is a functional of the marginal distribution of $X_1$, and $\beta_0^{(r)} = \beta^{(r)}\left(\Bar{\bP}_{0,1}\right)$ is a Euclidean-valued parameter. Formally, the exchangeability assumption can be expressed as follows.
\begin{assumption}[Exchangeability of conditional functionals]
\label{asu:exchangeable}
For each $r \in [R]$, $\betakrzero\left(\lxbar_{k(r)-1}\right)$ is both $\Pkr$- and $\Qk$-square integrable, and
\begin{equation}
\notag
\begin{aligned}
&\betakr\left(\Qkcon\right)\left(\lxbar_{k(r)-1}\right) = \betakrzero\left(\lxbar_{k(r)-1}\right), 
\end{aligned}
\end{equation}
holds $\Qk$-almost surely.
\end{assumption}
Assumption~\ref{asu:exchangeable}
is strictly weaker and more flexible compared to the exchangeable conditional distribution assumption adopted in the data fusion literature \citep{li2023efficient, qiu2024efficient, graham2024towards}. This is because exchangeability of the conditional distribution is equivalent to the exchangeability of \emph{all} functionals of the conditional distribution.   

In what follows, for each $k \in [K]$, let $\sR_k = \set{r \in [R]: k(r) = k}$ denote the set of sources that align with the target through an exchangeable functional of the conditional distribution of $X_k$ given $\xbar_{k-1}$, and let $M_k = \lvert \sR_k \rvert$. We use $\betak(\cdot)$ to denote the concatenation of exchangeable functionals $\set{\betakr(\cdot)}_{r\in \sR_k}$. Thus, $\betak(\cdot)$ collects all exchangeable functionals defined on the conditional distribution of $X_k$ given $\xbar_{k-1}$. When $\sR_k = \emptyset$ for some $k \in [K]$, then $\betak(\cdot) = 0$.

\begin{exmp}[Motivating case study]
\label{exmp:case_study}
We consider the motivating case study described in Section~\ref{subsec:motivating_case}. Throughout this section, we use the notation introduced therein. 

We partition the full data vector $X = (U,A,S,Y)$ into $K=3$ blocks with $X_1 = (U,A)$, $X_2 = S$, and $X_3 = Y$. Let $\bQ_0^{(1)}$ denote the S1 source distribution, which aligns with the target distribution via the conditional mean of $S$ given $(U,A)$. Hence, $k(1) = 2$, and
$$\beta^{(1)}_0(u,a) := \bE_{\bP_{0,2|1}}[S\mid U=u, A=a] = \bE_{\bQ^{(1)}_{0,2|1}}[S\mid U=u, A=a].$$

Let $\bQ_0^{(2)}$ denote the S2 source distribution, which aligns with the target via the conditional mean of $Y$ given $(U,A,S)$. Hence, $k(2) = 3$, and 
$$\beta^{(2)}_0(u,a,s) := \bE_{\bP_{0,3|2}}[Y\mid U=u, A=a, S=s] = \bE_{\bQ^{(2)}_{0,3|2}}[Y\mid U=u, A=a, S=s].$$

We further have that, 
\begin{equation}
\notag
\begin{aligned}
&\sR_1 = \emptyset,\quad  B^{(1)}_0 = 0, \\
&\sR_2 = \set{1},\quad B^{(2)}_0(u,a) = \beta^{(1)}_0(u,a), \\
&\sR_3 = \set{2},\quad B^{(3)}_0(u,a,s) = \beta^{(2)}_0(u,a,s).
\end{aligned}
\end{equation}
\end{exmp}

\begin{remark}[Multiple sources sharing an exchangeable functional]
For simplicity, we assume that \emph{no two sources are associated with the same exchangeable functional}. Multiple sources sharing a common conditional functional can be accommodated via an additional within-functional source index. Furthermore, multiple sources sharing an exchangeable conditional functional that is linear can be pooled into a single source whose sample size is the sum of the individual sample sizes and whose distribution is their sample-size-weighted mixture. By linearity, the pooled source retains the same conditional functional exchangeability with the target.
\end{remark}

\begin{remark}[Compatibility of target and source distributions under functional exchangeability]
The target model $\sP$, the source models $\set{\sQkrj}_{r=1}^R$, and Assumption~\ref{asu:exchangeable} jointly specify the statistical model for the full data. By restricting the admissible combinations of target and source distributions, Assumption~\ref{asu:exchangeable} implicitly imposes further restrictions on the individual target and source distributions. For example, if, for a given $\bP \in \sP$ and some $r \in [R]$, no distribution in $\sQkrj$ is compatible with $\bP$ under Assumption~\ref{asu:exchangeable}, then $\bP$ cannot arise as the target distribution under the full-data model. Likewise, a distribution in $\sQkrj$ cannot arise as the $r$th source distribution if it is not compatible with any target distribution in $\sP$.
\end{remark}

Before we introduce our main results, we make the following assumptions which are used throughout the paper. We first assume variational independence of the target model and all source models according to the partition of $X$.
\begin{assumption}[Variational independence]
\label{asu:var_indep}
\leavevmode\vspace{-\baselineskip}
\begin{enumerate}[label=(\roman*)]
    \item There exists a set of conditional models $\sPkcon$ for $k \in [K]$ such that the target model $\sP$ can be expressed as
    $$\sP = \bigotimes_{k=1}^K\sPkcon = \set{\prod_{k=1}^K\Pkcon: \Pkcon \in \sPkcon, k \in [K]}.$$
    \item For each $r \in [R]$, there exists a marginal model $\sQk$ and a conditional model $\sQkcon$ such that the source model $\sQ^{(r)}$ can be expressed as
    $$\scalebox{0.9}{$\sQ^{(r)} = \sQk \otimes \sQkcon = \set{\Qk \times \Qkcon: \Qk \in \sQk,  \Qkcon \in \sQkcon}.$}$$
\end{enumerate}
\end{assumption}
Next, we require that the exchangeable conditional functionals $\set{\betakr(\cdot)}_{r=1}^R$ are \emph{conditionally pathwise differentiable}. 
\begin{assumption}[Conditional pathwise differentiability]
\label{asu:path_diff}
\leavevmode\vspace{-\baselineskip}
\begin{enumerate}[label=(\roman*)]
    \item For each $k \in [K]$, the following holds for $\Pk$-almost surely every $\lxbar_{k-1}$: $\betak(\cdot)$ is pathwise differentiable at $\Pkcon(\lxbar_{k-1})$ relative to $\sPkcon(\lxbar_{k-1})$. Let $\Gkzero(\lxbar_{k}) := \Gk\left(x_k; \Pkcon(\lxbar_{k-1})\right)$ denote the efficient influence function of $\betak(\cdot)$ relative to $\sPkcon(\lxbar_{k-1})$ at $\Pkcon(\lxbar_{k-1})$, then $\Gkzero$ satisfies
    \begin{equation}
    \notag
    \bE_{\Pkcon}\left[\Gkzero(\xbar_k)\Gkzero(\xbar_k)^\top\mid \xbar_{k-1}=\lxbar_{k-1}\right] \succ 0.
    \end{equation} 
    \item For each $r \in [R]$, the following holds for $\Qk$-almost surely every $\lxbar_{k(r)-1}$: $\betakr(\cdot)$ is pathwise differentiable at $\Qkcon(\lxbar_{k(r)-1})$ relative to $\sQkcon(\lxbar_{k(r)-1})$. Let $\gkrjzero(\lxbar_{k(r)}) := \gkrj\left(x_{k(r)}; \Qkcon\left(\lxbar_{k(r)-1}\right)\right)$ denote the efficient influence function of $\betakr(\cdot)$ relative to $\sQkcon(\lxbar_{k(r)-1})$ at $\Qkcon(\lxbar_{k(r)-1})$, then $\gkrjzero$ satisfies
    \begin{equation}
    \notag
     \scalebox{1}{$\bE_{\Qkcon}\left[\gkrjzero(\xbar_{k(r)})\gkrjzero(\xbar_{k(r)})^\top\mid \xbar_{k(r)-1}=\lxbar_{k(r)-1}\right] \succ 0. $}  
    \end{equation}  
\end{enumerate}
\end{assumption}
Recall that, for $k(r)>1$, $\betakr(\cdot)$ is a functional of the conditional distribution of $X_{k(r)}$ given $\xbar_{k(r)-1}$.
Assumption~\ref{asu:path_diff} thus requires that $\betakr(\cdot)$ is pathwise differentiable at the target or source conditional distribution given $X_{k(r)-1} = x_{k(r)-1}$ for almost surely every $x_{k(r)-1}$. A more detailed definition of conditional pathwise differentiability can be found in Section~\ref{sec:apdx_tangent_conditional_functional} of the Supplement. For the conditional mean, it suffices for this differentiability that the conditional second moment be  bounded over the conditional model at almost-surely every conditioning value with a bound that depends on the conditioning value. Assumption~\ref{asu:path_diff} is different from requiring the pointwise evaluations of $\betakr(\cdot)$ at fixed conditioning values to be pathwise differentiable as functionals of the joint distribution, which generally fails when the conditioning variables are continuous \citep[Example~6]{hines2022demystifying}. In the following, we refer to $\Gkzero$ and $\gkrjzero$ as \emph{conditional efficient influence functions}.

Finally, we impose a mild overlap condition on the target and source marginals in terms of bounded density ratio. 
\begin{assumption}[Bounded marginal density ratios]
\label{asu:bounded_DR}
For each $r \in [R]$, $\Pkr$ and $\Qk$ are mutually absolutely continuous with Radon–Nikodym derivative $\lambdakrj\left(\lxbar_{k(r)-1}\right) := d\Pkr /d\Qk$. Further, there exists a constant $a_r \in (0,1)$ such that $\lambdakrj\left(\lxbar_{k(r)-1}\right) \in [a_r, a_r^{-1}]$,  $\Qk$-almost surely.
\end{assumption}
Assumption~\ref{asu:bounded_DR} is imposed on marginal distributions of $\xbar_{k(r)-1}$. We do not require mutual absolute continuity of the aligned conditionals $\Pkrcon$ and $\Qkcon$.

\section{Efficiency theory}
\label{sec:efficiency}
In this section, we derive the semiparametric efficiency bound of $\theta_0$ under our external borrowing setting. Under Assumption~\ref{asu:exchangeable}, the additional source data carry information about the exchangeable functionals of the conditional distributions. Intuitively, although each source distribution may differ from the target, it still encodes information about these shared functionals, which can be exploited for more efficient inference on $\theta_0$. To formalize this, we impose additional smoothness conditions on the exchangeable functionals and consider two general classes of conditional models.

First, we introduce the appropriate smoothness conditions on the exchangeable functionals. We say that a model $\Tilde{\sP}$ of $\Pstar$ is \emph{locally nonparametric} at $\Pstar$ if the tangent space relative to $\Tilde{\sP}$ at $\Pstar$ is the maximal tangent space $\sL^2_0(\Pstar)$, and $\Tilde{\sP}$ contains a bounded likelihood ratio neighborhood of $\bP_0$, i.e, 
$$\set{\bP:\norm{\frac{d\bP}{\Pstar}(x)-1}_{\infty} \le M } \subset \Tilde{\sP},$$
for some $M \in (0,\infty)$. Analogously, given the marginal distribution $\Pk$, a conditional model $\Tilde{\sP}_{k|k-1}$ is said to be \emph{locally nonparametric} at $\bP_{0,k|k-1}$ if the tangent space relative to $\set{\Pk}\otimes\set{\Tilde{\sP}_{k|k-1}}$ at $\Pk\times \bP_{0,k|k-1}$ is the maximal tangent space $\sL^2_0(\bP_{0,k|k-1})$ and
it contains all conditional distributions whose likelihood ratios relative to $\bP_{0,k|k-1}$ are uniformly close to one. We first assume that, for each $k \in [K]$ such that $\sR_k \ne \emptyset$, there exists a suitable locally nonparametric conditional model $\Tilde{\sP}_{k|k-1}$ at $\Pkcon$ that contains $\sPkcon$ and, for all $\bP_{k|k-1} \in \Tilde{\sP}_{k|k-1}$, the function-valued parameter $B^{(k)}(\bP_{k|k-1})(\lxbar_{k-1}) \in \sL^2(\Pk)$. Similarly, for each $r \in [R]$, we assume the existence of a suitable locally nonparametric conditional model $\Tilde{\sQ}^{(r)}_{k(r)|k(r)-1}$at $\Qkcon$ that contains $\sQkcon$ and, for all $\bQ^{(r)}_{k(r)|k(r)-1} \in \Tilde{\sQ}^{(r)}_{k(r)|k(r)-1}$, $\beta^{(r)}\left(\bQ^{(r)}_{k(r)|k(r)-1}\right)(\lxbar_{k-1}) \in \sL^2\left(\Qk\right)$. Each $\Tilde{\sP}_{k|k-1}$ and $\Tilde{\sQ}^{(r)}_{k(r)|k(r)-1}$ represent the ambient target and source conditional model on which the exchangeable functionals are properly defined and yield square integrable function-valued parameters. This allows us to view the exchangeable functionals $\betakr(\cdot)$ as maps onto the Hilbert space of square-integrable functions, and define \emph{$\sL^2$-pathwise differentiability} therein for the entire function-valued parameter following the general definition of pathwise differentiability for Banach-valued parameters (see \citep[Definition 5.2.1]{bickel1993efficient}, \citep[Section 2.2]{luedtke2024one}, or Section~\ref{sec:apdx_tangent_conditional_functional} of the Supplement).
\begin{assumption}[Smoothness of the exchangeable conditional functionals]
\label{asu:path_cont_diff}
\leavevmode\vspace{-\baselineskip}
\begin{enumerate}[label=(\roman*)]
    \item For each $k \in [K]$, $\betak(\cdot)$ is conditionally continuously pathwise differentiable at $\Pkcon$ relative to $\Tilde{\sP}_{k|k-1}$, $\Pk$-almost surely, and $\sL^2$-pathwise differentiable at $\Pstar$ relative to $\Pk \otimes \Tilde{\sP}_{k|k-1}$. 
    \item For each $r \in [R]$,  $\betakr(\cdot)$ is conditionally continuously pathwise differentiable at $\Qkcon$ relative to $\Tilde{\sQ}_{k|k-1}^{(r)}$, $\Qk$-almost surely, and $\sL^2$-pathwise differentiable at $\Qkrj$ relative to $\Qk \otimes \Tilde{\sQ}_{k|k-1}^{(r)}$.
\end{enumerate}
\end{assumption}
The exact definition of conditional continuous pathwise differentiability is also provided in Section~\ref{sec:apdx_tangent_conditional_functional} of the Supplement. Informally, a conditional functional is said to be \emph{conditionally continuously pathwise differentiable} almost surely, if, for almost surely every conditioning value, the conditional functional is pathwise differentiable in a neighborhood of the true conditional distribution, and its pathwise derivative as a functional of the underlying conditional distribution is continuous at the truth. For the conditional mean, it suffices for conditional continuous pathwise differentiability plus $\sL^2$-pathwise differentiability that the conditional second moment be uniformly bounded over the conditional model by a constant independent of the conditioning value at almost-surely every conditioning value. Sufficient conditions for Assumption~\ref{asu:path_cont_diff} applied to specific conditional functionals studied in our examples are provided in Sections~\ref{sec:apdx_case} and~\ref{sec:apdx_exmps} of the Supplement.

Our efficiency theory is established under the following two classes of models. 
\begin{assumption}[Relevant conditional models]
\label{asu:initial_model_class}
\leavevmode\vspace{-\baselineskip}
\begin{enumerate}[label=(\roman*)]
\item For each $k \in [K]$ such that $\sR_k \ne \emptyset$, $\sPkcon$ is either a locally nonparametric conditional model at $\Pkcon$, or 
$$\sPkcon = \set{\bP_{k|k-1}: A^{(k)}(\bP_{k|k-1})(\lxbar_{k-1}) = A^{(k)}(\Pkcon)(\lxbar_{k-1}), \Pk-\text{a.s.}},$$
where $A^{(k)}: \Tilde{\sP}_{k|k-1} \to \sL^2\left(\Pk\right)$ is conditionally continuously pathwise differentiable at $\Pkcon$ relative to $\Tilde{\sP}_{k|k-1}$ with, $\Pk$-almost surely, and $\sL^2$-pathwise differentiable at $\Pstar$ relative to $\Pk \otimes \Tilde{\sP}_{k|k-1}$. 
\item For each $r \in [R]$, $\sQkcon$ is either a locally nonparametric conditional model at $\Qkcon$, or 
$$\sQkcon = \set{\bQ^{(r)}_{k(r)|k(r)-1}: \alpha^{(r)}\left(\bQ^{(r)}_{k|k-1}\right)(\lxbar_{k-1}) = \alpha^{(r)}\left(\Qkcon\right)(\lxbar_{k-1}), \Qk-\text{a.s.}},$$
where $\alpha^{(r)}: \Tilde{\sQ}^{(r)}_{k(r)|k(r)-1} \to \sL^2\left(\Qk\right)$ is conditionally continuously pathwise differentiable at $\Qkcon$ relative to $\Tilde{\sQ}^{(r)}_{k(r)|k(r)-1}$, $\Qk$-almost surely, and $\sL^2$-pathwise differentiable at $\Qkrj$ relative to $\Qk \otimes \Tilde{\sQ}^{(r)}_{k(r)|k(r)-1}$.
\end{enumerate}
For each constraint functional $A^{(k)}$ or $\alpha^{(r)}$, its conditional efficient influence function relative to the corresponding ambient locally nonparametric model has a positive-definite conditional covariance matrix almost surely under the corresponding marginal distribution.
\end{assumption}
Hence, our efficiency bound applies when the relevant conditional models are either locally nonparametric, or constrained by smooth conditional functionals where smoothness is understood in the sense of Assumption~\ref{asu:path_cont_diff}. No assumption is imposed on the target conditional models $\set{\sPkcon}_{\sR_k = \emptyset}$ that are not associated with an exchangeable functional 
or the ource marginal models $\set{\Qk}_{r=1}^{R}$.  

We now introduce the notation used in the expression of the efficiency bound. 

Recall that, for each $k \in [K]$, $\sR_k$ is 
the set of sources that align with the target via an exchangeable functional on the conditional distribution of $X_k$ given $\xbar_{k-1}$, and $\betak(\cdot)$ denotes the concatenation of exchangeable functionals $\set{\betakr(\cdot)}_{r \in \sR_k}$; $\vp(x;\Pstar)$ is the target-only efficient influence function of $\theta(\cdot)$ at $\Pstar$ over $\sP$. Define the matrix-valued function, 
\begin{equation}
\label{eq:A_matrix}
\Ak(\lxbar_{k-1}) = \bE_{\Pstar}\left[\vp(X;\Pstar)\Gkzero\left(\xbar_k\right)^\top\mid \xbar_{k-1} = \lxbar_{k-1}\right],
\end{equation}
which is the conditional covariance between $\vp$ and $\Gkzero$ given $\xbar_{k-1} = \lxbar_{k-1}$. Further, define
\begin{equation}
\begin{aligned}
\label{eq:conditional_var}
\Sigmak(\lxbar_{k-1}) = \bE_\Pkcon\left[\Gkzero\left(\xbar_{k}\right)\Gkzero\left(\xbar_{k}\right)^\top\mid \xbar_{k-1} = \lxbar_{k-1}\right],
\end{aligned}
\end{equation}
which is the conditional variance of $\Gkzero$ given $\xbar_{k-1} = \lxbar_{k-1}$.

For each $r \in [R]$, let $\gamma_{r} = \lim_{n \to \infty} n_{r}n^{-1}$ denote the limiting sample size ratio between the $r$th source dataset and the target dataset. Define 
\begin{equation}
\begin{aligned}
\label{eq:conditional_pre}
\scalebox{1}{$\Omegakrj\left(\lxbar_{k(r)-1}\right) = \frac{\gamma_{r}}{ \lambdakrj\left(\lxbar_{k(r)-1}\right)} \bE_\Qkcon\left[\gkrjzero\left(\xbar_{k(r)}\right)\gkrjzero\left(\xbar_{k(r)}\right)^\top\mid \xbar_{k(r)-1} = \lxbar_{k(r)-1}\right]^{-1},$}
\end{aligned}
\end{equation}
which is the inverse conditional covariance matrix of $\gkrjzero$ after adjusting for the relative sample size and the marginal density ratio.

For each \(k\in[K]\), define the block-diagonal matrix-valued function
\begin{equation}
\label{eq:conditional_pre_k}
\Omegak(\lxbar_{k-1})
=
\operatorname{blockdiag}
\left\{
\*\Omega_0^{(r)}(\lxbar_{k-1})
:
r\in\sR_k
\right\}.
\end{equation}
Thus, $\Omegak(\lxbar_{k-1})$ contains one diagonal block for each source $r \in \sR_k$. 

\begin{theorem}[Semiparametric efficiency bound]
\label{thm:efficiency}
Suppose that $\gamma_{r} \in (0,\infty)$ for all $r \in [R]$. Then, under Assumptions~\ref{asu:exchangeable}--\ref{asu:bounded_DR}, \ref{asu:path_cont_diff}, and~\ref{asu:initial_model_class}, the semiparametric efficiency bound for estimating $\theta_0$ using both the target and source data is 
\begin{equation}
\label{eq:efficiency}
\Var_{\Pstar}[\vp(X;\Pstar)] - \sum_{k = 1}^K\bE_{\Pstar}\set{\Ak(\xbar_{k-1})\left[\Omegak(\xbar_{k-1})^{-1} + \Sigmak(\xbar_{k-1})\right]^{-1}\Ak(\xbar_{k-1})^\top}.
\end{equation}
\end{theorem}
The bound \eqref{eq:efficiency} is never larger than the target-only efficiency bound $\Var[\vp(X;\Pstar)]$, which motivates the construction of more efficient estimators by borrowing from the source data. The amount of efficiency gain is given by 
\begin{equation}
\label{eq:shrunk_projection}
\sum_{k=1}^K\bE_{\Pstar}\set{\Ak(\xbar_{k-1})\left[\Omegak(\xbar_{k-1})^{-1} + \Sigmak(\xbar_{k-1})\right]^{-1}\Ak(\xbar_{k-1})^\top}.    
\end{equation}
Each term in \eqref{eq:shrunk_projection} can be interpreted as a shrunken projection of $\vp$ onto the linear span of $\Gkzero$, with a shrinkage weight matrix that takes into account the heterogeneity between the source distributions and the target. To see this, notice that the projection of $\vp$ onto the linear span of $\Gkzero$ in $\sL^2(\Pkcon(\lxbar_{k-1}))$ can be written as
$$\Ak(\xbar_{k-1})\Sigmak(\xbar_{k-1})^{-1}\Gkzero(\xbar_k),$$
and its outer product in $\sL^2(\Pstar)$ is
\begin{equation}
\label{eq:projection}
\bE_{\Pstar}\left[\Ak(\xbar_{k-1})\Sigmak(\xbar_{k-1})^{-1}\Ak(\xbar_{k-1})^\top\right].    
\end{equation}
Hence, \eqref{eq:shrunk_projection} is shrunken version of \eqref{eq:projection}, with shrinkage weight matrix 
\begin{equation}
\label{eq:shrinkage_weight}
    \left[\*I_{\sum_{r \in {\sR_k}}p_{r}} + \Sigmak(\xbar_{k-1})^{-1}\Omegak(\xbar_{k-1})^{-1}\right]^{-1} \preceq \*I_{\sum_{r \in {\sR_k}}p_{r}},
\end{equation}
where $\preceq$ denotes the Loewner order. 

Further, the efficiency bound \eqref{eq:efficiency} is decreasing in each $\gamma_{r}$; thus, more source data provides more information for estimating $\theta_0$. In particular, if  $\gamma_{r} \to 0$ for all $r \in [R]$, then \eqref{eq:efficiency} converges to the target-data-only efficiency bound $\Var_\bP[\vp(X;\Pstar)]$, as expected when the source contributions become negligible. At the other extreme, when all $\gamma_{r} \to \infty$, the efficiency gain over $\Var_\bP[\vp(X;\bP)]$ converges \emph{exactly} to the sum of \eqref{eq:projection} over $k \in [K]$. We formalize this result in  Theorem~\ref{thm:efficiency_ideal} below.

\begin{remark}[Evaluating how informative a source is]
The efficiency bound \eqref{eq:efficiency} allows us to determine how much additional information a source provides for estimation of the target parameter $\theta_0$. A source is more informative, i.e., borrowing from it leads to more efficiency gain, when (i) the conditional efficient influence function of the exchangeable functional on this source is closer (in $\sL^2(\Pstar)$) to the target-only efficient influence function $\varphi$ of the target parameter; (ii) the marginal distribution of this source is close to that of the target distribution, i.e., the marginal density ratio is close to $1$; (iii) the source dataset has a large sample size relative to the target data.
\end{remark}

\begin{remark}[Comparison of \eqref{eq:efficiency} with existing data fusion literature]
The bound \eqref{eq:efficiency} is necessarily larger than the semiparametric efficiency bounds under the stronger assumption of shared conditional distributions $\Pkrcon = \Qkcon$  \citep{li2023efficient,qiu2024efficient,graham2024towards,li2025data}. This is natural given that we only  assume certain functionals of the conditionals are exchangeable, instead of the entire conditional distributions. Conversely, assuming an exchangeable conditional distribution is equivalent to assuming that \emph{all} functionals of that conditional distributions are exchangeable. 
\end{remark} 

A particularly relevant regime is when some or all source sample sizes are much larger than the target sample, i.e. when the relative sample size $\gamma_{r} = \infty$ for some or all $r \in [R]$. This is a common setting in external borrowing: for example, the size of historical or real world data is much greater than an early-phase target RCT. Such a setting is closely connected to \emph{semi-supervised learning}, where a large pool of additional unlabeled data is combined with a smaller labeled sample. However, semi-supervised learning typically assumes that the unlabeled and labeled covariate distributions are identical \citep{zhang2019semi, azriel2022semi, angelopoulos2023prediction, xu2025unified, testa2025semiparametric}. In contrast, our formulation via Assumption~\ref{asu:exchangeable} enables external borrowing in the presence of distribution shifts, as long as some summaries (the exchangeable functionals) of the two distributions coincide. 

We refer to the regime in which $\gamma_{r} = \infty$ for all $r \in [R]$, as the \emph{ideal external borrowing setting}. Intuitively, this corresponds to knowing all the source distributions $\set{\Qkrj}_{r=1}^R$. In this case, the exchangeable conditional functionals 
$\set{\betakr(\cdot)}_{r=1}^R$
become known functionals, which then constrains the target model $\sP$ and leads to efficiency gain. We formalize this result as the following theorem.
\begin{theorem}[Semiparametric efficiency bound under the ideal external borrowing setting]
\label{thm:efficiency_ideal}
Suppose that for each pair $r \in [R]$, the source distribution $\Qkrj$ is known. Then, under Assumptions~\ref{asu:exchangeable}, ~\ref{asu:var_indep}(i), ~\ref{asu:path_diff}(i),  \ref{asu:path_cont_diff}(i), and~\ref{asu:initial_model_class}(i), the semiparametric efficiency bound for estimating $\theta_0$ using the target data is
\begin{equation}
\label{eq:efficiency_ideal}
\Var_{\Pstar}[\vp(X;\Pstar)] - \sum_{k=1}^K\bE_\Pk\set{\Ak(\xbar_{k-1})\left[ \Sigmak(\xbar_{k-1}) \right]^{-1}\Ak(\xbar_{k-1})^\top}.
\end{equation}
\end{theorem} 
Therefore, when all source sample size ratios $\frac{n_r}{n}$ converge to infinity, the efficiency gain is exactly the sum of the projection outer products \eqref{eq:projection}. 

Theorem~\ref{thm:efficiency_ideal} extends a classic result in semiparametric efficiency theory involving estimation from a statistical model constrained by finite-dimensional functionals \citep[Example 3.2.3]{bickel1993efficient}. To estimate from a statistical model constrained by conditional functionals requires new technical tools and assumptions provided in Section~\ref{sec:apdx_tangent_conditional_functional} of the Supplement.

\section{Estimation}
\label{sec:estimation}
In this section, we construct efficient estimators that achieve the semiparametric efficiency bounds \eqref{eq:efficiency} and \eqref{eq:efficiency_ideal}, while allowing the nuisance components to be estimated via flexible machine learning methods. 

Designing efficient estimators in our external borrowing setting presents challenges not addressed by standard debiased machine learning \citep{chernozhukov2018double}. A natural approach to achieving efficiency would require estimating the conditional efficient influence functions $\Gkzero$ and $\gkrjzero$, defined in Assumption~\ref{asu:path_diff}, with bias vanishing faster than $n^{-1/2}$. To achieve this, the bias introduced by estimating the parameters $\betakrzero(\lxbar_{k(r)-1})$ of the exchangeable functionals must itself be $\littleO\left(n^{-1/2}\right)$. However, for $k \ge 2$, $\betakrzero(\lxbar_{k(r)-1})$ are function-valued and cannot be estimated at the parametric rate except in trivial cases. Furthermore, the first-order estimation bias of these functionals cannot be eliminated by Neyman orthogonalization, 
 because the conditional efficient influence functions $\Gkzero$ and $\gkrjzero$ are themselves defined with respect to the exchangeable functionals. To overcome these difficulties, we will leverage common structures in estimation problems and exchangeability to eliminate the first-order bias of an estimator of $\betakrzero$. 
 

In what follows, we make explicit the dependence of the conditional efficient influence functions $\Gkzero$ and $\gkrjzero$ on their underlying conditional distributions through nuisance functionals. For each $k \in [K]$, we write  $$\Gk\left(x_k; \betakzero(\lxbar_{k-1}), \etakzero(\lxbar_{k-1})\right):=\Gkzero(\lxbar_k),$$ 
where $\etakzero(
\lxbar_{k-1}
) = \etak\left(\Pkcon\right)(
\lxbar_{k-1}
)$ collects the remaining nuisance functionals on which $\Gkzero$ depends. Analogously, for each $r \in [R]$, we write $$\gkrj\left(x_{k(r)}; \betakrzero\left(\lxbar_{k(r)-1}\right), \etakrjzero\left(\lxbar_{k(r)-1}\right)\right):=\gkrjzero\left(\xbar_{k(r)}\right),$$
where $\etakrjzero\left(
\lxbar_{k(r)-1}
\right)$ plays the analogous role for the $r$th source.

We next define matrix-valued functions that appear in the estimation procedure. Recall the matrices $\Ak$ \eqref{eq:A_matrix}, $\Sigmak$ \eqref{eq:conditional_var}, $\Omegakrj$ \eqref{eq:conditional_pre}, and $\Omegak$ \eqref{eq:conditional_pre_k}, as defined in \eqref{eq:A_matrix} to \eqref{eq:conditional_pre_k}. For each $k \in [K]$, define the $\left(p \times \sum_{r\in\sR_k}p_{r}\right)$-dimensional matrix-valued function 
\begin{equation}
\label{eq:Lambda_k}
    \Lambdak(\lxbar_{k-1}) = -\Ak(\lxbar_{k-1})\left[\Omegak(\lxbar_{k-1})^{-1}+\Sigmak(\lxbar_{k-1})\right]^{-1}.
\end{equation}
Further, for each $r \in \sR_k$, we define $\*\Lambda^{(k(r),r)}_0\left(\lxbar_{k(r)-1}\right)$ to be the column block of $\Lambdak\left(\lxbar_{k(r)-1}\right)$ corresponding to the component of $\gkr$ (as a reminder,  $\gkr$ is $\bR^{p_{r}}$-valued).

We apply cross-fitting to construct the efficient estimator. Informally, we split the target dataset and each source dataset into $C$ folds. We hold out a single fold, and use the remaining  folds to estimate all unknown functions, including the exchangeable functions $\set{\betakzero}_{k=1}^K$ and $\set{\betakrzero}_{r=1}^R$, the nuisance functions $\set{\etakzero}_{k=1}^K$ and $\set{\etakrjzero}_{r=1}^R$, the marginal density ratio $\lambdakrj$, and the matrix-valued function \eqref{eq:Lambda_k}, using flexible machine learning methods. On the held-out fold, we construct an estimator that borrows source data by augmenting an efficient target-data only estimator. We then swap folds, repeat, and average across held-out folds. The procedure is summarized in Algorithm~\ref{alg:cross_fitting}, and the resulting estimator is given in \eqref{eq:est}. 

\begin{algorithm}
  \caption{Cross-fitting procedure for the external borrowing estimator}
  \label{alg:cross_fitting}
  \begin{algorithmic}[1] 
    \Require An efficient target data-only estimator $\hat{\theta}_n$ with efficient influence function $\vp(x;\Pstar)$. For simplicity, we assume that $n$ and $n_{r}$ for all $r \in [R]$, are divisible by a positive integer $C$. 
    \State Randomly partition the indices of the observations in the target dataset into $C$ folds,  $\cup_{c=1}^CI_c = [n]$, with $|I_c| = n/C$  for all $c$. Let $I_{-c} = [n] -I_c$.
    \State For each $r \in [R]$, randomly partition the indices of the $r$th dataset into $C$ folds,  $\cup_{c=1}^CI_c^{(r)} = [n_{r}]$, with  $\left\lvert I_c^{(r)} \right\rvert = n_{r}/C$ for all $c$. Let $I^{(r)}_{-c} = [n_r]-I_c^{(r)}$.
    \For{$c \in [C]$}
     \State For each $r \in [R]$, pool the observations of $\xbar_{k(r)}$
from the target training set $I_{-c}$ and the source training set
$I_{-c}^{(r)}$, and use the pooled training data
to estimate the shared conditional parameter $\betakrzero$ by
$\hat{\beta}^{(r)}_c$. For each $k \in [K]$, stack the estimates $\set{\hat{\beta}^{(r)}_c}_{r\in \sR_k}$ to obtain
$\hat{B}^{(k)}_c$.
\State For each $k \in [K]$, using only the target training observations indexed
by $I_{-c}$, estimate $\etakzero$ by $\hat{E}^{(k)}_c$ and $\Sigmak$
in \eqref{eq:conditional_var} by $\hat{\*\Sigma}^{(k)}_c$.
      \State For each $r \in [R]$, using only observations of the $r$th source with indices in $I_{-c}^{(r)}$. Estimate 
      $\etakrjzero$ as
      $\hat{\eta}^{(r)}_{c}$.
      \State Using the observations in the target dataset with indices in $I_{-c}$, and the observations in the $r$th source dataset with indices in $I_{-c}^{(r)}$, estimate $\lambdakrj$ as $\hat{\lambda}_{c}^{(r)}$, and then estimate $\Omegakrj$ following \eqref{eq:conditional_pre} as $\hat{\*\Omega}_{c}^{(r)}$.
      \State Use $\hat{\*\Sigma}^{(k)}_c$, $\set{\hat{\*\Omega}_{c}^{(r)}}_{r \in \sR_k}$ to 
      obtain $\hat{\*\Omega}_{c}^{(k)}$ and $\hat{\*\Lambda}_{c}^{(k)}$ following \eqref{eq:conditional_pre_k} and \eqref{eq:Lambda_k}, respectively.
      \State On the held-out target fold $I_c$ and the held-out source folds $I_c^{(r)}$, form the estimator
      \begin{equation}
        \notag
        \begin{aligned}
             \hat{\theta}^{\text{borrow}}_c &= \hat{\theta}_n + \frac{1}{|I_c|}\sum_{k \in [K]}\sum_{i \in I_c}\hat{\*\Lambda}^{(k)}\left(\Bar{X}_{k-1,i}\right)\Gk\left(X_{k,i};\hat{B}^{(k)}_c,\hat{E}^{(k)}_c\right) \\
         &\quad - \sum_{r=1}^R\frac{1}{|I_c^{(r)}|}\sum_{i \in I_c^{(r)}}\lambdakrjhat\left(\Bar{X}^{(r)}_{k(r)-1,i}\right)\hat{\*\Lambda}^{(k(r),r)}\left(\Bar{X}^{(r)}_{k(r)-1,i}\right)\gkrj\left(X^{(r)}_{k(r),i};\hat{\beta}^{(r)}_c,\hat{\eta}^{(r)}_c\right).
        \end{aligned}
      \end{equation}
    \EndFor
    \State \Return The final external borrowing estimator
    \begin{equation}
    \label{eq:est}
        \hat{\theta}^{\text{borrow}} = \frac{1}{C}\sum_{c =1}^C \hat{\theta}^{\text{borrow}}_c
    \end{equation}
  \end{algorithmic}
\end{algorithm}

To establish asymptotic efficiency of the estimator \eqref{eq:est}, we impose two key assumptions.

\begin{assumption} [Conditional Neyman orthogonality]
\label{asu:est_orthogonality}
\leavevmode\vspace{-\baselineskip}
\begin{enumerate}[label=(\roman*)]
    \item For each $k \in [K]$, the following holds $\Pk$-almost surely for any perturbation $E^{(k)}$,
    $$\scalebox{0.9}{$\partial_t\bE_\Pkcon\left[\Gk\left(X_k;\betakzero(\lxbar_{k-1}), \etakzero(\lxbar_{k-1}) + t\left[E^{(k)} -\etakzero(\lxbar_{k-1})\right]\right)\mid \xbar_{k-1} =  \lxbar_{k-1}\right]\Big{|}_{t = 0} = 0$}.$$
    \item For each $r \in [R]$, the following holds $\Qk$-almost surely for any perturbation $\eta^{(r)}$,
$$\scalebox{0.9}{$\partial_t\bE_{\Qkcon}\left[\gkrj\left(X_{k(r)};\betakrzero\left(\lxbar_{k(r)-1}\right), \etakrjzero\left(\lxbar_{k(r)-1}\right) + t\left[\eta^{(r)} -\etakrjzero\left(\lxbar_{k(r)-1}\right)\right]\right)\mid \xbar_{k(r)-1} =  \lxbar_{k(r)-1}\right]\Big{|}_{t = 0} = 0$}.$$
\end{enumerate}
\end{assumption}
Assumption~\ref{asu:est_orthogonality} is a conditional version of the Neyman orthogonality condition \citep{chernozhukov2018double, chernozhukov2024conditional}, which requires that the first-order conditional bias from plug-in estimation of the nuisance functions $\etakzero$ and $\etakrjzero$ vanishes. Thus, these quantities can be estimated at rates slower than $n^{-1/2}$ without compromising efficiency of the downstream estimator. Note that orthogonality is only required with respect to the nuisance components $\etakzero$ and $\etakrjzero$; by contrast, orthogonality with respect to the exchangeable functionals $\betakzero$ and $\betakrzero$ are not assumed and is typically impossible, as the conditional efficient influence functions are themselves  defined relative to these functionals. 

\begin{assumption}
\label{asu:est_derivative}
\leavevmode\vspace{-\baselineskip}
\begin{enumerate}[label=(\roman*)]
    \item For each $k \in [K]$,
$$\partial_{\beta^{(k)}}\bE_\Pkcon\left[\Gk\left(X_k;B^{(k)}, \etakzero(\lxbar_{k-1})\right)\mid \xbar_{k-1} =  \lxbar_{k-1}\right]\Big{|}_{B^{(k)} = \betakzero(\lxbar_{k-1})} = -\*I_{\sum_{r \in \sR_k}p_{r}},$$
holds $\Pk$-almost surely.
\item For each $r \in [R]$, 
$$\partial_{\beta^{(r)}}\bE_{\Qkcon}\left[\gkrj\left(X_{k(r)};\beta^{(r)}, \etakrjzero\left(\lxbar_{k(r)-1}\right)\right)\mid \xbar_{k(r)-1} =  \lxbar_{k(r)-1}\right]\Big{|}_{\beta^{(r)} = \betakrzero\left(\lxbar_{k(r)-1}\right)} = -\*I_{p_{r}},$$
holds $\Qk$-almost surely.
\end{enumerate}
\end{assumption}
Assumption~\ref{asu:est_derivative} requires that the derivative, with respect to $\betakzero$ and $\betakrzero$, of the conditional expectation of the  efficient influence functions is the negative identity matrix. This is a common structure in many estimation problems, such as standard \(M\)- and \(Z\)-estimation \citep{van2000asymptotic, stefanski2002calculus,ichimura2022influence}. This condition is used to control the bias arising from estimation of the exchangeable functions $\betakrzero$ and is satisfied by many common functionals including the conditional mean.

Under  Assumptions~\ref{asu:est_orthogonality} and~\ref{asu:est_derivative}, together with mild rate conditions on all estimators, we obtain asymptotic normality of $\hat{\theta}^{\text{borrow}}$ \eqref{eq:est} with variance given by the semiparametric efficiency bound \eqref{eq:efficiency}. In particular, all unknown components may be estimated using flexible machine learning methods such as tree-based ensembles or deep neural networks. Additional technical details, including regularity conditions and rate requirements, are provided in Section~\ref{sec:apdx_est} of the Supplement. The next theorem formalizes the efficiency of $\hat{\theta}^{\text{borrow}}$ \eqref{eq:est}. 
\begin{theorem}[Asymptotic distribution of $\hat{\theta}^{\text{borrow}}$]
\label{thm:est}
Suppose that Assumptions~\ref{asu:exchangeable}--\ref{asu:bounded_DR},  ~\ref{asu:est_orthogonality}, ~\ref{asu:est_derivative}, and the conditions stated in Section~\ref{sec:apdx_est} of the Supplement hold. Further, suppose that $\gamma_{r} \in (0,\infty]$ for all $r \in [R]$. Let $\hat{\theta}_n$ be an efficient target-data-only estimator of $\theta_0$ with efficient influence function $\vp(x;\Pstar)$. Then, 
$$\scalebox{0.9}{$\sqrt{n}\left(\hat{\theta}^{\text{borrow}}-\theta\right) \indistribution N\left(0, \Var_{\Pstar}[\vp(X;\Pstar)] - \sum_{k = 1}^K\bE_{\Pstar}\set{\Ak(\xbar_{k-1})\left[\Omegak(\xbar_{k-1})^{-1} + \Sigmak(\xbar_{k-1})\right]^{-1}\Ak(\xbar_{k-1})^\top}\right)$},$$
where the asymptotic variance equals the efficiency bound \eqref{eq:efficiency}.
\end{theorem}
Note that Theorem~\ref{thm:efficiency} requires Assumptions~\ref{asu:path_cont_diff} and~\ref{asu:initial_model_class}, which were not required for Theorem~\ref{thm:est}. If those assumptions hold, then the estimator $\hat{\theta}^{\text{borrow}}$ is efficient for $\theta_0$.  However, if those assumptions do not hold, then while Theorem~\ref{thm:est} still holds, and thus the estimator $\hat{\theta}^{\text{borrow}}$  provides efficiency gain over the target-data only estimator $\hat{\theta}_n$, it  might not be efficient; that is, there might exist an regular asymptotically linear estimator with lower asymptotic variance. 


We emphasize that Theorem~\ref{thm:est} allows for the possibility that $\gamma_{r} = \infty$: thus, $\hat{\theta}^{\text{borrow}}$ can accommodate the ideal external borrowing setting of Theorem~\ref{thm:efficiency_ideal} when some or all source samples are much larger than the target sample. 


\section{Motivating case study}
\label{sec:exmp}
We consider the motivating case study described in Section~\ref{subsec:motivating_case} and Example~\ref{exmp:case_study}. We study two additional examples in Section~\ref{sec:apdx_exmps} of the Supplement, including one that recovers the results of \cite{li2023improving}. 

Throughout this section, we use the notation introduced  in Section~\ref{subsec:motivating_case}. The target parameter is the ATE of $A$ on $Y$ in the target population, i.e., $\theta_0 = \bE_{\Pstar}[Y^1-Y^0]$, where $Y^a$ represents the potential outcome under $A=a$. Under standard causal identification assumptions,
$$
\theta_0 = \bE_{\Pstar}\left[\mu_0(U,1)-\mu_0(U,0)\right],
$$
where $\mu_0(u,a) = \bE_{\Pstar}[Y\mid U=u,A=a]$ is the conditional mean of $Y$ given $(U,A)$. Relative to a suitable nonparametric model, the efficient influence function of $\theta_0$ \citep{hahn1998role} is
\begin{equation}
\label{eq:ATE_EIF}
\vp(x;\Pstar)
=
\frac{a[y-\mu_0(u,1)]}{p_0(u)}
-
\frac{(1-a)[y-\mu_0(u,0)]}{1-p_0(u)}
+
\mu_0(u,1)-\mu_0(u,0)-\theta_0,
\end{equation}
where $p_0(u) = \bE_{\Pstar}[A\mid U=u]$ denotes the propensity score.

We assume that all relevant conditional models $\sP_{2|1}$, $\sQ_{2|1}^{(1)}$, $\sP_{3|2}$, and $\sQ_{3|2}^{(2)}$ are suitable nonparametric models. Detailed regularity conditions can be founded in Section~\ref{sec:apdx_case} of the Supplement. Then, 
the conditional efficient influence functions can be expressed as
\begin{equation}
\notag
\begin{aligned}
&G^{(2)}\left(s; B^{(2)}_0(u,a)\right) = g^{(1)}\left(s; \beta^{(1)}_0(u,a)\right) = s-\beta_0^{(1)}(u,a); \\
&G^{(3)}\left(y; B^{(3)}_0(u,a,s)\right) = g^{(2)}\left(y; \beta^{(2)}_0(u,a,s)\right) = y-\beta_0^{(2)}(u,a,s).
\end{aligned}
\end{equation}

Under $\Pstar$, let
$$\sigma^2_{0,S}(u,a) = \Var_{\bP_{0,2|1}}(S|U=u, A=a), \quad \text{and } \sigma^2_{0,SY}(u,a) = \Cov_{\Pstar}(S,Y|U=u, A=a)$$
denote the conditional variance of $S$ and the conditional covariance between $S$ and $Y$ given $(U=u,A=a)$, and let
$$\sigma^2_{0,Y}(u,a,s) = \Var_{\bP_{0,3|2}}(Y|U=u, A=a, S=s)$$
denote the conditional variance of $Y$ given $(U=u,A=a,S=s)$. Further, let 
$$r_0^{(1)}(u,a) = \frac{\Var_{\bQ^{(1)}_{0,2|1}}(S|U=u,A=a)}{\sigma^2_{0,S}(u,a)}, \quad \text{and } r_0^{(2)}(u,a,s) = \frac{\Var_{\bQ^{(2)}_{0,3|2}}(Y|U=u,A=a, S=s)}{\sigma^2_{0,Y}(u,a,s)}$$
denote the conditional variance ratio of $S$ given $(U=u,A=a)$ under $\bQ^{(1)}_{0,2|1}$ and $\bP_{0,2|1}$, and the conditional variance ratio of $Y$ given $(U=u,A=a,S=s)$ under $\bQ^{(2)}_{0,3|2}$ and $\bP_{0,3|2}$, respectively. Finally, recall the marginal density ratios 
$$\lambda_0^{(1)}(u,a) = \frac{d\Bar{\bP}_{0,1}}{d\Bar{\bQ}^{(1)}_{0,1}}(u,a), \quad \lambda_0^{(2)}(u,a,s) = \frac{d\Bar{\bP}_{0,2}}{d\Bar{\bQ}^{(2)}_{0,2}}(u,a,s).$$

Applying Theorems~\ref{thm:efficiency}, we obtain the efficiency bound by borrowing from sources S1 and S2. 
\begin{proposition}
Under the conditions in Section~\ref{sec:apdx_case} of the Supplement, the semiparametric efficiency bound for estimating $\theta_0$ using the target, S1, and S2 datasets can be expressed as
\begin{equation}
\label{eq:efficiency_case}
\begin{aligned}
&\scalebox{0.9}{$\Var_{\Pstar}[\vp(X;\Pstar)]$} \\
&\scalebox{0.9}{$\quad -
\bE_{\Pstar}\left[\left\{\frac{A}{p_0(U)^2}+\frac{1-A}{[1-p_0(U)]^2}
\right\}\left\{\frac{\sigma_{0,SY}^4(U,A)}{\sigma_{0,S}^2(U,A)\left[1+\gamma_1^{-1}r_0^{(1)}(U,A)\lambda_0^{(1)}(U,A)\right]}+\frac{\sigma_{0,Y}^2(U,A,S)}{1+\gamma_2^{-1}r_0^{(2)}(U,A,S)\lambda_0^{(2)}(U,A,S)}\right\}\right].$}
\end{aligned}
\end{equation}
\end{proposition}

Algorithm~\ref{alg:cross_fitting} provides a recipe for constructing the efficient estimator using all available target and source data. 

Additional technical details for this case study are provided in Section~\ref{sec:apdx_case} of the Supplement.

\subsection{Simulations}
\label{subsec:simu}
We evaluate the performance of the proposed estimator \eqref{eq:est} in the setting described in Section~\ref{subsec:motivating_case}. We generate one target dataset and two source datasets, one from each source category.

For the target dataset, the baseline covariates $U=(U_1,U_2)$ are drawn from a bivariate Gaussian distribution whose components have mean $0$, variance $0.5$, and correlation $0.1$. Conditional on $U$, the binary treatment indicator $A$ is drawn from a Bernoulli distribution with success probability
$$\left(1+\exp\set{-0.1U_1 + 0.1U_2 -0.1U_1^2 + 0.1U_2^2}\right)^{-1}.$$ The auxiliary outcomes $S$ is then generated conditional on $(U, A)$ according to
$$S = A\left[1 + U_1 + U_2 + 0.3U_1^2 - 0.3U_2^2 + N(0,2)\right] + (1-A)\left[-1 + U_1 - U_2 - 0.3U_1^2 + 0.3U_2^2 + N(0,1)\right],$$
where, here and throughout, $N(0,\tau^2)$ denotes an independent Gaussian noise term with mean $0$ and variance $\tau^2$. Lastly, the primary outcome $Y$ is generated conditional on $(U,A,S)$ following
$$Y = S + A\left[0.5U_1 - 0.5U_2 -0.2U_1^2+0.2U_2^2 + N(0,2)\right] + (1-A)\left[U_1-U_2+0.4U_1^2-0.4U_2^2 + N(0, 1)\right].$$
Under this data-generating process, the value of the target parameter is $\theta_0=2$.

For the (S1) source dataset, the baseline covariates $U$ are drawn from a bivariate Gaussian distribution whose components have mean $0$, variance $1$, and correlation $-0.1$. Conditional on $U$, the treatment indicator $A$ is drawn from a Bernoulli distribution with success probability
$$\left(1+\exp\set{-0.1U_1 + 0.1U_2 +0.1U_1^2 - 0.1U_2^2}\right)^{-1}.$$
The auxiliary outcome $S$ are generated conditional on $(U,A)$ according to
$$S = A\left[1 + U_1 + U_2 + 0.3U_1^2 - 0.3U_2^2 + N(0,0.45)\right] + (1-A)\left[-1 + U_1 - U_2 - 0.3U_1^2 + 0.3U_2^2 + N(0,0.25)\right],$$
By construction, the conditional mean of $S$ given $(U,A)$ is shared between the (S1) source and target distributions, whereas the corresponding conditional variances differ. Consistent with the setting described in Section~\ref{subsec:motivating_case}, the primary outcome $Y$ is not generated for the (S1) source dataset.

For the (S2) source dataset, the baseline covariates $U$ are drawn from the same distribution as in the (S1) source dataset. Conditional on $U$, the treatment indicator $A$ is drawn from a Bernoulli distribution with success probability
$$\left(1+\exp\set{0.1U_1 + 0.1U_2 +0.1U_1^2 - 0.1U_2^2}\right)^{-1}.$$
The auxiliary outcome $S$ is generated conditional on $(U,A)$ according to
$$S = A\left[- U_1 - U_2 + 0.5U_1^2 - 0.5U_2^2 + N(0,1)\right] + (1-A)\left[-U_1 + U_2 + 0.5U_1^2 - 0.5U_2^2 + N(0,2)\right],$$
and the primary outcome $Y$ is generated conditional on $(U,A,S)$ according to
$$Y = S + A\left[0.5U_1 - 0.5U_2 -0.2U_1^2+0.2U_2^2 + N(0,0.5) \right] + (1-A)\left[U_1-U_2+0.4U_1^2-0.4U_2^2 + N(0,0.25)\right].$$
By construction, the conditional mean of $Y$ given $(U,A,S)$ is shared between the (S2) source and target distributions, whereas the corresponding conditional variances differ.

We consider three variants of the proposed estimator \eqref{eq:est}: an efficient external borrowing estimator that uses only the (S1) source, one that uses only the (S2) source, and one that uses both sources.  We additionally include an oracle version of the full borrowing estimator that uses the true nuisance functions in place of their estimates. This oracle estimator asymptotically attains the semiparametric efficiency bound  for borrowing from both sources and serves as a benchmark. We compare these four estimators with the efficient target-only estimator. For all non-oracle estimators, nuisance functions, including propensity scores, conditional means, conditional variances and covariances, and density ratios, are estimated using XGBoost \citep{chen2016xgboost}, with hyperparameters selected by cross-validation. Details of the implementation and hyperparameter selection are provided in the Supplement.

We fix the target data sample size  $n = 2,000$, and set the sample sizes of the two source datasets to be equal $n_1 = n_2$. We vary the sample size ratio between the two source datasets and the target data $\frac{n_1}{n} = \frac{n_2}{n} \in \set{1,2,3,4,5}$.
All methods are evaluated based on the empirical coverage and width of 95\% Wald confidence intervals (CIs), as well as the mean squared error (MSE), averaged over $1,000$ simulation repetitions. 

\begin{table}[t]
\centering
\caption{Empirical coverage of $95\%$ confidence intervals arising from the four estimators, i.e.,  
the efficient external borrowing estimators using both sources (Full), source 
S1 only (S1), or source S2 only (S2), and the target-only efficient 
estimator (Target), across source-to-target sample-size ratios $ \frac{n_1}{n}$. Monte Carlo standard errors are reported in parentheses.}
\label{tab:coverage_by_gamma}
\begin{tabular}{@{}ccccc@{}}
\toprule
$\frac{n_1}{n} $ & Full & S1 & S2 & Target \\
\midrule
 1 & 0.927 (0.008) & 0.942 (0.007) & 0.946 (0.007) & 0.963 (0.006) \\
 2 & 0.940 (0.008) & 0.945 (0.007) & 0.948 (0.007) & 0.949 (0.007) \\
 3 & 0.934 (0.008) & 0.948 (0.007) & 0.940 (0.008) & 0.954 (0.007) \\
 4 & 0.944 (0.007) & 0.929 (0.008) & 0.937 (0.008) & 0.942 (0.007) \\
 5 & 0.931 (0.008) & 0.951 (0.007) & 0.939 (0.008) & 0.945 (0.007) \\
\bottomrule
\end{tabular}
\end{table}

\begin{figure}
    \centering
    \includegraphics[width=0.8\linewidth]{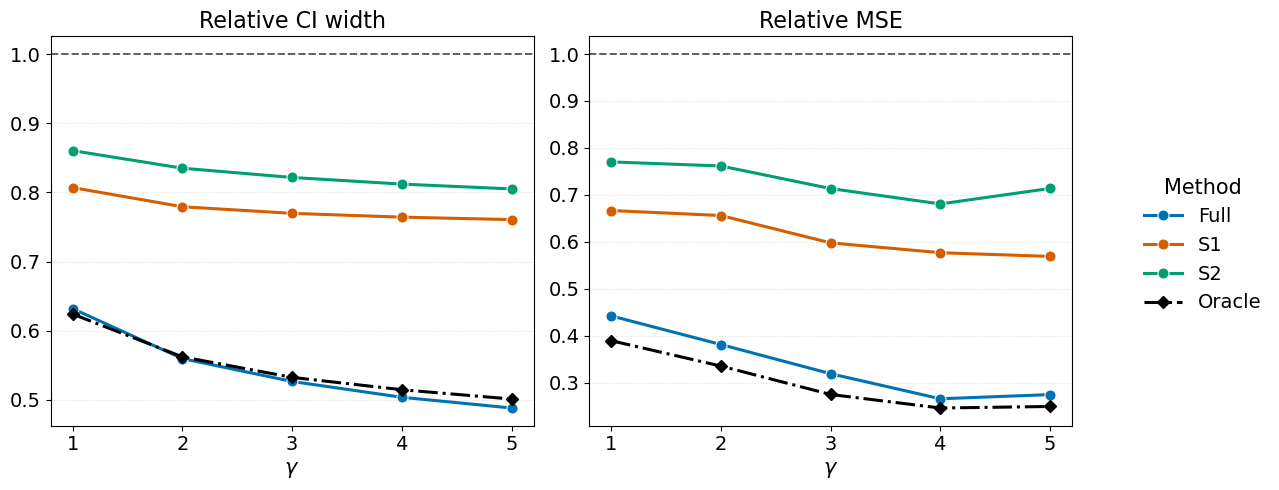}
    \caption{95\% confidence interval widths and mean squared error of the three external borrowing estimators, i.e., the efficient external borrowing estimators using both sources (Full), source S1 only (S1), and source S2 only (S2), and the oracle version of the full borrowing estimator using the true nuisance functions (Oracle), 
    relative to those of the target-only efficient estimator. The $x$-axis represents the source-to-target sample-size ratio $\frac{n_1}{n}$.}
    \label{fig:ci_mse}
\end{figure}

Table~\ref{tab:coverage_by_gamma} reports the empirical coverage probabilities. All estimators generally attain empirical coverage close to the nominal level of 0.95. Figure~\ref{fig:ci_mse} presents the relative CI widths and MSEs. The three non-oracle external borrowing estimators generally yield narrower CIs and smaller MSEs than the efficient target-only estimator. Among these three estimators, the full borrowing estimator exhibits the largest efficiency gains, with CI widths and MSEs close to those of its oracle counterpart. Moreover, the efficiency gains of all external borrowing estimators generally increase with the amount of source data. In summary, the simulation results demonstrate the potential efficiency gains from external borrowing, particularly the benefits of simultaneously leveraging different types of source datasets.

\subsection{Real data application}
\label{subsec:real_data}
Statins are first-line therapies for lowering low-density lipoprotein (LDL) cholesterol and preventing atherosclerotic cardiovascular disease \citep{blumenthal2026guideline}. Randomized trials and meta-analyses have nevertheless identified a modest, dose-dependent increase in glycaemia and the incidence of new-onset type 2 diabetes associated with statin therapy \citep{sattar2010statins,trialists2024effects}. In this section, we illustrate the proposed estimator by investigating the association between current statin use and fasting plasma glucose using data from National Health and Nutrition Examination Survey (NHANES), following the external borrowing framework described in Section~\ref{subsec:motivating_case}.

The primary outcome $Y$ in our analysis is fasting plasma glucose, which requires fasting at least 8 hours before measurement and is hence inconvenient to collect. We use haemoglobin A1c (HbA1c) as the auxiliary outcome $S$. The baseline covariates $U$ are age, body mass index (BMI), sex, and race/ethnicity. Race/ethnicity is represented using indicator variables, and age and BMI are standardized to have mean $0$ and standard deviation $1$ before nuisance estimation. The binary exposure $A$ indicates current statin use, which is ascertained from the NHANES prescription-medication files using the associated drug dictionary \citep{nchs2021prescription}.

Our target parameter is the ATE of current statin usage on fasting plasma glucose in the target population. Because statin use is not randomized, we interpret this parameter as an associational measure.

The target dataset is comprised of eligible participants from the NHANES 2017--March 2020 pre-pandemic cycle with complete measurements of fasting plasma glucose \citep{stierman2021nhanes}. The (S1) source dataset is comprised of eligible participants from the same cycle for whom HbA1c is observed but fasting plasma glucose is unavailable. The (S2) source dataset pools eligible participants from the 2009--2016 NHANES cycles with complete measurements of both fasting plasma glucose and HbA1c.

We include participants aged 20 years or older who reported either no physician diagnosis of diabetes or only borderline diabetes. We exclude participants who reported current use of insulin or oral diabetes medication, gave an indeterminate response to either medication-use question, or had prescription records indicating the use of another glucose-lowering medication. All participants are required to have complete information on age, BMI, sex, race/ethnicity, statin use, and HbA1c. After preprocessing, the target, (S1) source, and (S2) source datasets contain $3,019$, $3,462$, and $8,065$ participants, respectively.

\begin{table}
\centering
\caption{Application to NHANES data. The table displays point estimates, 95\% Wald confidence intervals, and confidence-interval widths of the four estimators:  
the efficient external borrowing estimators using both sources (Full), source 
S1 only (S1), or source S2 only (S2), and the target-only efficient 
estimator (Target). }
\label{tab:case-study-estimates}
\begin{tabular}{lccc}
\toprule
Method & Estimate & CI & CI width \\
\midrule
Full & 0.728 &  (-0.889, 2.345) & 3.234 \\
S1 & -0.015 &  (-1.990, 1.960) & 3.950 \\
S2 & 0.775 &  (-0.811, 2.361) & 3.172 \\
Target & -0.058 &  (-2.089, 1.973) & 4.062 \\
\bottomrule
\end{tabular}
\end{table}

We evaluate the same four estimators as in Section~\ref{subsec:simu}, and report their point estimates and 95\% Wald CIs. To reduce variation arising from random cross-fitting splits and stochastic nuisance estimation using XGBoost, we repeat the estimation procedure for each estimator five times and report the averages of the resulting point estimates and CIs. 

Table~\ref{tab:case-study-estimates} reports the results. The confidence intervals from all four estimators contain zero, providing no clear evidence of an association between current statin use and fasting plasma glucose after adjustment for the measured baseline covariates. Borrowing from the (S1) source alone produces essentially no efficiency gain relative to the target-only estimator. By contrast, borrowing from the (S2) source reduces the CI width by approximately 20\%. The full borrowing estimator produces a similar estimate and CI to the estimator that borrows only from (S2).

This application demonstrates the potential utility of borrowing from external source data under functional exchangeability for more precise statistical decision-making.

\section{Discussion}
We discuss two open directions motivated by the current work. 

First, although functional exchangeability is substantially more flexible than the exchangeability assumptions imposed in the existing external borrowing literature \citep{li2023efficient, graham2024towards}, it may remain difficult to justify in many applications. When functional exchangeability fails, the efficient estimator \eqref{eq:est} may be biased. Therefore, it is important to develop adaptive external borrowing procedures that retain efficiency gains when functional exchangeability holds while remaining robust to violations of this assumption. One promising approach is to use a parametric model to account for the discrepancy between the corresponding target and source functionals, thereby allowing \emph{approximate} rather than exact functional exchangeability. For example, \cite{mao2026transporting} recently adopted this approach in a related transportability setting when the target and source conditional means differ by a parametric function. Extensions of their idea to the general framework developed here would require further theoretical and methodological development. The finite-sample performance of the resulting procedures would also warrant systematic investigation.

The second direction considers data-driven selection of exchangeable components followed by valid external borrowing after selection. When several functionals are scientifically plausible candidates for external borrowing, the observed data may be used to assess which functionals are sufficiently compatible across the target and source distributions. However, using the same data both to select the exchangeable functionals and to construct the external borrowing estimator may invalidate conventional inference if the selection step is ignored. It is therefore important to develop procedures that jointly select exchangeable functionals and provide valid post-selection inference. This problem is connected to the broader literature on selective inference \citep{lee2016exact,neufeld2026inference}. To our knowledge, post-selection inference for external borrowing under functional exchangeability has not been studied in existing literature.

\section{Acknowledgment}
GPT-6 Astra and GPT-6.1 Sol were used to create Figure~\ref{fig:illustration}; assist with code writing; provide feedback on the real-data analysis; improve the clarity and grammar of the manuscript; and help identify potential mistakes in the proofs. 

The authors reviewed and verified the AI-assisted work and take full responsibility for the final figure, code, analysis, and mathematical arguments.

\bibliography{bib}

@article{li2023efficient,
  author = {Li, Sijia and Luedtke, Alex},
  title = {Efficient estimation under data fusion},
  journal = {Biometrika},
  year = {2023},
  volume = {110},
  number = {4},
  pages = {1041--1054},
  doi = {10.1093/biomet/asad007}
}

@article{li2025data,
  author = {Li, Sijia and Gilbert, Peter B. and Duan, Rui and Luedtke, Alex},
  title = {Data fusion using weakly aligned sources},
  journal = {Journal of the American Statistical Association},
  year = {2025},
  volume = {120},
  number = {552},
  pages = {2569--2579},
  doi = {10.1080/01621459.2025.2476780}
}

@article{graham2024towards,
  author = {Graham, Ellen and Carone, Marco and Rotnitzky, Andrea},
  title = {Towards a unified theory for semiparametric data fusion with individual-level data},
  journal = {The Annals of Statistics},
  year = {2026},
  volume = {54},
  number = {3},
  pages = {1398--1424},
  doi = {10.1214/25-aos2609}
}

@article{hu2022semiparametric,
  author = {Hu, Wenjie and Wang, Ruoyu and Li, Wei and Miao, Wang},
  title = {Semiparametric efficient fusion of individual data and summary statistics},
  journal = {Journal of the American Statistical Association},
  year = {2026},
  pages = {1--28},
  doi = {10.1080/01621459.2026.2659379},
  note = {Published online}
}

@article{qiu2024efficient,
  author = {Qiu, Hongxiang and Tchetgen Tchetgen, Eric and Dobriban, Edgar},
  title = {Efficient and multiply robust risk estimation under general forms of dataset shift},
  journal = {The Annals of Statistics},
  year = {2024},
  volume = {52},
  number = {4},
  pages = {1796--1824},
  doi = {10.1214/24-aos2422}
}

@article{li2023improving,
  author = {Li, Xinyu and Miao, Wang and Lu, Fang and Zhou, Xiao-Hua},
  title = {Improving efficiency of inference in clinical trials with external control data},
  journal = {Biometrics},
  year = {2023},
  volume = {79},
  number = {1},
  pages = {394--403},
  doi = {10.1111/biom.13583}
}

@article{valancius2024causal,
  author = {Valancius, Michael and Pang, Herbert and Zhu, Jiawen and Cole, Stephen R. and Jonsson Funk, Michele and Kosorok, Michael R.},
  title = {A causal inference framework for leveraging external controls in hybrid trials},
  journal = {Biometrics},
  year = {2024},
  volume = {80},
  number = {4},
  pages = {ujae095},
  doi = {10.1093/biomtc/ujae095}
}

@article{gao2025improving,
  author = {Gao, Chenyin and Yang, Shu and Shan, Mingyang and Ye, Wenyu and Lipkovich, Ilya and Faries, Douglas},
  title = {Improving randomized controlled trial analysis via data-adaptive borrowing},
  journal = {Biometrika},
  year = {2025},
  volume = {112},
  number = {2},
  pages = {asae069},
  doi = {10.1093/biomet/asae069}
}

@inproceedings{karlsson2025robust,
  author = {Karlsson, Rickard K. A. and De Bartolomeis, Piersilvio and Dahabreh, Issa and Krijthe, Jesse H.},
  title = {Robust estimation of heterogeneous treatment effects in randomized trials leveraging external data},
  booktitle = {Proceedings of the 29th International Conference on Artificial Intelligence and Statistics},
  editor = {Khan, Emtiyaz and Li, Yingzhen and Solin, Arno and Ramdas, Aaditya},
  year = {2026},
  volume = {300},
  pages = {1783--1791},
  series = {Proceedings of Machine Learning Research},
  publisher = {PMLR},
  url = {https://proceedings.mlr.press/v300/karlsson26a.html}
}

@article{zhang2019semi,
  author = {Zhang, Anru and Brown, Lawrence D. and Cai, T. Tony},
  title = {Semi-supervised inference: general theory and estimation of means},
  journal = {The Annals of Statistics},
  year = {2019},
  volume = {47},
  number = {5},
  pages = {2538--2566},
  doi = {10.1214/18-AOS1756}
}

@article{azriel2022semi,
  author = {Azriel, David and Brown, Lawrence D. and Sklar, Michael and Berk, Richard and Buja, Andreas and Zhao, Linda},
  title = {Semi-supervised linear regression},
  journal = {Journal of the American Statistical Association},
  year = {2022},
  volume = {117},
  number = {540},
  pages = {2238--2251},
  doi = {10.1080/01621459.2021.1915320}
}

@article{angelopoulos2023prediction,
  author = {Angelopoulos, Anastasios N. and Bates, Stephen and Fannjiang, Clara and Jordan, Michael I. and Zrnic, Tijana},
  title = {Prediction-powered inference},
  journal = {Science},
  year = {2023},
  volume = {382},
  number = {6671},
  pages = {669--674},
  doi = {10.1126/science.adi6000}
}

@article{xu2025unified,
  author = {Xu, Zichun and Witten, Daniela and Shojaie, Ali},
  title = {A unified framework for semi-parametrically efficient semi-supervised learning},
  journal = {Biometrika},
  year = {2026},
  archivePrefix = {arXiv},
  eprint = {2502.17741},
  url = {https://arxiv.org/abs/2502.17741},
  note = {Forthcoming}
}

@misc{testa2025semiparametric,
  author = {Testa, Lorenzo and Xu, Qi and Lei, Jing and Roeder, Kathryn},
  title = {Semiparametric semi-supervised learning for general targets under distribution shift and decaying overlap},
  year = {2025},
  doi = {10.48550/arXiv.2505.06452},
  archivePrefix = {arXiv},
  eprint = {2505.06452},
  howpublished = {arXiv preprint arXiv:2505.06452},
  url = {https://arxiv.org/abs/2505.06452}
}

@misc{zou2026generalized,
  author = {Zou, Runjia and Witten, Daniela and Williamson, Brian},
  title = {Generalized prediction-powered inference, with application to binary classifier evaluation},
  year = {2026},
  doi = {10.48550/arXiv.2602.10332},
  archivePrefix = {arXiv},
  eprint = {2602.10332},
  howpublished = {arXiv preprint arXiv:2602.10332},
  url = {https://arxiv.org/abs/2602.10332}
}

@article{hobbs2012commensurate,
  author = {Hobbs, Brian P. and Sargent, Daniel J. and Carlin, Bradley P.},
  title = {Commensurate priors for incorporating historical information in clinical trials using general and generalized linear models},
  journal = {Bayesian Analysis},
  year = {2012},
  volume = {7},
  number = {3},
  pages = {639--674},
  doi = {10.1214/12-ba722}
}

@article{schmidli2014robust,
  author = {Schmidli, Heinz and Gsteiger, Sandro and Roychoudhury, Satrajit and O'Hagan, Anthony and Spiegelhalter, David and Neuenschwander, Beat},
  title = {Robust meta-analytic-predictive priors in clinical trials with historical control information},
  journal = {Biometrics},
  year = {2014},
  volume = {70},
  number = {4},
  pages = {1023--1032},
  doi = {10.1111/biom.12242}
}

@article{ibrahim2015power,
  author = {Ibrahim, Joseph G. and Chen, Ming-Hui and Gwon, Yeongjin and Chen, Fang},
  title = {The power prior: theory and applications},
  journal = {Statistics in Medicine},
  year = {2015},
  volume = {34},
  number = {28},
  pages = {3724--3749},
  doi = {10.1002/sim.6728}
}

@article{kaizer2018bayesian,
  author = {Kaizer, Alexander M. and Koopmeiners, Joseph S. and Hobbs, Brian P.},
  title = {Bayesian hierarchical modeling based on multisource exchangeability},
  journal = {Biostatistics},
  year = {2018},
  volume = {19},
  number = {2},
  pages = {169--184},
  doi = {10.1093/biostatistics/kxx031}
}

@article{taylor2023data,
  author = {Taylor, Jeremy M. G. and Choi, Kyuseong and Han, Peisong},
  title = {Data integration: exploiting ratios of parameter estimates from a reduced external model},
  journal = {Biometrika},
  year = {2023},
  volume = {110},
  number = {1},
  pages = {119--134},
  doi = {10.1093/biomet/asac022}
}

@article{choi2024robust,
  author = {Choi, Kyuseong and Taylor, Jeremy M. G. and Han, Peisong},
  title = {Robust data integration from multiple external sources for generalized linear models with binary outcomes},
  journal = {Biometrics},
  year = {2024},
  volume = {80},
  number = {1},
  pages = {ujad005},
  doi = {10.1093/biomtc/ujad005}
}

@phdthesis{mcneney1998asymptotic,
  author = {McNeney, William Bradley},
  title = {Asymptotic efficiency in semiparametric models with non-i.i.d. data},
  year = {1998},
  school = {University of Washington},
  address = {Seattle, WA, USA},
  url = {https://search.proquest.com/openview/c1f9d5064f0c9bcb3a017ea5e1aadbb9/1?cbl=18750&diss=y&pq-origsite=gscholar}
}

@article{mcneney2000application,
  author = {McNeney, Brad and Wellner, Jon A.},
  title = {Application of convolution theorems in semiparametric models with non-i.i.d. data},
  journal = {Journal of Statistical Planning and Inference},
  year = {2000},
  volume = {91},
  number = {2},
  pages = {441--480},
  doi = {10.1016/s0378-3758(00)00193-2}
}

@article{bickel2001inference,
  author = {Bickel, Peter J. and Kwon, Jaimyoung},
  title = {Inference for semiparametric models: some questions and an answer},
  journal = {Statistica Sinica},
  year = {2001},
  volume = {11},
  number = {4},
  pages = {863--886},
  url = {https://www3.stat.sinica.edu.tw/statistica/j11n4/j11n41/j11n41.htm}
}

@misc{chernozhukov2024conditional,
  author = {Chernozhukov, Victor and Newey, Whitney K. and Syrgkanis, Vasilis},
  title = {Conditional influence functions},
  year = {2024},
  doi = {10.48550/arXiv.2412.18080},
  archivePrefix = {arXiv},
  eprint = {2412.18080},
  howpublished = {arXiv preprint arXiv:2412.18080},
  url = {https://arxiv.org/abs/2412.18080}
}

@article{chernozhukov2018double,
  author = {Chernozhukov, Victor and Chetverikov, Denis and Demirer, Mert and Duflo, Esther and Hansen, Christian and Newey, Whitney and Robins, James},
  title = {Double/debiased machine learning for treatment and structural parameters},
  journal = {The Econometrics Journal},
  year = {2018},
  volume = {21},
  number = {1},
  pages = {C1--C68},
  doi = {10.1111/ectj.12097}
}

@book{van2000asymptotic,
  author = {van der Vaart, Aad W.},
  title = {Asymptotic statistics},
  year = {2000},
  volume = {3},
  series = {Cambridge Series in Statistical and Probabilistic Mathematics},
  publisher = {Cambridge University Press},
  address = {Cambridge, UK},
  isbn = {978-0-521-78450-4},
  doi = {10.1017/cbo9780511802256}
}

@book{bickel1993efficient,
  author = {Bickel, Peter J. and Klaassen, Chris A. J. and Ritov, Ya'acov and Wellner, Jon A.},
  title = {Efficient and Adaptive Estimation for Semiparametric Models},
  year = {1993},
  series = {Johns Hopkins Series in the Mathematical Sciences},
  publisher = {Johns Hopkins University Press},
  address = {Baltimore, MD, USA}
}

@article{prentice1989surrogate,
  author = {Prentice, Ross L.},
  title = {Surrogate endpoints in clinical trials: definition and operational criteria},
  journal = {Statistics in Medicine},
  year = {1989},
  volume = {8},
  number = {4},
  pages = {431--440},
  doi = {10.1002/sim.4780080407}
}

@article{fleming2012biomarkers,
  author = {Fleming, Thomas R. and Powers, John H.},
  title = {Biomarkers and surrogate endpoints in clinical trials},
  journal = {Statistics in Medicine},
  year = {2012},
  volume = {31},
  number = {25},
  pages = {2973--2984},
  doi = {10.1002/sim.5403}
}

@article{hahn1998role,
  author = {Hahn, Jinyong},
  title = {On the role of the propensity score in efficient semiparametric estimation of average treatment effects},
  journal = {Econometrica},
  year = {1998},
  volume = {66},
  number = {2},
  pages = {315--331},
  doi = {10.2307/2998560}
}

@inproceedings{chen2016xgboost,
  author = {Chen, Tianqi and Guestrin, Carlos},
  title = {{XGBoost}: A scalable tree boosting system},
  booktitle = {Proceedings of the 22nd {ACM SIGKDD} International Conference on Knowledge Discovery and Data Mining},
  year = {2016},
  pages = {785--794},
  publisher = {Association for Computing Machinery},
  address = {New York, NY, USA},
  isbn = {978-1-4503-4232-2},
  doi = {10.1145/2939672.2939785}
}

@article{blumenthal2026guideline,
  author = {Blumenthal, Roger S. and Morris, Pamela B. and Gaudino, Mario and Johnson, Heather M. and Anderson, Timothy S. and Bittner, Vera A. and Blankstein, Ron and Brewer, LaPrincess C. and Cho, Leslie and de Ferranti, Sarah D. and Gianos, Eugenia and Gluckman, Ty J. and Gradney, Kristen F. and Isiadinso, Ijeoma and Lloyd-Jones, Donald M. and Marrs, Joel C. and Martin, Seth S. and McLain, Kellie H. and Mehta, Laxmi S. and Mora, Samia and Mulugeta, Wudeneh M. and Natarajan, Pradeep and Navar, Ann Marie and Orringer, Carl E. and Polonsky, Tamar S. and Reynolds, Harmony R. and Saseen, Joseph J. and Shapiro, Michael D. and Soffer, Daniel E. and Tynes, Sheila A. and Villavaso, Chlo{\'e} D. and Virani, Salim S. and Wilkins, John T.},
  title = {{2026 ACC/AHA/AACVPR/ABC/ACPM/ADA/AGS/APhA/ASPC/NLA/PCNA} guideline on the management of dyslipidemia},
  journal = {JACC},
  year = {2026},
  volume = {87},
  number = {19},
  pages = {2624--2757},
  doi = {10.1016/j.jacc.2025.11.016}
}

@article{sattar2010statins,
  author = {Sattar, Naveed and Preiss, David and Murray, Heather M. and Welsh, Paul and Buckley, Brendan M. and de Craen, Anton J. M. and Seshasai, Sreenivasa Rao Kondapally and McMurray, John J. and Freeman, Dilys J. and Jukema, J. Wouter and Macfarlane, Peter W. and Packard, Chris J. and Stott, David J. and Westendorp, Rudi G. and Shepherd, James and Davis, Barry R. and Pressel, Sara L. and Marchioli, Roberto and Marfisi, Rosa Maria and Maggioni, Aldo P. and Tavazzi, Luigi and Tognoni, Gianni and Kjekshus, John and Pedersen, Terje R. and Cook, Thomas J. and Gotto, Antonio M. and Clearfield, Michael B. and Downs, John R. and Nakamura, Haruo and Ohashi, Yasuo and Mizuno, Kyoichi and Ray, Kausik K. and Ford, Ian},
  title = {Statins and risk of incident diabetes: a collaborative meta-analysis of randomised statin trials},
  journal = {The Lancet},
  year = {2010},
  volume = {375},
  number = {9716},
  pages = {735--742},
  doi = {10.1016/s0140-6736(09)61965-6}
}

@article{trialists2024effects,
  author = {{Cholesterol Treatment Trialists' (CTT) Collaboration}},
  title = {Effects of statin therapy on diagnoses of new-onset diabetes and worsening glycaemia in large-scale randomised blinded statin trials: an individual participant data meta-analysis},
  journal = {The Lancet Diabetes \& Endocrinology},
  year = {2024},
  volume = {12},
  number = {5},
  pages = {306--319},
  doi = {10.1016/s2213-8587(24)00040-8}
}

@techreport{stierman2021nhanes,
  author = {Stierman, Bryan and Afful, Joseph and Carroll, Margaret D. and Chen, Te-Ching and Davy, Orlando and Fink, Steven and Fryar, Cheryl D. and Gu, Qiuping and Hales, Craig M. and Hughes, Jeffery P. and Ostchega, Yechiam and Storandt, Renee J. and Akinbami, Lara J.},
  title = {{National Health and Nutrition Examination Survey} 2017--{March} 2020 prepandemic data files: development of files and prevalence estimates for selected health outcomes},
  year = {2021},
  number = {158},
  type = {National Health Statistics Reports},
  institution = {National Center for Health Statistics},
  address = {Hyattsville, MD, USA},
  doi = {10.15620/cdc:106273},
  url = {https://stacks.cdc.gov/view/cdc/106273}
}

@misc{nchs2021prescription,
  author = {{National Center for Health Statistics}},
  title = {{NHANES} 2017--March 2020 data documentation, codebook, and frequencies: Prescription medications ({P\_RXQ\_RX})},
  year = {2021},
  howpublished = {National Center for Health Statistics, Centers for Disease Control and Prevention},
  url = {https://wwwn.cdc.gov/Nchs/Data/Nhanes/Public/2017/DataFiles/P_RXQ_RX.htm},
  urldate = {2026-09-22}
}

@misc{mao2026transporting,
  author = {Mao, Xilin and Cui, Bosen and Yang, Yuhong},
  title = {Transporting trial evidence under posterior drift and possible hidden confounding},
  year = {2026},
  doi = {10.48550/arXiv.2608.17999},
  archivePrefix = {arXiv},
  eprint = {2608.17999},
  howpublished = {arXiv preprint arXiv:2608.17999},
  url = {https://arxiv.org/abs/2608.17999}
}

@article{lee2016exact,
  author = {Lee, Jason D. and Sun, Dennis L. and Sun, Yuekai and Taylor, Jonathan E.},
  title = {Exact post-selection inference, with application to the lasso},
  journal = {The Annals of Statistics},
  year = {2016},
  volume = {44},
  number = {3},
  pages = {907--927},
  doi = {10.1214/15-aos1371}
}

@article{neufeld2026inference,
  author = {Neufeld, Anna and Perry, Ronan and Witten, Daniela},
  title = {Inference conditional on selection: a review},
  journal = {Annual Review of Statistics and Its Application},
  year = {2026},
  archivePrefix = {arXiv},
  eprint = {2604.09779},
  url = {https://arxiv.org/abs/2604.09779},
  note = {Forthcoming}
}

@article{stefanski2002calculus,
  author = {Stefanski, Leonard A. and Boos, Dennis D.},
  title = {The Calculus of {$M$}-Estimation},
  journal = {The American Statistician},
  year = {2002},
  volume = {56},
  number = {1},
  pages = {29--38},
  doi = {10.1198/000313002753631330}
}

@article{ichimura2022influence,
  author = {Ichimura, Hidehiko and Newey, Whitney K.},
  title = {The influence function of semiparametric estimators},
  journal = {Quantitative Economics},
  year = {2022},
  volume = {13},
  number = {1},
  pages = {29--61},
  doi = {10.3982/qe826}
}

@article{hines2022demystifying,
  author  = {Hines, Oliver and Dukes, Oliver and
             Diaz-Ordaz, Karla and Vansteelandt, Stijn},
  title   = {Demystifying Statistical Learning Based on
             Efficient Influence Functions},
  journal = {The American Statistician},
  year    = {2022},
  volume  = {76},
  number  = {3},
  pages   = {292--304},
  doi     = {10.1080/00031305.2021.2021984}
}

@article{luedtke2024one,
  title={One-step estimation of differentiable Hilbert-valued parameters},
  author={Luedtke, Alex and Chung, Incheoul},
  journal={Annals of statistics},
  volume={52},
  number={4},
  pages={1534},
  year={2024}
}
\appendix

\section{Preliminaries in semiparametric efficiency theory}
\label{sec:apdx_semiparametric_preliminaries}

We briefly review the semiparametric efficiency theory used below, following the framework of 
\citet{bickel1993efficient}. Let $\Pstar\in\sP$ denote the true
distribution of $X$, and suppose that distributions in $\sP$
have densities with respect to a common $\sigma$-finite measure $\mu$. Let $\sL^2_{0,d}(\bP)$ denote the Hilbert space of square-integrable,
$\bP$-mean-zero $d$-vector-valued functions.

Let $\sE$ and $\sU$ be normed spaces and $\Tilde{\sE} \subset \sE$ be open.
A map $F: \Tilde{\sE}\to \sU$ is \emph{Fr\'echet differentiable} at $a_0\in \Tilde{\sE}$
if there exists a bounded linear map $\dot{F}(a_0): \sE\to \sU$ such that
\[
    \norm{F(a_0+h)-F(a_0)-\dot{F}(a_0)[h]}_{\sU}
    =
    \littleO(\norm{h}_{\sE}),
    \quad h\to 0.
\]
It is \emph{continuously Fr\'echet differentiable} at $a_0 \in \Tilde{\sE}$ if
it is Fr\'echet differentiable on an open neighborhood around $a_0$, and the map 
$a\mapsto \dot{F}(a)$ is continuous at $a_0$ in the operator norm. A finite-dimensional parameterization $t \mapsto \eta_t \in \sE$, where $t$ ranges over an open subset of $\bR^d$, is \emph{regular at $t_0$} if $t \mapsto \eta_t$ is continuously Fr\'echet differentiable at $t=t_0$. It is \emph{regular} if $t \mapsto \eta_t$ is continuously Fr\'echet differentiable on its domain.

Consider a parametric model
$t \mapsto p_t$, where $t$ ranges over an open subset
of $\bR^d$, and write $r_t=\sqrt{p_t} \in \sL^2(\mu)$. We say $p_t$ is a \emph{regular parametric model} at $p_0$ if $t \mapsto r_t$ is regular at $t=0$. 
The Fr\'echet derivative of $r_t$ at $t=0$ can be written as
$$\dot{r}_0[h]
    =
    \frac12 h^\top s_0 r_0,
    \quad h\in\bR^d,$$
where $s_0 \in \sL^2_{0,d}(p_{0})$ is the \emph{score function} at $p_0$.

The \emph{tangent space} of $\sP$ at $\Pstar$, denoted by
$\sT_{\Pstar}(\sP)$, is the closed linear span in $\sL^2(\Pstar)$
of all scores at $\Pstar$ arising from one-dimensional regular
parametric submodels of $\sP$ at $\Pstar$. It is a closed linear subspace of $\sL^2_0(\Pstar)$. A model $\sP$ of $\Pstar$ is \emph{locally nonparametric} at $\Pstar$ if $\sT_{\Pstar}(\sP)$ is the maximal tangent space $\sL^2_0(\Pstar)$, and $\sP$ contains a bounded likelihood ratio neighborhood of $\bP_0$, i.e, 
$$\set{p:\norm{\frac{p}{p_0}-1}_{\infty} \le M } \subset \sP,$$
for some $M \in (0,\infty)$.

Let $\theta:\sP\to\bR^p$ be a target functional.
$\theta(\cdot)$ is \emph{pathwise differentiable} at $\Pstar$ relative to $\sP$ if the following holds: for any regular parametric submodel $\set{p_t: t \in (-\epsilon, \epsilon)} \subset \sP$ at $\Pstar$, $t \mapsto \theta(p_t)$ is differentiable at $t=0$, and $\frac{d\theta(p_t)}{dt}|_{t=0}$ can be written as a continuous linear function $\dot{\theta}_0: \sT_{\Pstar}(\sP) \to \bR^p$ of the score function $s_0$ of $p_t$ at $t=0$. 
By the Riesz representation theorem, this derivative admits
an inner-product representation
$$\dot\theta_0(h)
    =
    \bE_{\Pstar}[g(X;\Pstar)h(X)],$$
for a function $g \in \sL^2_{0,p}(\Pstar)$.
Any such $g$ is called a \emph{gradient}, or
\emph{influence function}, of $\theta$ at $\Pstar$ relative to $\sP$. Gradients need not be unique. The unique gradient whose components
belong to $\sT_{\Pstar}(\sP)$ is the
\emph{canonical gradient}, or \emph{efficient influence function},
denoted by $\vp(x;\Pstar)$.
Its variance-covariance matrix
$\Var_{\Pstar}\left[\vp(X;\Pstar)\right]$
is the \emph{semiparametric efficiency bound}. It is a lower bound, in the Loewner order, on the
asymptotic covariance of
$\sqrt n\{\hat\theta_n-\theta(\Pstar)\}$
for regular asymptotically linear estimators.
Such an estimator is \emph{efficient} when its influence
function equals the efficient influence function $\vp(x;\Pstar)$.

\section{Tangent spaces for conditional models under conditional functional constraints}
\label{sec:apdx_tangent_conditional_functional}
This section characterizes the tangent spaces for conditional models under conditional functional constraints. We first distinguish the \emph{pointwise conditional tangent space} from the tangent space relative to a conditional model, which is used to derive semiparametric efficiency bounds. We then introduce two notions of pathwise differentiability for conditional functionals: \emph{conditional pathwise differentiability} and \emph{$\sL^2$-pathwise differentiability}, and relate the conditional efficient influence function to the efficient influence function operator. Under suitable smoothness conditions, we show that both tangent spaces relative to a conditional model subject to a conditional functional constraint equal the orthogonal complement of the range of that functional's efficient influence function operator. This result can be viewed as an extension of the classic result that characterizes the tangent space relative to a model constrained by a finite-dimensional parameter \citep[Example 3]{bickel1993efficient}. Finally, we provide sufficient conditions for conditional moments to satisfy the required smoothness conditions.
\subsection{Definitions related to conditional tangent spaces}
Suppose that $X=(X_1,X_2)$. Let $\Pstar\in\sP$ denote the joint distribution of $(X_1,X_2)$, let $\bP_{0,1}$ denote the marginal distribution of $X_1$, and let $\bP_{0,2|1}(x_1)$ denote the conditional distribution of $X_2$ given $X_1 = x_1$. We assume that $\sP$ satisfies variational independence, i.e., there exists a marginal model $\sP_1$ that contains $\bP_{0,1}$, and a conditional model $\sP_{2|1}$ that contains $\bP_{0,2|1}$ such that $\sP$ can be decomposed as 
$\sP=\sP_1\otimes\sP_{2|1}$. Let $\sL^2_0(\bP_{0,2|1})$ denote the subspace of $\sL^2_0(\Pstar)$ whose elements have conditional mean zero given $X_1$ $\bP_{0,1}$-almost surely, and similarly define $\sL^2_{0,d}(\bP_{0,2|1})$.

We fix the marginal distribution $\bP_{0,1}$, as well as versions of the conditional distributions of $X_2|X_1$, and assume that
their densities are defined relative to a common dominating measure
$\mu_2$ on the sample space of $X_2$. 

Let $\beta(\cdot)$ denote a
functional of the conditional distribution of $X_2$ given $X_1$, and let $\beta_0(x_1) := \beta(\bP_{0,2|1})(x_1)$. Suppose that $\beta_0(x_1) \in \bR^p$ for all $x_1$.

Consider a parametric conditional model $t \to p_{t,2|1}(x)$, where $t$ ranges over an open subset of $\bR^d$, and write $r_{t,2|1}(x) = \sqrt{p_{t,2|1}(x)}$ for fixed $x_1$. We say $p_{t,2|1}(x)$ is a \emph{regular conditional parametric model at $\bP_{0,2|1}$} if, for $\bP_{0,1}$-almost surely every $x_1$, 
$t \mapsto r_{t,2|1}(x_1,\cdot)$ is regular at $t=0$ in $\sL^2(\mu_2)$. Its \emph{conditional score function} at $\bP_{0,2|1}(x_1)$, denoted by $s_{0,2|1}(x_1, \cdot)$, is conditionally square-integrable 
and mean zero under $\bP_{0,2|1}(x_1)$, and satisfies
$$
\dot r_{0,2|1}(x_1,\cdot)
=
\frac{1}{2}
s_{0,2|1}(x_1,\cdot)r_{0,2|1}(x_1,\cdot),$$
where $\dot r_{0,2|1}(x_1, \cdot)$ is the Fr\'echet derivative of
$t\mapsto r_{t,2|1}(x_1,\cdot)$ at $t=0$. 

We now define two notions of conditional tangent spaces. Fix the marginal distribution at $\bP_{0,1}$. For $\bP_{0,1}$-almost every $x_1$,
let $\sT_{2|1}(x_1)$ denote the closed linear span in
$\sL^2\left(\bP_{0,2|1}(x_1)\right)$ of the conditional score functions
$s_{0,2|1}(x_1,\cdot)$ arising from one-dimensional regular
conditional parametric submodels of $\sP_{2|1}$ at
$\bP_{0,2|1}$. The \emph{pointwise conditional tangent space} at $\bP_{0,2|1}$
relative to $\sP_{2|1}$ is defined by
$$\sT^{\text{pw}}_{\bP_{0,2|1}}(\sP_{2|1})
=
\set{
s_{0,2|1}\in\sL^2_0(\Pstar):
s_{0,2|1}(x_1,\cdot)\in\sT_{2|1}(x_1), 
\bP_{0,1}-\text{a.s.}}.$$
This is a closed linear subspace of $\sL^2_0(\bP_{0,2|1})$. Its dependence on the fixed marginal distribution $\bP_{0,1}$ is suppressed in the notation. The pointwise conditional tangent space should be distinguished from the \emph{tangent space relative to a conditional model}, denoted by $\sT_{\bP_{0,2|1}}(\sP_{2|1})$. The latter is defined as the closed linear span in $\sL^2(\Pstar)$ of the score functions at $\Pstar$ arising from one-dimensional regular parametric submodels of $\set{\bP_{0,1}} \otimes \sP_{2|1}$, where the marginal distribution is fixed at $\bP_{0,1}$. Both $\sT_{\bP_{0,2|1}}^{\text{pw}}(\sP_{2|1})$ and $\sT_{\bP_{0,2|1}}(\sP_{2|1})$ are closed subspaces of $\sL^2_0(\bP_{0,2|1})$. However, for a general semiparametric conditional model, they need not coincide. In particular, the pointwise conditional tangent space is closed under multiplication by bounded measurable functions of $X_1$. Let $s(x) \in \sT_{\bP_{0,2|1}}^{\text{pw}}(\sP_{2|1})$ and $a(x_1)$ be a bounded measurable function of $X_1$. Then $a(x_1)s(x)\in \sT_{\bP_{0,2|1}}^{\text{pw}}(\sP_{2|1})$ because for fixed $x_1$ almost surely, multiplication by $a(x_1)$ preserves the membership in $\sT_{2|1}(x_1)$. The same closure property need not hold for $\sT_{\bP_{0,2|1}}(\sP_{2|1})$. We use the following three examples to illustrate the two notions of tangent spaces relative to different conditional models.

\begin{exmp}[Parametric model]
Suppose that $\sP_{2|1}$ is the one-dimensional conditional Gaussian model:
$$X_2|X_1 \sim N(\theta X_1, 1),$$
with unknown parameter $\theta$, and $\theta_0 = 1$. Then, 
$$\sT_{\bP_{0,2|1}}^{\text{pw}}(\sP_{2|1}) = \set{a(x_1)(x_2-x_1): a \in \sL^2(\bP_{0,1})}.$$
In contrast, 
$$\sT_{\bP_{0,2|1}}(\sP_{2|1}) = \set{cx_1(x_2-x_1): c \in \bR}.$$
\end{exmp}

\begin{exmp}[Independent model]
Suppose that $\sP_{2|1}$ consists of all conditional distributions that do not depend on $x_1$ and are otherwise unrestricted. At each fixed $x_1$, the conditional
distribution is unrestricted, and hence
$$\sT_{\bP_{0,2|1}}^{\text{pw}}(\sP_{2|1}) = \sL^2_0(\bP_{0,2|1}).$$
In contrast, every submodel with the marginal distribution of
$X_1$ fixed must preserve independence, so its score depends
only on $X_2$. Consequently, 
$$\sT_{\bP_{0,2|1}}(\sP_{2|1}) = \set{f(x_2) \in \sL^2(\Pstar): \bE_{\Pstar}[f(X_2)]=0}.$$
\end{exmp}

\begin{exmp}[Nonparametric model]
Suppose that $\sP_{2|1}$ consists of all conditional distributions. Then, it is straightforward to verify that
$$\sT_{\bP_{0,2|1}}^{\text{pw}}(\sP_{2|1}) = \sT_{\bP_{0,2|1}}(\sP_{2|1}) =\sL^2_0(\bP_{0,2|1}).$$
\end{exmp}

As in the unconditional setting, a conditional model $\sP_{2|1}$ of $\Pstar$ is \emph{locally nonparametric} at $\bP_{0,2|1}$ (with respect to the marginal distribution $\bP_{0,1}$) if 
$$\sT_{\bP_{0,2|1}}^{\text{pw}}(\sP_{2|1}) = \sT_{\bP_{0,2|1}}(\sP_{2|1}) =\sL^2_0(\bP_{0,2|1}),$$
and $\sP_{2|1}$ contains a bounded likelihood ratio neighborhood of $\bP_{0,2|1}$, i.e, for $\bP_{0,1}$-almost surely every $x_1$,
$$\set{p_{2|1} :\norm{\frac{p_{2|1}}{p_{0,2|1}}(x_1,\cdot)-1}_{\infty} \le M } \subset \sP_{2|1},$$
for some $M \in (0,\infty)$.

\subsection{Definitions related to pathwise differentiability of a functional of the conditional distribution}
We define two notions of pathwise differentiability for a functional $\beta(\cdot)$ of the conditional distribution. 

\begin{definition}[Conditional pathwise differentiability]
\label{def:apdx_path_diff}
We say that $\beta(\cdot)$ is \emph{conditionally pathwise differentiable} at $\bP_{0,2|1}$ relative to $\sP_{2|1}$ $\bP_{0,1}$-almost surely if the following holds for $\bP_{0,1}$-almost every $x_1$. There exists a $g_0 \in \sL^2_{0,p}(\bP_{0,2|1})$ such that, for any regular conditional parametric submodel $\set{p_{t,2|1}(x): t \in (-\epsilon, \epsilon)}$ of $\sP_{2|1}$ at $\bP_{0,2|1}$, the function  
$t \mapsto \beta(p_{t,2|1})(x_1)$ is differentiable at $t=0$ with derivative
$$\frac{d \beta(p_{t,2|1})(x_1)}{d t}\Big|_{t=0} = \bE_{\bP_{0,2|1}}\left[s_{0,2|1}(x_1,X_2)g_0(x_1,X_2)|X_1 = x_1\right],$$
where $s_{0,2|1}(x)$ is the conditional score function of $p_{t,2|1}(x)$ at $t=0$. We refer to $g_0$ as the \emph{conditional influence function}.
\end{definition}
Thus, conditional pathwise differentiability is ordinary \emph{pathwise
differentiability} applied to the conditional distribution with $x_1$ held
fixed. The conditional influence function whose components belong to $\sT^{\text{pw}}_{\bP_{0,2|1}}(\sP_{2|1})$ is the \emph{conditional efficient influence function}. 

\begin{definition}[$\sL^2$-pathwise differentiability]
\label{def:apdx_path_diff_rel_cond}
We say that $\beta(\cdot)$ is \emph{$\sL^2$-pathwise differentiable} relative to the conditional model  $\sP_{2|1}$ at $\bP_{0,2|1}$ if the following holds. There exists a continuous linear operator $\dot{\beta}_{0}: \sT_{\bP_{0,2|1}}(\sP_{2|1}) \to \sL^2_{p}(\bP_{0,1})$ such that, for any one-dimensional regular parametric submodel $\set{p_{0,1}(x_1)p_{t,2|1}(x): t \in (-\epsilon, \epsilon)} \subset \set{\bP_{0,1}} \otimes \sP_{2|1}$ at $\Pstar$, the function  
$t \mapsto \beta(p_{t,2|1})$, as a function that takes values in $\sL^2_p(\bP_{0,1})$, is Fr\'echet differentiable at $t=0$ with derivative $\dot{\beta}_0(s_{0,2|1})$, where $s_{0,2|1}$ is the score function of $p_{0,1}(x_1)p_{t,2|1}(x)$ at $t=0$.
\end{definition}
The Hilbert-space adjoint $\dot{\beta}^*_0: \sL^2_p(\bP_{0,1}) \to \sT_{\bP_{0,2|1}}(\sP_{2|1})$ of $\dot{\beta}_0(\cdot)$ is referred to as the \emph{efficient influence function operator}. $\sL^2$-pathwise differentiability relative to a conditional model agrees with the usual definition of pathwise differentiability for parameters that take values in a Banach space \citep{bickel1993efficient, luedtke2024one}. However, it only concerns regular parametric submodels with a fixed marginal distribution.

Both Definitions~\ref{def:apdx_path_diff} and~\ref{def:apdx_path_diff_rel_cond} require the parameter to be smooth. However, they represent different smoothness requirements. Specifically, Definition~\ref{def:apdx_path_diff} requires the parameter to be pointwise smooth given fixed $x_1$, whereas Definition~\ref{def:apdx_path_diff_rel_cond} requires that the parameter is smooth as an entire function in $\sL^2$. Neither definition is generally stronger, i.e., Definition~\ref{def:apdx_path_diff} does not imply Definition~\ref{def:apdx_path_diff_rel_cond}, nor vice versa. 

\begin{proposition}[Equivalence of the score operators]
Suppose that $\beta(\cdot)$ is conditionally pathwise differentiable at $\bP_{0,2|1}$ relative to $\sP_{2|1}$ $\bP_{0,1}$-almost surely with a conditional influence function $g_0$, and $\sL^2$-pathwise differentiable at $\bP_{0,2|1}$ relative to  $\sP_{2|1}$. Suppose that $\set{p_{t,2|1}(x): t \in (-\epsilon, \epsilon)}$ is a regular conditional parametric submodel of $\sP_{2|1}$ at $\bP_{0,2|1}$, and $\set{p_{0,1}p_{t,2|1}(x): t \in (-\epsilon, \epsilon)}$ is regular at $\Pstar$. Let $s_{0,2|1}(x)$ denote the (conditional) score function of $p_{t,2|1}(x)$ at $t=0$. Then, 
$$\bE_{\bP_{0,2|1}}[s_{0,2|1}(X)g_0(X)|X_1 = x_1] = \dot{\beta}_0(s_{0,2|1})(x_1),$$
$\bP_{0,1}$-almost surely.
\end{proposition}
\begin{proof}
Conditional pathwise differentiability implies that the pointwise convergence
$$\norm{\frac{\beta(p_{t,2|1})(x_1)-\beta(p_{0,2|1})(x_1)}{t}-\bE_{\bP_{0,2|1}}[s_{0,2|1}(X)g_0(X)|X_1 = x_1]} \to 0$$
holds for $\bP_{0,1}$-almost every $x_1$. On the other hand, $\sL^2$-pathwise differentiability  implies the $\sL^2$ convergence 
$$\norm{\frac{\beta(p_{t,2|1})(x_1)-\beta(p_{0,2|1})(x_1)}{t}-\dot{\beta}_0(s_{0,2|1})(x_1)}_{\sL^2_p(\bP_{0,1})} \to 0$$
holds. Therefore,
\begin{equation}
\notag
\begin{aligned}
&\frac{\beta(p_{t,2|1})(x_1)-\beta(p_{0,2|1})(x_1)}{t}-\dot{\beta}_0(s_{0,2|1})(x_1)\\
&\overset{t\to0}{\to} \bE_{\bP_{0,2|1}}[s_{0,2|1}(X)g_0(X)|X_1 = x_1] - \dot{\beta}_0(s_{0,2|1})(x_1),
\end{aligned}
\end{equation}
holds for $\bP_{0,1}$-almost every $x_1$. Then, by Fatou's lemma,
\begin{equation}
\notag
\begin{aligned}
&\norm{\bE_{\bP_{0,2|1}}[s_{0,2|1}(X)g_0(X)|X_1 = x_1] - \dot{\beta}_0(s_{0,2|1})(x_1)}_{\sL^2_p(\bP_{0,1})} \\
&\le \liminf_{t \to 0}\norm{\frac{\beta(p_{t,2|1})(x_1)-\beta(p_{0,2|1})(x_1)}{t}-\dot{\beta}_0(s_{0,2|1})(x_1)}_{\sL^2_p(\bP_{0,1})} \overset{t\to0}{\to} 0,
\end{aligned}
\end{equation}
and hence
$$\bE_{\bP_{0,2|1}}[s_{0,2|1}(X)g_0(X)|X_1 = x_1] - \dot{\beta}_0(s_{0,2|1})(x_1) = 0$$
for $\bP_{0,1}$-almost every $x_1$.
\end{proof}

As a corollary, when the parameter $\beta(\cdot)$ is both conditionally pathwise differentiable and $\sL^2$-pathwise differentiable relative to a locally nonparametric conditional model, the efficient influence function operator can be expressed explicitly by the conditional influence function.
\begin{corollary}
\label{cor:apdx_equal_cond_eif_operator}
Let $\sP_{2|1}$ be a locally nonparametric conditional model at $\bP_{0,2|1}$. 
Suppose that $\beta(\cdot)$ is conditionally pathwise differentiable at $\bP_{0,2|1}$ relative to $\sP_{2|1}$ $\bP_{0,1}$-almost surely with efficient conditional influence function $g_0$, and $\sL^2$-pathwise differentiable at $\bP_{0,2|1}$ relative to $\sP_{2|1}$ with efficient influence function operator $\dot{\beta}_0^*(\cdot)$. Then, 
$$\dot{\beta}_0^*(f)(x) = f(x_1)^\top g_0(x),$$
$\Pstar$-almost surely for all $f\in \sL^2_p(\bP_{0,1})$.
\end{corollary}
\begin{proof}
Let $\Phi: \bR \to \bR^+$ be any bounded continuously differentiable function with bounded derivative $\Phi^\prime$, $\Phi(0) = \Phi^\prime(0) = 1$ and bounded $\frac{\Phi^\prime}{\Phi}$. For all $s \in \sL^2_0(\bP_{0,2|1})$, and sufficiently small $\epsilon$, the parametric model 
$$\set{\frac{p_{0,2|1}(x)\Phi(ts(x))}{\int p_{0,2|1}(x)\Phi(ts(x))d\mu_2(x_2)}: t \in (-\epsilon, \epsilon)}$$
is both conditionally regular at $\bP_{0,2|1}$, and jointly regular at $\Pstar$ paired with the fixed marginal $\bP_{0,1}$. It is also a submodel of $\sP_{2|1}$ because $\sP_{2|1}$ is locally nonparametric. Then, by the preceding proposition,  
$$\bE_{\bP_{0,2|1}}[s(X)g_0(X)|X_1 = x_1] = \dot{\beta}_0(s)(x_1),$$
for all $s \in \sL^2_0(\bP_{0,2|1})$ $\bP_{0,1}$-almost surely. 

The adjoint operator of 
$\dot{\beta}_0(s)(x_1) = \bE_{\bP_{0,2|1}}[s(X)g_0(X)|X_1 = x_1]$ is
$$\dot{\beta}_0^*(f)(x) = f(x_1)^\top g_0(x),$$
for all $f\in \sL^2_p(\bP_{0,1})$.
\end{proof}

We now introduce conditional continuous pathwise differentiability, which, in addition to  differentiability along each path, requires the derivative to be continuous at the true conditional distribution. 
\begin{definition}[Conditional continuous pathwise differentiability]
\label{def:apdx_cond_cont_path_diff}
We say that $\beta(\cdot)$ is \emph{conditionally continuously pathwise differentiable} at $\bP_{0,2|1}(x_1)$ relative to $\sP_{2|1}$ $\bP_{0,1}$-almost surely if the following holds for $\bP_{0,1}$-almost every $x_1$: 
\begin{enumerate}
    \item[(i)] There exists an open Hellinger neighborhood $\sO(x_1)$ around $\bP_{0,2|1}(x_1)$ such that $\beta(\cdot)$ is conditionally pathwise differentiable at any $\bP_{2|1}(x_1)$ relative to $\sP_{2|1}(x_1)$ for all $\bP_{2|1}(x_1)$ such that $\bP_{2|1}(x_1) \in \sP_{2|1}(x_1)$ and $\bP_{2|1}(x_1) \in \sO(x_1)$; 
    \item[(ii)] For any regular conditional parametric submodel $\set{p_{t,2|1}(x): t \in (-\epsilon, \epsilon)}$ at $\bP_{0,2|1}$ of $\sP_{2|1}$, the map
    $$
    t\longmapsto
    \frac{d \beta(p_{t,2|1})(x_1)}{d t}$$
is continuous at $t=0$. 
\end{enumerate}
\end{definition}

\subsection{Tangent spaces for conditional models under functional constraints}
Let 
$$\sO_{2|1}^\beta = \set{\bP_{2|1}: \beta(\bP_{2|1})(x_1) = 0, \bP_{0,1}-\text{a.s.}}$$
denote the conditional model whose $\beta(\cdot)$-functional value equals $0$, $\bP_{0,1}$-almost surely. Suppose that $\bP_{0,2|1} \in \sO_{2|1}^\beta$. 

\begin{proposition}[Pointwise conditional tangent space relative to $\sO_{2|1}^\beta$]
\label{prop:apdx_nonpar_ISS_pw_tangent}
Let $\sP_{2|1}$ be a locally nonparametric conditional model at $\bP_{0,2|1}$. 
Suppose that $\bP_{0,2|1} \in \sO_{2|1}^\beta$, and $\beta(\cdot)$ is conditionally continuously pathwise differentiable at $\bP_{0,2|1}$ relative to $\sP_{2|1}$. Let $g_0$ denote the conditional efficient influence function of $\beta(\cdot)$ at $\bP_{0,2|1}$. Suppose that 
$$\bE_{\bP_{0,2|1}}\left[g_0(X)g_0(X)^\top|X_1=x_1\right] \succ 0, \quad \bP_{0,1}-\text{a.s.}.$$
Then,
\begin{equation}
\label{eq:apdx_nonpar_pw_tangent_constrain}
\sT_{\bP_{0,2|1}}^{\text{pw}}\left(\sO_{2|1}^\beta\right) = \set{s_{0,2|1} \in \sL_0^2(\bP_{0,2|1}): \bE_{\bP_{0,2|1}}[s_{0,2|1}(X)g_0(X)|X_1] = 0, \bP_{0,1}-\text{a.s.}}.
\end{equation}
\end{proposition}

\begin{proof} 
We first show that $\sT_{\bP_{0,2|1}}^{\text{pw}}\left(\sO_{2|1}^\beta\right)$ is a subset of the right hand side of \eqref{eq:apdx_nonpar_pw_tangent_constrain}. Consider any regular conditional parametric model $\set{p_{t,2|1}(x): t \in (-\epsilon, \epsilon)}$ at $\bP_{0,2|1}$ such that 
$$t \mapsto \beta(p_{t,2|1})(x_1) = 0,\quad \bP_{0,1}-\text{a.s.},$$ 
for all $t$. Let $s_{0,2|1} \in \sL^2_0(\bP_{0,2|1})$ denote the conditional score function of $p_{t,2|1}$ at $t=0$. Then $t \mapsto \beta(p_{t,2|1})(x_1) \equiv 0$ is differentiable at $0$ with derivative $0$ almost surely. Because $g_0$ is the conditional influence function of $\beta(\cdot)$ at $\bP_{0,2|1}(x_1)$, conditional pathwise differentiability implies that,
$$\bE_{\bP_{0,2|1}}\left[s_{0,2|1}(X)g_0(X)|X_1=x_1\right] = 0,\quad \bP_{0,1}-\text{a.s.}.$$

Next we show that the right hand side of \eqref{eq:apdx_nonpar_pw_tangent_constrain} is a subset of $\sT_{\bP_{0,2|1}}^{\text{pw}}\left(\sO^{\beta}_{2|1}\right)$. Suppose that $s_{0,2|1} \in \sL^2_0(\bP_{0,2|1})$ satisfies $\bE_{\bP_{0,2|1}}\left[s_{0,2|1}(X)g_0(X)|X_1\right] = 0$ almost surely. Let $$\*\Sigma_0(x_1):= \bE_{\bP_{0,2|1}}\left[g_0(X)g_0(X)^\top|X_1=x_1\right],$$ 
which is positive definite almost surely. 

Let $\Phi: \bR \to \bR^+$ be any bounded continuously differentiable function with bounded derivative $\Phi^\prime$,  $\Phi(0) = \Phi^\prime(0) = 1$ and bounded $\frac{\Phi^\prime}{\Phi}$. 
Consider the conditional parametric model
$$\set{p_{(r, t), 2|1}(x) := C_\Phi(r,t;x_1)^{-1}p_{0,2|1}(x)\Phi\left(r^\top\*\Sigma_0(x_1)^{-1}g_0(x) + ts_{0,2|1}(x) \right), \quad \norm{r}^2+ t^2 < \epsilon^2},$$
where $C_{\Phi}(r,t;x_1) = \int p_{0,2|1}(x)\Phi\left[r^\top\*\Sigma_0(x_1)^{-1}g_0(x) + ts_{0,2|1}(x) \right]d\mu_2(x_2)$ is the normalizing constant. Then, for sufficiently small $\epsilon$ and $\bP_{0,1}$-almost surely every $x_1$, this is a regular conditional parametric model at $\bP_{0,2|1}(x_1)$ with conditional score function $$\left[\*\Sigma_0(x_1)^{-1}g_0(x), s_{0,2|1}(x)\right]^\top.$$
It is also a submodel of the locally nonparametric conditional model $\sP_{2|1}$. By conditional continuous pathwise differentiability, $(r,t) \mapsto \beta\left(p_{(r, t), 2|1}\right)(x_1)$ is continuously differentiable at $(0,0)$ with derivative $\left(1,0\right)$ almost surely. For $\bP_{0,1}$-almost every $x_1$, by the implicit function theorem, there exists an interval $(-\delta(x_1),\delta(x_1))$ and a continuously differentiable map $t \mapsto r_{x_1}(t)$ on $(-\delta(x_1),\delta(x_1))$ such that the following holds:
\begin{enumerate}
    \item[(i)] $r_{x_1}(0) = 0$;
    \item[(ii)] $\beta\left(p_{(r_{x_1}(t), t), 2|1}\right)(x_1) = 0$, for all $t \in (-\delta(x_1),\delta(x_1))$;
    \item[(iii)] $\frac{dr_{x_1}(t)}{dt}\Big|_{t=0} = 0$.
\end{enumerate} 
Therefore, 
$$\set{p_{(r_{x_1}(t), t), 2|1}(x): t \in (-\delta(x_1), \delta(x_1))}$$
is a regular conditional parametric model with score function $s_{0,2|1}$ at $\bP_{0,2|1}$. Let $\Psi: \bR \to (-1,+1)$ be any bounded continuously differentiable function such that $\Psi(0) = 0$, $\Psi^\prime(0) = 1$. For fixed $x_1$, define $\tau_{x_1}(t) = \delta(x_1)\Psi\left(\frac{t}{\delta(x_1)}\right)$ for $t \in (-\epsilon, \epsilon)$. Then, $\tau_{x_1}(t)$ satisfies:
\begin{enumerate}
    \item[(i)] $\tau_{x_1}(0) = 0$;
    \item[(ii)] $t \mapsto \tau_{x_1}(t)$ is continuously differentiable, and $\frac{d\tau_{x_1}(t)}{dt}\Big|_{t=0} = 1$;
    \item[(iii)] $|\tau_{x_1}(t)| < \delta(x_1)$.
\end{enumerate} 
Consider the conditional parametric model
$$\set{p_{(r_{x_1}(\tau_{x_1}(t)), \tau_{x_1}(t)), 2|1}(x): t \in (-\epsilon, \epsilon)}.$$
By the properties of $\tau_{x_1}(t)$, it follows that this is a regular conditional parametric model with score function $s_{0,2|1}$ at $\bP_{0,2|1}$, and 
$$\beta\left(p_{(r_{x_1}(\tau_{x_1}(t)), \tau_{x_1}(t)), 2|1}\right)(x_1) = 0, \quad \forall t \in (-\epsilon,\epsilon).$$
\end{proof}

\begin{theorem}[Tangent space relative to $\sO^{\beta}_{2|1}$]
\label{thm:apdx_nonpar_ISS_tangent}
Under the conditions of Proposition~\ref{prop:apdx_nonpar_ISS_pw_tangent}, further suppose that $\beta(\cdot)$ is $\sL^2$-pathwise differentiable at $\bP_{0,2|1}$ relative to $\sP_{2|1}$. Let $\dot{\beta}^*_0(\cdot)$ denote the efficient influence function operator of $\beta(\cdot)$ at $\bP_{0,2|1}$. Then,
\begin{equation}
\label{eq:apdx_nonpar_ISS_tangent}
\sT_{\bP_{0,2|1}}\left(\sO_{2|1}^\beta\right) = \set{s_{0,2|1} \in \sL_0^2(\bP_{0,2|1}): s_{0,2|1} \perp \text{Ran}(\dot{\beta}_0^*)}.
\end{equation}
Further, we have
\begin{equation}
\label{eq:apdx_nonpar_ISS_tangent_equal}
\sT_{\bP_{0,2|1}}\left(\sO_{2|1}^\beta\right) = \sT_{\bP_{0,2|1}}^{\text{pw}}\left(\sO_{2|1}^\beta\right) = \set{s_{0,2|1} \in \sL_0^2(\bP_{0,2|1}): \bE_{\bP_{0,2|1}}[s_{0,2|1}(X)g_0(X)|X_1] = 0, \bP_{0,1}-\text{a.s.}}.
\end{equation}
\begin{proof} 
We fix the marginal distribution $\bP_{0,1}$ throughout the proof.

Proposition~\ref{prop:apdx_nonpar_ISS_pw_tangent} has shown that 
$\sT_{\bP_{0,2|1}}^{\text{pw}}\left(\sO_{2|1}^\beta\right)$ equals the right-hand side of \eqref{eq:apdx_nonpar_ISS_tangent_equal}. Moreover, Corollary~\ref{cor:apdx_equal_cond_eif_operator} has shown that, under the conditions of Theorem~\ref{thm:apdx_nonpar_ISS_tangent}, $\dot{\beta}^*_0(f)(x) = f(x_1)^\top g_0(x)$ for all $f \in \sL^2_p(\bP_{0,1})$, where $g_0$ is the conditional efficient influence function of $\beta(\cdot)$ relative to the unrestricted conditional model. Therefore, 
$$\set{s_{0,2|1} \in \sL_0^2(\bP_{0,2|1}): s_{0,2|1} \perp \text{Ran}(\dot{\beta}_0^*)}$$
equals the right-hand side of \eqref{eq:apdx_nonpar_ISS_tangent_equal}.
Hence, it remains to prove equation \eqref{eq:apdx_nonpar_ISS_tangent}.

We first show that $\sT_{\bP_{0,2|1}}\left(\sO_{2|1}^\beta\right)$ is a subset of the right hand side of \eqref{eq:apdx_nonpar_ISS_tangent}. Consider a regular parametric submodel $\set{p_{0,1}(x_1)p_{t,2|1}(x): t \in (-\epsilon, \epsilon)} \subset \sP$ such that 
$$t \mapsto \beta(p_{t,2|1})(x_1) = 0,\quad \bP_{0,1}-\text{a.s.},$$ 
for all $t$. Let $s_{0,2|1} \in \sL^2_0(\bP_{0,2|1})$ denote its score function at $t=0$. Then $t \mapsto \beta(p_{t,2|1})(x_1) \equiv 0$ is Fr\'echet differentiable at $0$ with derivative $0$. Let $\dot{\beta}_0(\cdot)$ denote the adjoint of
$\dot{\beta}_0^*(\cdot)$. Then, $\sL^2$-pathwise differentiability implies that,
$$\dot{\beta}_0(s_{0,2|1})(x_1) = 0.$$
Hence, 
$$s_{0,2|1} \in \text{Ker}(\dot{\beta}_0) = \text{Ran}(\dot{\beta}^*_0)^\perp.$$

Next we show that the right hand side of \eqref{eq:apdx_nonpar_ISS_tangent} is a subset of $\sT_{\bP_{0,2|1}}\left(\sO^{\beta}_{2|1}\right)$. Suppose that $s_{0,2|1} \in \sL^2_0(\bP_{0,2|1})$ satisfies $s_{0,2|1} \perp \text{Ran}(\dot{\beta}^*_0)$. Then, $s_{0,2|1} \in \text{Ker}(\dot{\beta}_0)$, i.e., $\dot{\beta}_0(s_{0,2|1})(x_1) = 0$. By Corollary~\ref{cor:apdx_equal_cond_eif_operator}, 
$$\dot{\beta}_0(s_{0,2|1})(x_1) = \bE_{\bP_{0,2|1}}[g_0(X)s_{0,2|1}(X)|X_1 = x_1].$$
The rest of the proof follows similarly to the second part of the proof of Proposition~\ref{prop:apdx_nonpar_ISS_pw_tangent}.

As in the proof of Proposition~\ref{prop:apdx_nonpar_ISS_pw_tangent}, consider the conditional parametric model
$$\set{p_{(r, t), 2|1}(x) := C_\Phi(r,t;x_1)^{-1}p_{0,2|1}(x)\Phi\left(r^\top\*\Sigma_0(x_1)^{-1}g_0(x) + ts_{0,2|1}(x) \right), \quad \norm{r}^2+ t^2 < \epsilon^2},$$
where $C_{\Phi}(r,t;x_1) = \int p_{0,2|1}(x)\Phi\left[r^\top\*\Sigma_0(x_1)^{-1}g_0(x) + ts_{0,2|1}(x) \right]d\mu_2(x_2)$ is the normalizing constant. Then, for sufficiently small $\epsilon$, this is a regular conditional parametric submodel of $\sP_{2|1}$ at $\bP_{0,2|1}$ with conditional score function $$\left[\*\Sigma_0(x_1)^{-1}g_0(x), s_{0,2|1}(x)\right]^\top.$$
Moreover, with a fixed marginal $\bP_{0,1}$, the parametric model
$$\set{p_{0,1}(x_1)p_{(r, t), 2|1}(x) := C_\Phi(r,t;x_1)^{-1}p_{0,1}(x_1)p_{0,2|1}(x)\Phi\left(r^\top\*\Sigma_0(x_1)^{-1}g_0(x) + ts_{0,2|1}(x) \right), \quad \norm{r}^2+ t^2 < \epsilon^2},$$
is also jointly regular at $\Pstar$ with the same score function $\left[\*\Sigma_0(x_1)^{-1}g_0(x), s_{0,2|1}(x)\right]^\top$. By conditional continuous pathwise differentiability, $(r,t) \mapsto \beta\left(p_{(r, t), 2|1}\right)(x_1)$ is continuously differentiable at $(0,0)$ with derivative $\left(1,0\right)$ almost surely. For fixed $x_1$ almost surely, by the implicit function theorem, there exists an interval $(-\delta(x_1),\delta(x_1))$ and a continuously differentiable map $t \mapsto r_{x_1}(t)$ on $(-\delta(x_1),\delta(x_1))$ such that the following holds:
\begin{enumerate}
    \item[(i)] $r_{x_1}(0) = 0$;
    \item[(ii)] $\beta\left(p_{(r_{x_1}(t), t), 2|1}\right)(x_1) = 0$, for all $t \in (-\delta(x_1),\delta(x_1))$;
    \item[(iii)] $\frac{dr_{x_1}(t)}{dt}\Big|_{t=0} = 0$.
\end{enumerate} 
Therefore, 
$$\set{p_{(r_{x_1}(t), t), 2|1}(x): t \in (-\delta(x_1), \delta(x_1))}$$
is a regular conditional parametric model with score function $s_{0,2|1}$ at $\bP_{0,2|1}$. Let $\Psi: \bR \to (-1,+1)$ be any bounded continuously differentiable function with $\Psi(0) = 0$ and  $\Psi^\prime(0) = 1$. For fixed $x_1$, define $\tau_{x_1}(t) = \delta(x_1)\Psi\left(\frac{t}{\delta(x_1)}\right)$ for $t \in (-\epsilon, \epsilon)$. Then, $\tau_{x_1}(t)$ satisfies:
\begin{enumerate}
    \item[(i)] $\tau_{x_1}(0) = 0$;
    \item[(ii)] $t \mapsto \tau_{x_1}(t)$ is continuously differentiable, and $\frac{d\tau_{x_1}(t)}{dt}\Big|_{t=0} = 1$;
    \item[(iii)] $|\tau_{x_1}(t)| < \delta(x_1)$.
\end{enumerate} 
Consider the conditional parametric model
$$\set{p_{(r_{x_1}(\tau_{x_1}(t)), \tau_{x_1}(t)), 2|1}(x): t \in (-\epsilon, \epsilon)}.$$
By the properties of $\tau_{x_1}(t)$, it follows that this is a regular conditional parametric model with score function $s_{0,2|1}$ at $\bP_{0,2|1}$, and 
$$\beta\left(p_{(r_{x_1}(\tau_{x_1}(t)), \tau_{x_1}(t)), 2|1}\right)(x_1) = 0, \quad \forall t \in (-\epsilon,\epsilon).$$

Finally, it remains to show that 
$$\set{p_{0,1}(x_1)p_{(r_{x_1}(\tau_{x_1}(t)), \tau_{x_1}(t)), 2|1}(x): t \in (-\epsilon, \epsilon)}$$
is a regular parametric model. 

Let
$$
\widetilde r_{u,2|1}(x)
:=
\sqrt{p_{(r_{x_1}(u),u),2|1}(x)}.
$$
By conditional regularity and $\frac{dr_{x_1}(t)}{dt}\Big|_{t=0} = 0$, the Fr\`echet derivative of $u \mapsto \sqrt{p_{(r_{x_1}(u),u),2|1}(x)}$ at $0$ is
$\dot{\widetilde r}_{0,2|1}(x)
=\frac12 s_{0,2|1}(x)\sqrt{p_{0,2|1}(x)}$.
By continuity, we may assume that, without loss of generality, 
$$
\sup_{|u|<\delta(x_1)}
\left\|\dot{\widetilde r}_{u,2|1}(x_1,\cdot)\right\|_{\sL^2(\mu_2)}
\le
1+\frac12
\left\{
\bE_{\bP_{0,2|1}}
[s_{0,2|1}(X)^2\mid X_1=x_1]
\right\}^{1/2}
=:M(x_1) \in\sL^2(\bP_{0,1}).
$$

By the chain rule,
$$
\frac{d\widetilde r_{\tau_{x_1}(t),2|1}(x)}{dt}
=
\tau'_{x_1}(t)
\dot{\widetilde r}_{\tau_{x_1}(t),2|1}(x).
$$
The conditional $\sL^2(\mu_2)$ norm of this derivative is bounded
by $M(x_1)$, and the same bound applies
to the conditional $\sL^2(\mu_2)$ norms of the difference quotients.
Thus, conditional Fr\`echet differentiability and dominated convergence imply that
$$
t\longmapsto
\sqrt{p_{0,1}(x_1)}
\widetilde r_{\tau_{x_1}(t),2|1}(x)
$$
is Fr\'echet differentiable in $\sL^2(\mu)$.
Conditional continuity of the derivative, together with the same
envelope $M(x_1)$, implies continuity of this joint derivative.
Finally, since $\tau_{x_1}(0)=0$ and $\tau'_{x_1}(0)=1$,
its derivative at $t=0$ is
$$
\frac12 s_{0,2|1}(x)
\sqrt{p_{0,1}(x_1)p_{0,2|1}(x)}.
$$
Therefore, the constructed model is a regular parametric model with score
$s_{0,2|1}$ at $\Pstar$.
\end{proof}
\end{theorem}
\subsection{Conditional moment functionals}
In this section, we provide sufficient conditions for
conditional moment functionals to satisfy the smoothness assumptions of Theorem~\ref{thm:apdx_nonpar_ISS_tangent}. First, we provide sufficient conditions for conditional continuous pathwise differentiability.

\begin{proposition}[Conditional continuous pathwise differentiability for conditional moment functionals]
\label{prop:apdx_linear_path}
 Suppose that $\beta(\cdot)$ is a conditional moment functional, i.e.,  $$\beta(\bP_{2|1})(x_1) = \bE_{\bP_{2|1}}[m(X)|X_1=x_1], \quad \forall x_1,$$
 for some measurable function $m(\cdot)$. Further, suppose that $\sP_{2|1}$ satisfies that, for $\bP_{0,1}$-almost every $x_1$, there exists an open Hellinger neighborhood $\sO(x_1)$ around $\bP_{0,2|1}(x_1)$ and a
 finite constant $C(x_1) > 0$ such that
 \begin{equation}
 \label{eq:apdx_local_moment_bound}
 \sup_{\substack{
\bP_{2|1}\in\sP_{2|1}\\
\bP_{2|1}(x_1)\in\sO(x_1)
}}\bE_{\bP_{2|1}}\left[\norm{m(X)}^2|X_1=x_1\right] < C(x_1).  
 \end{equation} 
 Then, $\beta(\cdot)$ is conditionally continuously pathwise differentiable at $\bP_{0,2|1}$ relative to $\sP_{2|1}$, $\bP_{0,1}$-almost surely.
\end{proposition}
Condition~\eqref{eq:apdx_local_moment_bound} bounds the conditional second
moment of $m(X)$ locally over the conditional model.
The neighborhood and bound may depend on $x_1$.
\begin{proof}
Fix $x_1$ for which
\eqref{eq:apdx_local_moment_bound} holds, and write $C=C(x_1)$.
Consider an arbitrary regular conditional parametric submodel
$\set{p_{t,2|1}(x_1,x_2):t\in(-\epsilon,\epsilon)}\subset\sP_{2|1}$. Without loss of generality, pick a sufficiently small $\epsilon$ such that $p_{t,2|1}(x) \in \sO(x_1)$ for all $t \in (-\epsilon, \epsilon)$. By definition, we have that
$$\beta(p_{t,2|1})(x_1) = \int m(x_1,x_2)p_{t,2|1}(x_1,x_2)d\mu_2(x_2).$$
Throughout the proof, we suppress the arguments $(x_1, x_2)$ in functions for simplicity.

In the first step, we prove conditional pathwise differentiability.
Let $\Delta = r_{t,2|1}-r_{0,2|1}-\frac{t}{2}r_{0,2|1}s_{0,2|1}$. Because $p_{t,2|1}$ is regular, 
$$\int \norm{\Delta}^2 d\mu_2(x_2) = \littleO(t^2).$$

We have that
\begin{equation}
\notag
\begin{aligned}
\frac{\beta(p_{t,2|1}) - \beta(p_{0,2|1})}{t} &= t^{-1}\int m\left(p_{t,2|1}-p_{0,2|1}\right)d\mu_2(x_2) \\
&= t^{-1}\int m\left(r_{t,2|1}-r_{0,2|1}\right)\left(r_{t,2|1}+r_{0,2|1}\right)d\mu_2(x_2)\\
&= t^{-1}\int m\left(\frac{t}{2}r_{0,2|1}s_{0,2|1} + \Delta\right)\left(r_{t,2|1}+r_{0,2|1}\right)d\mu_2(x_2) \\
&= \frac{1}{2}\int mr_{0,2|1}s_{0,2|1}\left(r_{t,2|1}+r_{0,2|1}\right)d\mu_2(x_2) + t^{-1}\int m \Delta\left(r_{t,2|1}+r_{0,2|1}\right)d\mu_2(x_2) \\
&= \bE_{\bP_{0,2|1}}[m(X)s_{0,2|1}(X)|X_1=x_1] + \underbrace{\frac{1}{2}\int mr_{0,2|1}s_{0,2|1}\left(r_{t,2|1}-r_{0,2|1}\right)d\mu_2(x_2)}_{\text{I}} \\
&\quad+ \underbrace{t^{-1}\int m \Delta\left(r_{t,2|1}+r_{0,2|1}\right)d\mu_2(x_2)}_{\text{II}}.\\
\end{aligned}
\end{equation}
For the term I, let $\left[s_{0,2|1}\right]_N$ denote the truncation of $s_{0,2|1}$ to $[-N, N]$. Then, for fixed $N$, 
term I can be bounded as,
\begin{equation}
\notag
\begin{aligned}
\norm{\text{I}} &\le \norm{\int mr_{0,2|1}\left(s_{0,2|1}- \left[s_{0,2|1}\right]_N\right)\left(r_{t,2|1}-r_{0,2|1}\right)d\mu_2(x_2)} + \norm{\int mr_{0,2|1} \left[s_{0,2|1}\right]_N\left(r_{t,2|1}-r_{0,2|1}\right)d\mu_2(x_2)} \\
&\le \set{\int\norm{m}^2(r_{t,2|1}-r_{0,2|1})^2d\mu_2(x_2)}^{\frac{1}{2}}\bE_{\bP_{0,2|1}}\left[\norm{s_{0,2|1}(X) - \left[s_{0,2|1}\right]_N(X)}^2|X_1=x_1\right]^{\frac{1}{2}} \\
& + N\set{\int\norm{m}^2p_{0,2|1}d\mu_2(x_2)}^{\frac{1}{2}}
\set{\int(r_{t,2|1}-r_{0,2|1})^2d\mu_2(x_2)}^{\frac{1}{2}}\\
&\le \sqrt{2}\set{\int\norm{m}^2\left(p_{t,2|1} + p_{0,2|1}\right)d\mu_2(x_2)}^{\frac{1}{2}}\bE_{\bP_{0,2|1}}\left[\norm{s_{0,2|1}(X) - \left[s_{0,2|1}\right]_N(X)}^2|X_1=x_1\right]^{\frac{1}{2}} \\
& + N\set{\int\norm{m}^2p_{0,2|1}d\mu_2(x_2)}^{\frac{1}{2}}
\set{\int(r_{t,2|1}-r_{0,2|1})^2d\mu_2(x_2)}^{\frac{1}{2}} \\
&\le 2\sqrt{C}\bE_{\bP_{0,2|1}}\left[\norm{s_{0,2|1}(X) - \left[s_{0,2|1}\right]_N(X)}^2|X_1=x_1\right]^{\frac{1}{2}} + \sqrt{C}N
\set{\int(r_{t,2|1}-r_{0,2|1})^2d\mu_2(x_2)}^{\frac{1}{2}}.
\end{aligned}
\end{equation}
Notice that $\bE_{\bP_{0,2|1}}\left[\norm{s_{0,2|1}(X) - \left[s_{0,2|1}\right]_N(X)}^2|X_1=x_1\right] \to 0$ as $N \to \infty$, and $\set{\int(r_{t,2|1}-r_{0,2|1})^2d\mu_2(x_2)}^{\frac{1}{2}} = \littleO(1)$ as $t \to 0$. Therefore, for any $\delta >0$, we can take a sufficiently large $N$ such that
$$2\sqrt{C}\bE_{\bP_{0,2|1}}\left[\norm{s_{0,2|1}(X) - \left[s_{0,2|1}\right]_N(X)}^2|X_1=x_1\right]^{\frac{1}{2}} < \frac{\delta}{2},$$ 
and further pick a sufficiently small $t$ such that $$\sqrt{C}N
\set{\int(r_{t,2|1}-r_{0,2|1})^2d\mu_2(x_2)}^{\frac{1}{2}} < \frac{\delta}{2}.$$ Therefore, term I is $\littleO(1)$ as $t \to 0$.

The term II is $\littleO(1)$ as $t \to 0$ because
\begin{equation}
\notag
\begin{aligned}
&\norm{\int m \Delta\left(r_{t,2|1}+r_{0,2|1}\right)d\mu_2(x_2)} \\ 
&\le \norm{\int m \Delta r_{t,2|1}d\mu_2(x_2)} + \norm{\int m \Delta r_{0,2|1}d\mu_2(x_2)} \\
&\le \set{\int\norm{m}^2p_{t,2|1}d\mu_2(x_2)}^{\frac{1}{2}}\set{\int \norm{\Delta}^2d\mu_2(x_2)}^{\frac{1}{2}} + \set{\int\norm{m}^2p_{0,2|1}d\mu_2(x_2)}^{\frac{1}{2}}\set{\int \norm{\Delta}^2d\mu_2(x_2)}^{\frac{1}{2}} \\
&\le 2\sqrt{C}\set{\int \norm{\Delta}^2d\mu_2(x_2)}^{\frac{1}{2}}\\
&= \littleO(t).
\end{aligned}
\end{equation}

Combining these results, we have established that
$$\frac{\partial \beta(p_{t,2|1})(x_1)}{\partial t}\Big|_{t=0} = \bE_{\bP_{0,2|1}}\left[m(X)s_{0,2|1}(X)|X_1 = x_1\right].$$
The above step also holds at any $t \in (-\epsilon, \epsilon)$. Hence,
$$\frac{\partial \beta(p_{t,2|1})(x_1)}{\partial t} = \bE_{\bP_{t,2|1}}\left[m(X)s_{t,2|1}(X)|X_1 = x_1\right].$$

In the second step, we prove that the derivative of $\beta(p_{t,2|1})(x_1)$, i.e.,
$$t\longmapsto\bE_{\bP_{t,2|1}}\left[m(X)s_{t,2|1}(X)|X_1 = x_1\right]$$
is continuous at $t=0$. 

We have
\begin{equation}
\notag
\begin{aligned}
&\norm{\int m\left(s_{t,2|1}p_{t,2|1}-s_{0,2|1}p_{0,2|1}\right)d\mu_2(x_2)} \\
&\le \underbrace{\norm{\int mr_{0,2|1}s_{0,2|1}\left(r_{t,2|1}-r_{0,2|1}\right)d\mu_2(x_2)}}_{\text{I}} +  \underbrace{\norm{\int mr_{t,2|1}\left(s_{t,2|1}r_{t,2|1}-s_{0,2|1}r_{0,2|1}\right)d\mu_2(x_2)}}_{\text{III}}.
\end{aligned}
\end{equation}
We have shown that term I is $\littleO(1)$ as $t \to 0$. 

For term III, regularity implies that $\int \norm{s_{t,2|1}r_{t,2|1}-s_{0,2|1}r_{0,2|1}}^2 d\mu_2(x_2) \to 0$. Therefore, III is $\littleO(1)$ as $t \to 0$, because
\begin{equation}
\notag
\begin{aligned}
 &\norm{\int mr_{t,2|1}\left(s_{t,2|1}r_{t,2|1}-s_{0,2|1}r_{0,2|1}\right)d\mu_2(x_2)}\\
 &\le \set{\int\norm{m}^2p_{t,2|1}d\mu_2(x_2)}^{\frac{1}{2}}\set{\int \norm{s_{t,2|1}r_{t,2|1}-s_{0,2|1}r_{0,2|1}}^2 d\mu_2(x_2)}^{\frac{1}{2}} \\
 &\le \sqrt{C}\set{\int \norm{s_{t,2|1}r_{t,2|1}-s_{0,2|1}r_{0,2|1}}^2 d\mu_2(x_2)}^{\frac{1}{2}}.
\end{aligned}
\end{equation}
This completes the proof.
\end{proof}

For conditional moment functionals to be $\sL^2$-pathwise differentiable relative to a locally nonparametric model $\sP_{2|1}$, a sufficient condition is that for $\bP_{0,1}$-almost surely every $x_1$,
$$\sup_{\bP_{2|1} \in \sP_{2|1}}\bE_{\bP_{2|1}}[\norm{m(X)}^2 | X_1=x_1] \le C,$$
for some constant $C < \infty$. This is a direct application of [Example 5]\cite{luedtke2024one}. Also, note that this condition implies \eqref{eq:apdx_local_moment_bound}. 

Combining these results, we have the following corollary.
\begin{corollary}[Tangent space relative to a conditional model under a conditional moment constraint]
\label{cor:apdx_cond_moment_smooth}
Suppose that $\beta(\cdot)$ is a conditional moment functional,  $$\beta(\bP_{2|1})(x_1) = \bE_{\bP_{2|1}}[m(X)|X_1=x_1], \quad \forall x_1,$$
for some measurable function $m(\cdot)$ such that
$$\bE_{\bP_{0,2|1}}\left[\norm{m(X)}^2|X_1=x_1\right] \le C, \text{ and}\quad \Var_{\bP_{0,2|1}}[m(X)|X_1=x_1] \succ 0, \quad \bP_{0,1}-\text{a.s.},$$
for some positive finite constants $C$. Then, 
$$\sT_{\bP_{0,2|1}}\left(\sO_{2|1}^\beta\right) = \sT_{\bP_{0,2|1}}^{\text{pw}}\left(\sO_{2|1}^\beta\right) = \set{s_{0,2|1} \in \sL_0^2(\bP_{0,2|1}): \bE_{\bP_{0,2|1}}[s_{0,2|1}(X)m(X)|X_1] = 0, \bP_{0,1}-\text{a.s.}}.$$
\end{corollary}
\begin{proof}
Define the locally nonparametric conditional model  $\sP_{2|1}$ as the set of conditional distributions $\bP_{2|1}$ such that
$$\bE_{\bP_{2|1}}\left[\norm{m(X)}^2|X_1=x_1\right] \le C, \text{ and}\quad \Var_{\bP_{2|1}}[m(X)|X_1=x_1] \succ 0, \quad \bP_{0,1}-\text{a.s.},$$
Then, $\beta(\cdot)$ is both conditionally pathwise differentiable and $\sL^2$-pathwise differentiable at $\bP_{0,2|1}$ relative to $\sP_{2|1}$, and the result follows from applying Theorem~\ref{thm:apdx_nonpar_ISS_tangent}.
\end{proof}

\section{Proof of Theorem~\ref{thm:efficiency_ideal}}
\label{sec:apdx_efficiency_ideal}
For each $k\in[K]$, define the constraint model
$$\sPkconG
:=
\set{
\bP_{k\mid k-1}:
\betak(\bP_{k\mid k-1})(\lxbar_{k-1})=\betakzero(\lxbar_{k-1}),
\quad \Pk-\text{a.s.}
},$$
which consists of all conditional distributions whose $\betak(\cdot)$ values equal $\betakzero(\lxbar_{k-1})$. Throughout this section, we use the shorthand
$$\Gkzero(\lxbar_k)
:=
\Gk\left(x_k;\Pkcon(\lxbar_{k-1})\right), \quad \vp(x):= \vp(x;\Pstar),$$
and
$$\sT_k^{\betak} :=  \sT_{\Pkcon}\left(\sPkconG\right), \quad 
\sT_k^{\text{ideal}}
:=
\sT_{\Pkcon}\left(\sPkcon\cap\sPkconG\right).$$

Recall Assumption~\ref{asu:path_cont_diff}(i). Let $\Tilde{G}_0^{(k)}$ denote the conditional efficient influence function of $\betak(\cdot)$ at $\Pkcon$ relative to $\Tilde{\sP}_{k|k-1}$. Then, it is also a conditional influence function of $\betak(\cdot)$ at $\Pkcon$ relative to $\sPkcon$, and satisfies
\begin{equation}
\label{eq:apdx_difference_cEIF_orthogonal}
\bE_{\Pkcon}\set{\skcon(\xbar_k)\left[\Tilde{G}_0^{(k)}(\xbar_k)-\Gkzero(\xbar_k)\right]|\xbar_{k-1}= \lxbar_{k-1}} = 0, \quad \Pk-\text{a.s.},
\end{equation}
for all $\skcon \in \tanPkcon$. Further, by Assumption~\ref{asu:path_diff}, 
$$\bE_{\Pkcon}\set{\Tilde{G}_0^{(k)}(\xbar_k)\Tilde{G}_0^{(k)}(\xbar_k)^\top|\xbar_{k-1} = \lxbar_{k-1}} \succ 0, \quad \Pk-\text{a.s.}.$$

Consider $n$ i.i.d. observations of $X$ sampled from $\Pstar \in \sP$. In the ideal setting, the source distributions $\set{\Qkrj}_{r=1}^R$ are known. By Assumption~\ref{asu:exchangeable}, they determine the values of the exchangeable functionals $\set{\betakr(\cdot)}_{r=1}^R$ (and hence $\set{\betak(\cdot)}_{k=1}^K$) at the target conditional distributions. Without loss of generality, we subtract these known values and retain
the notation $\betak(\cdot)$ for the centered functionals throughout
this section. This centering leaves their conditional gradients
unchanged, and the restrictions become
\begin{equation}
\label{eq:conditional_functional_restriction}
\betak\left(\Pkcon\right)(\lxbar_{k-1}) = \betakzero(\lxbar_{k-1}) = 0, \quad \Pk-\text{a.s.}.
\end{equation}
By Assumption~\ref{asu:var_indep}, the target model is
$\sP=\bigotimes_{k=1}^K\sPkcon$, whereas the model incorporating the
known functional values becomes
\begin{equation}
\label{eq:apdx_reduced_model}
\sP^{\text{ideal}}
:=
\bigotimes_{k=1}^K
\left(\sPkcon\cap\sPkconG\right).
\end{equation}
Thus, $\Pstar\in\sP^{\mathrm{ideal}}\subset\sP$.

First, we characterize the tangent relative to the conditional model $\sP_{\text{ideal}}$.  
\begin{proposition}[Tangent space relative to $\sP^{\text{ideal}}$]
\label{prop:apdx_ISS_tangent}
Suppose that  Assumption~\ref{asu:var_indep}(i), ~\ref{asu:path_diff}(i) ~\ref{asu:path_cont_diff}(i) and~\ref{asu:initial_model_class}(i) hold. Then, for each $k \in [K]$,
\begin{equation}
\label{eq:apdx_tangent_reduced_k}
\scalebox{1}{$\sT_k^{\text{ideal}} = \set{\skcon \in \tanPkcon: \bE_{\Pkcon}\left[\skcon(\xbar_k)\Gkzero(\xbar_k)\mid \xbar_{k-1} = \lxbar_{k-1}\right]=0, \Pk-\text{a.s.}},$}
\end{equation}
and $\sT_{\Pstar}\left(\sP^{\text{ideal}}\right)=\bigoplus_{k=1}^K\sT_k^{\text{ideal}}.$
\end{proposition}
\begin{proof}
For either class of conditional models considered in this
proposition,
$$
\tanPkcon
=
\sT_{\Pkcon}^{\text{pw}}(\sPkcon),$$
where the marginal is fixed at $\Pk$. This equality holds by definition when $\sPkcon$ is locally
nonparametric and by
Theorem~\ref{thm:apdx_nonpar_ISS_tangent} when
$\sPkcon=\sO_{k|k-1}^{A^{(k)}}$.
Consequently, finite linear combinations of elements of $\tanPkcon$
with measurable coefficients depending on $\xbar_{k-1}$ also
belong to $\tanPkcon$, provided that the resulting functions
are square-integrable under $\Pstar$.
We use this property in the projection argument below.

The direct sum follows from variational independence. It remains to establish \eqref{eq:apdx_tangent_reduced_k} for each $k$.

First, we show that $\sT_k^{\text{ideal}}$ is a subset of the right hand side of \eqref{eq:apdx_tangent_reduced_k}. Let 
$$\set{\Bar{p}_{0,k-1}p_{t,k|k-1}(\lxbar_k): t \in (-\epsilon, \epsilon)}$$ be a regular parametric submodel of $\set{\Pk} \otimes \left(\sPkcon\cap\sPkconG\right)$ at $\Pkcon$ with score function $\skcon$. Then, $\skcon \in \tanPkcon$ because this is a submodel of $\set{\Pk} \otimes \sPkcon$. Because it is also a submodel of $\set{\Pk} \otimes \sPkconG$, by Theorem~\ref{thm:apdx_nonpar_ISS_tangent}, 
$\skcon$ also satisfies 
$$\bE_{\Pkcon}\left[\skcon(\xbar_k)\Tilde{G}_0^{(k)}(\xbar_k)|\xbar_{k-1} = \lxbar_{k-1}\right] = 0.$$
Therefore, by \eqref{eq:apdx_difference_cEIF_orthogonal},
$$\bE_{\Pkcon}\left[\skcon(\xbar_k)\Gkzero(\xbar_k)|\xbar_{k-1} = \lxbar_{k-1}\right] = 0.$$

For the reverse direction, suppose that $\skcon \in \tanPkcon$ and satisfies 
$$\bE_{\Pkcon}\left[\skcon(\xbar_k)\Gkzero(\xbar_k)|\xbar_{k-1} = \lxbar_{k-1}\right] = 0.$$
Then, by \eqref{eq:apdx_difference_cEIF_orthogonal},
$$\bE_{\Pkcon}\left[\skcon(\xbar_k)\Tilde{G}_0^{(k)}(\xbar_k)|\xbar_{k-1} = \lxbar_{k-1}\right] = 0,$$
and hence $\skcon \in \sT^{\betak}_k$ by Theorem~\ref{thm:apdx_nonpar_ISS_tangent}. When $\sPkcon$ is a locally nonparametric model, the proof is the same as that of Theorem~\ref{thm:apdx_nonpar_ISS_tangent}. Hence, we only prove the result for the case where $\sPkcon = \sO^{A^{(k)}}_{k|k-1}$. Let $H^{(k)}_0$ denote the efficient conditional influence function of $A^{(k)}$ at $\Pkcon$ relative to $\Tilde{\sP}_{k|k-1}$. Then, by Theorem~\ref{thm:apdx_nonpar_ISS_tangent}, $\skcon \in \tanPkcon$ is equivalent to 
$$\bE_{\Pkcon}\left[\skcon(\xbar_k)H_0^{(k)}(\xbar_k)|\xbar_{k-1} = \lxbar_{k-1}\right] = 0.$$
Hence, it follows that 
$$\bE_{\Pkcon}\left[\skcon(\xbar_k)\left(H_0^{(k)}, \Tilde{G}_0^{(k)}\right)(\xbar_k)|\xbar_{k-1} = \lxbar_{k-1}\right] = 0,$$
where $\left(H_0^{(k)}, \Tilde{G}_0^{(k)}\right)$ is the conditional efficient influence function of $(A^{(k)}, B^{(k)})$ at $\Pkcon$ relative to $\Tilde{\sP}_{k|k-1}$. By Theorem~\ref{thm:apdx_nonpar_ISS_tangent} again, it follows that
$\skcon \in \sT_{\Pkcon}\left(\sO_{k|k-1}^{((A^{(k)}, B^{(k)}))}\right)$,
where $\sO_{k|k-1}^{((A^{(k)}, B^{(k)}))}$ is just $\sPkcon\cap\sPkconG$ by definition. Therefore, $\skcon \in \sT_k^{\text{ideal}}$.
\end{proof}

We now consider the projection onto the tangent space $\sT_{\Pstar}\left(\sP^{\text{ideal}}\right)$. We first state a useful result.
\begin{lemma}[The conditional Pythagorean theorem]
\label{lem:apdx_pythagorean}
Let $f(X)$ and $g(X)$ denote two vector-valued measurable functions such that
$\bE[\norm{f(X)}^2|X_1=x_1] < \infty$, $\bE[\norm{g(X)}^2|X_1=x_1] < \infty$ and $0 \prec \bE[g(X)g(X)^\top|X_1=x_1] \prec \infty$ hold $\bP_{0,1}$- almost surely. Denote
$\*B(x_1) = \bE_{\bP_{0,2|1}}[f(X)g(X)^\top|X_1=x_1]\bE_{\bP_{0,2|1}}[g(X)g(X)^\top|X_1=x_1]^{-1}$. Then
$$\bE_{\bP_{0,2|1}}
\set{\left[f(X)-B(x_1)g(X)\right] g(X)^\top|X_1=x_1} = 0,\quad \bP_{0,1}-\text{a.s.}.$$
\end{lemma}

Because it is the direct sum of $\sT_k^{\text{ideal}}$ over $k \in [K]$, it remains to separately consider the projection onto $\sT_k^{\text{ideal}}$ for each $k$. The projection onto each $\sT_k^{\text{ideal}}$ is characterized by the next lemma.
\begin{lemma}[The projection operator onto $\sT_k^{\text{ideal}}$]
\label{lem:apdx_projection_G}
Under the conditions of
Proposition~\ref{prop:apdx_ISS_tangent}, 
for each $k \in [K]$, let $\skcon$ be any element of $\tanPkcon$. Then,
\begin{equation}
\label{eq:projection_reduced_tangent_space}
\Pi\left(\skcon(\lxbar_k)\mid\sT_k^{\text{ideal}}\right) = \skcon(\lxbar_k) - \*B^{(k)}(\lxbar_{k-1})\Gkzero(\lxbar_{k}),
\end{equation}
where
\begin{equation}
\label{eq:regression_coef}
\*B^{(k)}(\lxbar_{k-1}) = \bE_{\Pkcon}\left[\skcon(\xbar_k)\Gkzero(\xbar_k)^\top\mid \xbar_{k-1} = \lxbar_{k-1}\right] \Sigmak(\lxbar_{k-1})^{-1}.
\end{equation}
\end{lemma}
\begin{proof}
In the first step, we show that 
$\skcon(\lxbar_k) - \*B^{(k)}(\lxbar_{k-1})\Gkzero(\lxbar_{k}) \in \sT_k^{\text{ideal}}$. 
Recall that $\Gkzero$ is the conditional efficient influence function of $\betak$ relative to $\sPkcon$ at $\Pkcon$. Then, each component of $\Gkzero$ belongs to $\tanPkcon$. Because $\skcon \in \tanPkcon$, and by the equality $
\tanPkcon
=
\sT_{\Pkcon}^{\text{pw}}(\sPkcon)$ noted in the proof of
Proposition~\ref{prop:apdx_ISS_tangent}, $\skcon(\lxbar_k) - \*B^{(k)}(\lxbar_{k-1})\Gkzero(\lxbar_{k}) \in \tanPkcon$. By Lemma~\ref{lem:apdx_pythagorean}, 
$$\bE_\Pkcon\set{\left[\skcon(\xbar_k) - \*B^{(k)}(\xbar_{k-1})\Gkzero(\xbar_k)\right]\Gkzero(\xbar_k)^\top\mid \xbar_{k-1} = \lxbar_{k-1}} = 0,$$
which shows that
$\skcon(\lxbar_k) - \*B^{(k)}(\lxbar_{k-1})\Gkzero(\lxbar_{k}) \in \sT_k^{\betak}$. Then, because $\tanPkcon \cap \sT_k^{\betak} \subset \sT_k^{\text{ideal}}$, 
it follows that $\skcon(\lxbar_k) - \*B^{(k)}(\lxbar_{k-1})\Gkzero(\lxbar_{k}) \in \sT_k^{\text{ideal}}$.

Next we show that, for any $f(\lxbar_k) \in \sT_k^{\text{ideal}}$, $$\bE_{\Pkcon}\set{\left(\skcon(\xbar_k) - \left[\skcon(\xbar_k) - \*B^{(k)}(\lxbar_{k-1})\Gkzero(\xbar_{k})\right]\right)f(\xbar_k)|\xbar_{k-1}=\lxbar_{k-1}} = 0.$$
This follows because $\skcon(\lxbar_k) - \left[\skcon(\lxbar_k) - \*B^{(k)}(\lxbar_{k-1})\Gkzero(\lxbar_{k})\right] = \*B^{(k)}(\lxbar_{k-1})\Gkzero(\lxbar_{k})$, and for any $f \in \sT_k^{\betak}$, $\bE\left[f(\xbar_k)\Gkzero(\xbar_k)\mid \xbar_{k-1}=\lxbar_{k-1}\right] = 0$ $\Pk$-almost surely by Proposition~\ref{prop:apdx_ISS_tangent}. This completes the proof.
\end{proof}

The following decomposition identifies the component of the
target-only efficient influence function in each conditional tangent space.
\begin{lemma}
\label{lem:adpx_EIF_decomposition}
Under the conditions of
Proposition~\ref{prop:apdx_ISS_tangent}, 
\begin{equation}
\label{eq:EIF_decomposition}
\varphi(x) = \sum_{k=1}^K\phi_k(\lxbar_k),
\end{equation}
where
\begin{equation}
\label{eq:conditional_EIF}
\phi_k(\lxbar_k) = \bE_{\Pstar}[\varphi(X)\mid \xbar_k = \lxbar_k] - \bE_{\Pstar}[\varphi(X)\mid \xbar_{k-1} = \lxbar_{k-1}],
\end{equation}
for $k > 1$, and $\phi_1(x_1) = \bE_{\Pstar}[\varphi(X)\mid X_1 = x_1]$. Each coordinate of $\phi_k$ belongs to $\tanPkcon$.
\end{lemma}
\begin{proof}
Each coordinate of $\vp$ belongs to $\sT_{\Pstar}(\sPkcon)$. By Assumption~\ref{asu:var_indep}, $\sT_{\Pstar}(\sP)$ can be written as the direct sum
$\sT_{\Pstar}(\sP) = \bigoplus_{k=1}^K \tanPkcon$. 
Therefore, by the direct sum decomposition, component-wise, $\vp(x)$ can be expressed uniquely as the sum of $K$ elements where each $k$th element belongs to $\tanPkcon$.

By construction, for each $k$, we have that
$\bE_{\Pstar}[\phi_k(\xbar_k)\mid \xbar_{k-1}=\lxbar_{k-1}] = 0$. Because each $\tanPkcon$ is a subspace of $\sL^2_{0}\left(\Pkcon\right)$, $\vp(x) = \sum_{k=1}^K\phi_k(\lxbar_k)$ is the unique representation of $\vp(x)$ such that $\phi_k \in \tanPkcon$ for each $k \in [K]$. 
\end{proof}

We are now ready to derive the efficient influence function relative to the model \eqref{eq:apdx_reduced_model}.
\begin{theorem}[Efficient influence function in the ideal setting] 
Suppose that Assumptions~\ref{asu:var_indep}(i),
~\ref{asu:path_diff}(i), ~\ref{asu:path_cont_diff}(i), and~\ref{asu:initial_model_class}(i) hold.  Then, the efficient influence function of $\theta(\cdot)$ at $\Pstar$ relative to $\sP^{\text{ideal}}$ is 
\begin{equation}
\label{eq:EIF_ideal_setting}
\begin{aligned}
\varphi_{\text{ideal}}(x) &= \sum_{k=1}^K\left[\phi_k(\lxbar_k) - \Ak(\lxbar_{k-1})\Sigmak(\lxbar_{k-1})^{-1}\Gkzero(\lxbar_{k})\right] \\
&= \varphi(x) - \sum_{k=1}^K\Ak(\lxbar_{k-1})\Sigmak(\lxbar_{k-1})^{-1}\Gkzero(\lxbar_{k}),
\end{aligned}
\end{equation}
where $\Ak$ is defined as \eqref{eq:A_matrix}, and $\Sigmak$ is defined as \eqref{eq:conditional_var}.
\end{theorem}
\begin{proof}
Because $\sP^{\text{ideal}} \subset \sP$, and $\vp(x)$ is an influence function of $\theta(\cdot)$ at $\Pstar$ relative to $\sP$, it is also an influence function at $\Pstar$ relative to $\sP^{\text{ideal}}$. It then remains to show that $\varphi_{\text{ideal}}$ is the projection of $\vp$ onto $\sT_{\Pstar}\left(\sP^{\text{ideal}}\right)$. 

By Lemma~\ref{lem:adpx_EIF_decomposition} and Proposition~\ref{prop:apdx_ISS_tangent}, it remains to consider the projection of $\phi_k(\lxbar_k)$ onto the tangent space \eqref{eq:apdx_tangent_reduced_k} separately for each $k$ and sum over $k \in [K]$. By Lemma~\ref{lem:apdx_projection_G}, the projection of $\phi_k(\lxbar_k)$ onto \eqref{eq:apdx_tangent_reduced_k} is  $\phi_k(\lxbar_k) - \bE_{\Pkcon}\left[\phi_k(\xbar_k)\Gkzero(\xbar_k)^\top|\xbar_{k-1} = \lxbar_{k-1}\right]\Sigmak(\lxbar_{k-1})^{-1}\Gkzero(\lxbar_{k})$.
Then, because $\bE_{\Pkcon}[\Gkzero(\xbar_k)\mid \xbar_{k-1} = \lxbar_{k-1}] = 0$, we have
\begin{equation}
\notag
\begin{aligned}
&\bE_\Pkcon\left[\phi_k(\xbar_k)\Gkzero(\xbar_k)^\top|\xbar_{k-1} = \lxbar_{k-1})\right] \\
&= \bE_\Pkcon\left[\bE_{\Pstar}[\vp(X)\mid \xbar_k]\Gkzero(\xbar_k)^\top\mid \xbar_{k-1} = \lxbar_{k-1}\right] \\
&= \bE_{\Pkcon}\left[\bE_{\Pstar}\left[\vp(X)\Gkzero(\xbar_k)^\top\mid \xbar_k\right]\mid \xbar_{k-1} = \lxbar_{k-1}\right] \\
&= \Ak(\lxbar_{k-1}).
\end{aligned}
\end{equation}

To calculate the asymptotic variance, let
$$D_k
=
\Ak(\xbar_{k-1})
\Sigmak(\xbar_{k-1})^{-1}
\Gkzero(\xbar_k).$$
Each coordinate of $D_k$ belongs to $\tanPkcon$, so the $D_k$ are
mutually orthogonal. Moreover,
$\varphi-\varphi_{\text{ideal}}=\sum_{k=1}^K D_k$ is
orthogonal to $\sT_{\Pstar}\left(\sP^{\text{ideal}}\right)$ and hence to $\varphi_{\mathrm{ideal}}$. Thus,
$$
\Var_{\Pstar}[\varphi(X)]
=
\Var_{\Pstar}[\varphi_{\mathrm{ideal}}(X)]
+
\sum_{k=1}^K\bE_{\Pstar}\left[D_kD_k^\top\right].$$
Finally,
$$
\bE_{\Pstar}\left[D_kD_k^\top\right]
=
\bE_\Pk\left[
\Ak(\xbar_{k-1})
\Sigmak(\xbar_{k-1})^{-1}
\Ak(\xbar_{k-1})^\top
\right].
$$
Consequently,
$$
\Var_{\Pstar}[\varphi_{\mathrm{ideal}}(X)]
=
\Var_{\Pstar}[\varphi(X)] -
\sum_{k=1}^K
\bE_\Pk\left[
\Ak(\xbar_{k-1})
\Sigmak(\xbar_{k-1})^{-1}
\Ak(\xbar_{k-1})^\top
\right].$$
This is \eqref{eq:efficiency_ideal}, completing the proof of
Theorem~\ref{thm:efficiency_ideal}.
\end{proof}

\section{Proof of  Theorem~\ref{thm:efficiency}}
\label{sec:apdx_efficiency}
In this section, we prove Theorem~\ref{thm:efficiency} following the framework of semiparametric efficiency theory for non-identically distributed data \citep{mcneney1998asymptotic, mcneney2000application, bickel2001inference}. 

\paragraph{Additional notations.} 
We consider one data unit to be $\left(X_\Target, \set{\xbar_{k,\Source}}_{r=1}^R\right)$ which consists of one observation from the target distribution and one from each source distribution. This is a random variable on the  product probability space
$$\left(\sX \times \left(\prod_{r=1}^R \Bar{\sX}_{k(r)}\right), \sF \otimes \left(\bigotimes_{r=1}^R \Bar{\sF}_{k(r)}\right),  \Pstar \times \left(\prod_{r=1}^R\Qkrj\right)\right),$$
where $\sF$ and $\Bar{\sF}_{k(r)}$ are suitable $\sigma$-algebras. Let $\nu_0 := \Pstar \times \left(\prod_{r}^{R}\Qkrj\right)$ denote the probability distribution for one data unit. Following the partition of $X$, we write $\nu_0 = \prod_{k=1}^K\nu_{0,k}$, where $\nu_{0,k} = \Pkcon \times \left[\prod_{r \in \sR_k}\left(\Qk \times \Qkcon\right)\right]$. By Assumption~\ref{asu:var_indep}, the model for $\nu_0$ can be expressed as $\sP \otimes \left[\otimes_{r=1}^R\left(\sQk \otimes \sQkcon\right)\right]$, which we denote as $\sS$ for simplicity. Then, $\sS$ also satisfies variational independence: $\sS = \otimes_{k=1}^K\sS_k$, where $\sS_k = \sPkcon \otimes \left[\otimes_{r \in \sR_k}\left(\sQk \otimes \sQkcon\right)\right]$ is the model for $\nu_{0,k}$. 
The empirical distribution of the full data is
$\nu_n = \bP_n \times \left(\prod_{r}^R\bQ^{(r)}_{ n_{r}}\right)$, 
where $\bP_n$ is the empirical distribution of the  target data, and $\bQ^{(r)}_{ n_{r}}$ is the empirical distribution of the $r$th source data. Throughout this section, we assume that $\gamma_r \in (0,\infty)$ for each $r \in [R]$.

\paragraph{Parametric submodel, score function, and information matrix.} 
In the first step, we define these notions in our external borrowing setting, following Section 3 of \cite{bickel2001inference}. 
\begin{definition}[Regular parametric submodels]
\label{def:apdx_submodel}
We say that $\set{\frac{d\nu_t}{d\mu} = p_t \times \prod_{r=1}^Rq^{(r)}_t: t \in (-\epsilon, \epsilon)}$ is a regular parametric submodel of $\sS$ if 
\begin{enumerate}
    \item[(i)]  $\set{p_t:t \in (-\epsilon, \epsilon)}$ is a regular parametric submodel of $\sP$;
    \item[(ii)]  For each $r \in [R]$, $\set{q^{(r)}_t: t \in (-\epsilon, \epsilon)}$ is a regular parametric submodel of $\sQ^{(r)}$;
    \item[(iii)] For each $r \in [R]$, $$\betakr\left(\Bar{p}_{t,k(r)|k(r)-1}\right)(\lxbar_{k(r)-1}) = \betakr\left(\Bar{q}^{(r)}_{t,k(r)|k(r)-1}\right)(\lxbar_{k(r)-1}), \quad \Qk-\text{a.s.},$$ for all $t \in (-\epsilon, \epsilon)$.
\end{enumerate}
\end{definition}
Here, (iii) follows from the exchangeability assumption.

The next lemma establishes local asymptotic normality under our external borrowing setting, which gives rise to the definitions of score function and information matrix. 
\begin{lemma}[Local asymptotic normality]
\label{lem:apdx_LAN}
For any regular parametric submodel $\set{\frac{d\nu_t}{d\mu} = p_t \times \prod_{r=1}^Rq^{(r)}_t: t \in (-\epsilon, \epsilon)}$ of $\sS$ and any $h_n \to h \in \bR^p$,
\begin{equation}
\begin{aligned}
&\log\left(\frac{d\nu_{\frac{h_n}{\sqrt{n}}}}{d\nu_0}\right) = \log\left(\frac{p_{\frac{h_n}{\sqrt{n}}}^n \times \prod_{r=1}^R\left(q^{(r)}_{\frac{h_n}{\sqrt{n}}}\right)^{n_r}}{p_{0}^n \times \prod_{r=1}^R\left(q^{(r)}_{0}\right)^{n_r}}\right) \\
&= h^\top \sqrt{n}\left(\nu_n - \nu_0 \right)\left(s_0(x_\Target) + \sum_{r=1}^R\gamma_{r}s_0^{(r)}\left(\lxbar_{k(r),\Source}\right)\right) - \frac{1}{2}h^\top\*I_0h + \littleO_p(1),
\end{aligned}
\end{equation}
where $s_0(x)$ is the score function of $p_t$ at $t=0$, $s_0^{(r)}(\Bar{x}_{k(r)})$ is the score function of $q^{(r)}_t$ at $t=0$, and 
\begin{equation}
\*I_0 = \Var_{\Pstar}[s_0(X)] + \sum_{r=1}^R\gamma_{r}\Var_{\Qkrj}\left[s_0^{(r)}\left(\xbar_{k(r)}\right)\right].
\end{equation}
Moreover, $\nu_{\frac{h_n}{\sqrt{n}}}$ and $\nu_0$ are mutually contiguous.
\end{lemma}
\begin{proof}
The result follows immediately by applying
\citet[Theorem 7.2]{van2000asymptotic} separately to the
target and each source distribution:
$$\log\left(\frac{
p^n_{\frac{h_n}{\sqrt{n}}}}{p_{0}^n}\right) = h^\top \sqrt{n}\left(\bP_n - \Pstar \right)s_0(x) - \frac{1}{2}h^\top\Var_{\Pstar}[s_0(X)]h + \littleO_p(1);$$
\begin{equation}
\notag
\begin{aligned}
 \log\left(\frac{
\left(q^{(r)}_{\frac{h_n}{\sqrt{n}}}\right)^{n_r}}{
\left(q^{(r)}_{0}\right)^{n_r}}\right) &= h^\top \frac{\sqrt{n_r}}{\sqrt{n}}\sqrt{n_r}\left(\bQ^{(r)}_{n_r} - \Qkrj \right)s_0^{(r)}\left(\lxbar_{k(r)}\right) - \frac{n_r}{2n}h^\top\Var_{\Qkrj}\left[s_0^{(r)}\left(\xbar_{k(r)}\right)\right]h + \littleO_p(1)\\
&= h^\top \sqrt{n_r}\sqrt{\gamma_{r}}\left(\bQ^{(r)}_{n_r} - \Qkrj \right)s_0^{(r)}\left(\lxbar_{k(r)}\right) - \frac{\gamma_{r}}{2}h^\top\Var_{\Qkrj}\left[s_0^{(r)}\left(\xbar_{k(r)}\right)\right]h + \littleO_p(1).
\end{aligned}
\end{equation}
Combining these results, we have, 
\begin{equation}
\notag
\begin{aligned}
&\log\left(\frac{p_{\frac{h_n}{\sqrt{n}}}^n \times \prod_{r=1}^R\left(q^{(r)}_{\frac{h_n}{\sqrt{n}}}\right)^{n_r}}{p_{0}^n \times \prod_{r=1}^R\left(q^{(r)}_{0}\right)^{n_r}}\right) \\
&= \log\left(\frac{p^n_{\frac{h_n}{\sqrt{n}}}}{p_{0}^n}\right) + \sum_{r=1}^R\log\left(\frac{
\left(q^{(r)}_{\frac{h_n}{\sqrt{n}}}\right)^{n_r}}{
\left(q^{(r)}_{0}\right)^{n_r}}\right)\\
&= h^\top \sqrt{n}\left(\bP_n - \Pstar \right)s_0(x_\Target) + h^\top \sqrt{n_r}\sqrt{\gamma_{r}}\left(\bQ^{(r)}_{n_r} - \Qkrj \right)s_0^{(r)}\left(\lxbar_{k(r),\Source}\right)\\
&\quad - \frac{1}{2}h^\top\Var_{\Pstar}[s_0(X)]h - \frac{\gamma_{r}}{2}h^\top\Var_{\Qkrj}\left[s_0^{(r)}\left(\xbar_{k(r)}\right)\right]h + \littleO_p(1)\\
&= h^\top \sqrt{n}\left(\nu_n -\nu_0 \right)\left(s_0(x_\Target) + \sum_{r=1}^R\gamma_{r}s_0^{(r)}\left(\lxbar_{k(r),\Source}\right)\right) - \frac{1}{2}h^\top\*I_0h + \littleO_p(1).
\end{aligned}
\end{equation}
The convergence in distribution then follows from the central limit theorem and independence, and contiguity follows from Le Cam’s first lemma.
\end{proof}
Lemma~\ref{lem:apdx_LAN} enables us to define score functions and information matrices under our external borrowing setting. Define the score function $l_0: \sX \times \left(\prod_{r=1}^R \Bar{\sX}_{k(r)}\right) \to \bR$ as:
$$l_0\left(x_\Target, \set{\lxbar_{k(r), \Source}}_{r=1}^R\right) := s_0(x_\Target) + \sum_{r=1}^R\gamma_{r}s_0^{(r)}\left(\lxbar_{k(r),\Source}\right),$$
where $s_0$ is the score function of an one-dimensional regular parametric model at $\Pstar$, and each $s_0^{(r)}$ is the score function of an one-dimensional  regular parametric model at $\Qkrj$. The $\sL^2$-space containing $l_0$ is therefore
\begin{equation}
\sH := \set{s_0(x_\Target) + \sum_{r=1}^R\gamma_{r}s^{(r)}_0(\lxbar_{k(r), \Source}): s_0 \in \lpzero(\Pstar), s^{(r)}_0 \in \lpzero\left(\Qkrj\right)}   
\end{equation}
with the inner product
\begin{equation}
\begin{aligned}
&\left\langle   f(x_\Target) + \sum_{r=1}^R\gamma_{r}f^{(r)}(\lxbar_{k(r), \Source}), g(x_\Target) + \sum_{r=1}^R\gamma_{r}g^{(r)}(\lxbar_{k(r), \Source}) \right\rangle_\sH  \\
&= \left\langle f, g \right\rangle_{\sL^2_{0}(\Pstar)} + \sum_{r=1}^R\gamma_{r}\left\langle f^{(r)}, \left(g^{(r)}\right) \right\rangle_{\sL^2_{0}\left(\Qkrj\right)}.
\end{aligned}
\end{equation}
It is not hard to verify that $\sH$ is a separable Hilbert space with inner product $\langle \cdot, \cdot \rangle_\sH$. By definition, $l_0 \in \sH$, and the Fisher information $\*I_0$ can then be expressed as $\*I_0 = \langle l_0, l_0 \rangle_\sH$. 

Given the partition of $X$ and the factorizations $\Pstar = \prod_{k=1}^K\Pkcon$ and $\Qkrj = \Qk\Qkcon$, the space $\sL^2_{p,0}(\Pstar)$ can be decomposed as the direct sum $\sL^2_{0}(\Pstar) = \bigoplus_{k=1}^K\sL^2_{0}(\Pkcon)$, and similarly $\sL^2_{0}\left(\Qkrj\right) = \sL^2_{0}\left(\Qk\right) \bigoplus \sL^2_{0}\left(\Qkcon\right)$. As a consequence, $\sH$ admits a corresponding direct sum decomposition.
\begin{lemma}
\label{lem:apdx_direct_sum}
$\sH$ can be written as the direct sum $\sH = \bigoplus_{k=1}^K\sH_k$, where
\begin{equation}
\label{eq:apdx_Hk}
\begin{aligned}
\sH_k 
&= \Bigg{\{}\skcon(\lxbar_{k,\Target}) + \sum_{r \in \sR_k}\gamma_{r}\skrjcon\left(\lxbar_{k,\Source}\right), \skcon \in \sL^2_0(\Pkcon), \skrjcon\in  \sL^2_0\left(\bQ_{0,k|k-1}^{(r)}\right)\Bigg{\}}\\
&\quad \bigoplus \set{\sum_{r\in\sR_k}\gamma_{r}\skrj(\lxbar_{k-1, \Source}), \skrj \in  \sL^2_0\left(\Bar{\bQ}_{0,k-1}^{(r)}\right)}.
\end{aligned}
\end{equation}
\end{lemma}

\paragraph{Tangent space.} Next, we characterize the tangent space in our external borrowing setting, which is the key step to establish the efficiency bound. The general definition of tangent space for non-identically distributed data can be found in Definition 2 of \cite{bickel2001inference}. 

By definition, the tangent space $\sT_{\nu_0}(\sS)$ is a subspace of $\sH$. By Lemma~\ref{lem:apdx_direct_sum}, we have the decomposition $\sH = \oplus_{k=1}^K\sH_k$. Hence, $\sT_{\nu_0}(\sS) = \oplus_{k=1}^K\sT_{\nu_{0,k}}(\sS_k)$ where $\sT_{\nu_{0,k}}(\sS_k) \subset \sH_k$ for each $k$. We first characterize $\sT_{\nu_{0,k}}(\sS_k)$. 

As in the proof of Theorem~\ref{thm:efficiency_ideal}, we define the constraint models: for each $k \in [K]$,
$$\sPkconG := \set{\bP_{k\mid k-1}: \betak\left(\bP_{k \mid k-1}\right)(\lxbar_{k-1}) = \betakzero(\lxbar_{k-1}), \Pk-\text{a.s.}},$$
and, for each $r \in [R]$,
$$\sQkcong := \set{\bQ_{k\mid k-1}: \betakr\left(\bQ_{k \mid k-1}\right)(\lxbar_{k-1}) = \betakrzero(\lxbar_{k-1}), \Qk-\text{a.s.}}.$$ 
These are conditional models of the target distribution with known values of $\set{\betak(\cdot)}_{k=1}^K$ and the conditional models of each source distribution with known values of $\set{\betakr}_{r=1}^R$, respectively.

We use the shorthand
$$\Gkzero(\lxbar_k)
:=
\Gk\left(x_k;\Pkcon(\lxbar_{k-1})\right), \quad \gkrjzero\left(\lxbar_{k(r)}\right) := \gkrj\left(x_{k(r)};\Qkcon\left(\lxbar_{k(r)-1}\right)\right).$$
In addition, for each $r \in \sR_k$, let $\Gkrzero(\lxbar_k)$ (which is a  $\bR^{p_r}$-valued function) denote the components of $\Gkzero(\lxbar_k)$ that correspond to $\betakr(\cdot)$, i.e., $\Gkrzero(\lxbar_k)$ is the conditional efficient influence function of $\betakr(\cdot)$ relative to $\sPkcon$ at $\Pkcon$. 

For each $k \in [K]$, define
$$\sT_k^{\betak} :=  \sT_{\Pkcon}\left(\sPkconG\right), \quad 
\sT_k^{\text{ideal}}
:=
\sT_{\Pkcon}\left(\sPkcon\cap\sPkconG\right).$$
Similarly, for each $r \in [R]$, define
$$\sT_{(r)}^{\betakr} :=  \sT_{\Qkcon}\left(\sQkcong\right), \quad 
\sT_{(r)}^{\text{ideal}}
:=
\sT_{\Qkcon}\left(\sQkcon\cap\sQkcong\right).$$

Recall Assumption~\ref{asu:path_cont_diff}. Let $\Tilde{G}_0^{(k)}$ denote the conditional efficient influence function of $\betak(\cdot)$ at $\Pkcon$ relative to $\Tilde{\sP}_{k|k-1}$. Then, it is also a conditional influence function of $\betak(\cdot)$ at $\Pkcon$ relative to $\sPkcon$, and satisfies
\begin{equation}
\label{eq:apdx_difference_cEIF_orthogonal_1}
\bE_{\Pkcon}\set{\skcon(\xbar_k)\left[\Tilde{G}_0^{(k)}(\xbar_k)-\Gkzero(\xbar_k)\right]|\xbar_{k-1}} = 0, \quad \Pk-\text{a.s.},
\end{equation}
for all $\skcon \in \tanPkcon$. Further, by Assumption~\ref{asu:path_diff}, 
$$\bE_{\Pkcon}\set{\Tilde{G}_0^{(k)}(\xbar_k)\Tilde{G}_0^{(k)}(\xbar_k)^\top|\xbar_{k-1}} \succ 0, \quad \Pk-\text{a.s.}.$$
Similarly, let $\Tilde{G}_0^{(k,r)}$ denote the components of $\Tilde{G}_0^{(k)}$ that correspond to $\betakr(\cdot)$ for each $r \in \sR_k$. Let $\Tilde{g}_0^{(r)}$ denote the conditional efficient influence function of $\betakr(\cdot)$ at $\Qkcon$ relative to $\Tilde{\sQ}^{(r)}_{k(r)|k(r)-1}$. Then, it is also a conditional influence function of $\betakr(\cdot)$ at $\Qkcon$ relative to $\sQkcon$, and satisfies
\begin{equation}
\label{eq:apdx_difference_cEIF_orthogonal_2}
\bE_{\Qkcon}\set{\skrjcon\left(\xbar_{k(r)}\right)\left[\Tilde{g}_0^{(r)}\left(\xbar_{k(r)}\right)-\gkrzero\left(\xbar_{k(r)}\right)\right]|\xbar_{k(r)-1}} = 0, \quad \Qk-\text{a.s.},
\end{equation}
for all $\skrjcon \in \tanQkcon$. Further, by Assumption~\ref{asu:path_diff}, 
$$\bE_{\Qkcon}\set{\Tilde{g}_0^{(r)}\left(\xbar_{k(r)}\right)\Tilde{g}_0^{(r)}\left(\xbar_{k(r)}\right)^\top|\xbar_{k-1}} \succ 0, \quad \Qk-\text{a.s.}.$$

The next theorem characterizes $\sT_{\nu_{0,k}}(\sS_k)$.
\begin{theorem}[Tangent space relative to $\sS_k$]
\label{thm:apdx_tangent}
Suppose that Assumptions~\ref{asu:exchangeable},~\ref{asu:var_indep}, ~\ref{asu:path_diff}, ~\ref{asu:path_cont_diff} and~\ref{asu:initial_model_class} hold. Then,
\begin{equation}
\begin{aligned}
\label{eq:apdx_k_tangent}
\sT_{\nu_{0,k}}(\sS_k) =\Bigg{\{}& \skcon(\lxbar_{k,\Target}) + \sum_{r\in\sR_k}\gamma_{r}\skrjcon\left(\lxbar_{k,\Source}\right): \\
&\skcon \in \tanPkcon, \skrjcon \in \sT_{\bQ^{(r)}_{0,k|k-1}}\left(\sQ^{(r)}_{k|k-1}\right), \\
&\bE_{\Pkcon}\left[\skcon(\xbar_k)\Gkrzero\left(\xbar_k\right)\mid \xbar_{k-1}\right] = \bE_{\bQ^{(r)}_{0,k|k-1}}\left[\skrjcon(\xbar_k)\gkrjzero\left(\xbar_k\right)\mid \xbar_{k-1}\right], \Bar{\bQ}^{(r)}_{0,k-1}-\text{a.s.}\Bigg{\}} \\
\bigoplus&\set{\sum_{r\in\sR_k}\gamma_{r}\skrj(\lxbar_{k-1}): \skrj \in \sT_{\Bar{\bQ}^{(r)}_{0,k-1}}\left(\Bar{\sQ}^{(r)}_{k-1}\right)},
\end{aligned}
\end{equation}
for each $k \in [K]$.
\end{theorem}
\begin{proof}
As in the proof of Proposition~\ref{prop:apdx_ISS_tangent}, the two notions of conditional tangent space coincide for each conditional model considered here. Specifically,
$$
\tanPkcon
=
\sT_{\Pkcon}^{\text{pw}}(\sPkcon),
\qquad
\sT_{\bQ^{(r)}_{0,k|k-1}}
    \left(\sQ^{(r)}_{k|k-1}\right)
=
\sT_{\bQ^{(r)}_{0,k|k-1}}^{\text{pw}}
    \left(\sQ^{(r)}_{k|k-1}\right),
\quad r\in\sR_k.
$$
These spaces are defined with the respective marginals $\Pk$ and $\Bar{\bQ}^{(r)}_{0,k-1}$. The equalities hold by definition for locally nonparametric models and by Theorem~\ref{thm:apdx_nonpar_ISS_tangent} for models under functional constraints. As in Section~\ref{sec:apdx_tangent_conditional_functional}, this also permits finite linear combinations with measurable coefficients depending on the conditioning variables, provided that the resulting functions are square-integrable.

We first prove that $\sT_{\nu_{0,k}}(\sS_k)$ is a subset of the right hand side of \eqref{eq:apdx_k_tangent}. By variational independence, we fix $\Bar{p}_{0,k-1}$ and consider any regular parametric submodel $$\set{\Bar{p}_{0,k-1}p_{t,k\mid k-1} \times \prod_{r \in \sR_k}\Bar{q}^{(r)}_{t,k-1}q^{(r)}_{t, k \mid k-1}: t \in (-\epsilon, \epsilon)}$$
at $\Pstar\times\prod_{r\in \sR_k}\Qkrj$
where $\set{p_{t,k\mid k-1} : t \in (-\epsilon, \epsilon)} \subset \sP_{k|k-1}$,  $\set{\Bar{q}^{(r)}_{t,k-1}: t \in (-\epsilon, \epsilon)} \in \sQk$ and $\set{q^{(r)}_{t, k \mid k-1}: t \in (-\epsilon, \epsilon)} \in \sQkcon$ for each $r \in \sR_k$, and
$$\betakr\left(p_{t, k\mid k-1}\right)(\lxbar_{k-1}) = \betakr\left(q^{(r)}_{t, k\mid k-1}\right)(\lxbar_{k-1}), \quad \Bar{\bQ}^{(r)}_{0,k-1}-\text{a.s.},$$
for all $t \in (-\epsilon, \epsilon)$ and for each $r \in \sR_k$.
Let $\skcon$, $\skrj$ and $\skrjcon$ denote the score functions of $p_{t,k \mid k-1}$, $\Bar{q}^{(r)}_{t,k-1}$, and $q^{(r)}_{t,k \mid k-1}$ at $t = 0$, respectively. 
Then $\skcon \in \tanPkcon$, $\skrj \in \sT_{\Bar{\bQ}^{(r)}_{0,k-1}}\left(\Bar{\sQ}^{(r)}_{k-1}\right)$, and $ \skrjcon \in \sT_{\bQ^{(r)}_{0,k|k-1}}\left(\sQ^{(r)}_{k|k-1}\right)$. By $\sL^2$-pathwise differentiability of $\betakr(\cdot)$, for each $r \in \sR_k$, the maps $t \mapsto \betakr\left(p_{t, k\mid k-1}\right)(\lxbar_{k-1})$ and $t \mapsto \betakr\left(q^{(r)}_{t, k\mid k-1}\right)(\lxbar_{k-1})$ 
are both Fr\'echet differentiable at $0$. Because the two maps are equal almost surely, their derivatives are equal almost surely at $0$. 
Thus,
$$\dot{\beta}^{(r)}_{\Pstar}(\skcon)(\lxbar_{k-1}) = \dot{\beta}^{(r)}_{\Qkrj}\left(\skrjcon\right)(\lxbar_{k-1}), \quad \Bar{\bQ}^{(r)}_{0,k-1}-\text{a.s.},$$
where $\dot{\beta}^{(r)}_{\Pstar}: \sL^2_0(\Pkcon) \to \sL^2(\Pk)$ is the pathwise derivative of $\betakr(\cdot)$ at $\Pstar$ and $\dot{\beta}^{(r)}_{\Qkrj}: \sL^2_0\left(\bQ^{(r)}_{0,k|k-1}\right) \to \sL^2\left(\Bar{\bQ}^{(r)}_{0,k-1}\right)$ is the pathwise derivative of $\betakr(\cdot)$ at $\Qk$, respectively (see Definition~\ref{def:apdx_path_diff_rel_cond}).

Further, by conditional pathwise differentiability of $\betakr(\cdot)$, Corollary~\ref{cor:apdx_equal_cond_eif_operator} implies that
$$\dot{\beta}^{(r)}_{\Pstar}(\skcon)(\lxbar_{k-1}) = \bE_{\Pkcon}\left[\skcon(\xbar_k)\Tilde{G}_0^{(k,r)}\left(\xbar_k\right)\mid\xbar_{k-1} = \lxbar_{k-1}\right],$$
and
$$\dot{\beta}^{(r)}_{\Qkrj}\left(\skrjcon\right)(\lxbar_{k-1}) = \bE_{\bQ^{(r)}_{0,k|k-1}}\left[\skrjcon(\xbar_k)\Tilde{g}^{(r)}_0\left(\xbar_k\right)\mid\xbar_{k-1} = \lxbar_{k-1}\right].$$
By \eqref{eq:apdx_difference_cEIF_orthogonal_1} and \eqref{eq:apdx_difference_cEIF_orthogonal_2}, it then follows that for each $r \in \sR_k$, 
$$\bE_{\Pkcon}\left[\skcon(\xbar_k)\Gkrzero\left(\xbar_k\right)\mid\xbar_{k-1} = \lxbar_{k-1}\right] = \bE_{\bQ^{(r)}_{0,k|k-1}}\left[\skrjcon(\xbar_k)\gkrjzero\left(\xbar_k\right)\mid\xbar_{k-1} = \lxbar_{k-1}\right],$$
$\Bar{\bQ}^{(r)}_{0,k-1}$-almost surely. Applying Lemma~\ref{lem:apdx_LAN}, we obtain the result. 

Next, we show that the right hand side of \eqref{eq:apdx_k_tangent} is a subset of $\sT_{\nu_{0,k}}(\sS_k)$. Consider any element
$$\skcon(\lxbar_{k,\Target}) + \sum_{r\in\sR_k}\gamma_{r} \left[\skrj(\lxbar_{k-1, \Source}) + \skrjcon\left(\lxbar_{k,\Source}\right)\right]$$
such that
$\skcon \in \tanPkcon$, $\skrj \in \sT_{\Bar{\bQ}^{(r)}_{0,k-1}}\left(\Bar{\sQ}^{(r)}_{k-1}\right)$, $ \skrjcon \in \sT_{\bQ^{(r)}_{0,k|k-1}}\left(\sQ^{(r)}_{k|k-1}\right)$, and
$$\bE_{\Pkcon}\left[\skcon(\xbar_k)\Gkrzero\left(\xbar_k\right)\mid\xbar_{k-1} = \lxbar_{k-1}\right] = \bE_{\bQ^{(r)}_{0,k|k-1}}\left[\skrjcon(\xbar_k)\gkrjzero\left(\xbar_k\right)\mid\xbar_{k-1} = \lxbar_{k-1}\right],$$
$\Bar{\bQ}^{(r)}_{0,k-1}$-almost surely for all $r \in \sR_k$. 

Here, we prove the result for the case that $\sP_{k|k-1} = \sO_{k|k-1}^{A^{(k)}}$, and $\sQ_{k|k-1}^{(r)} = \sO^{\alpha^{(r)}}_{k|k-1}$ for each $r \in \sR_k$, where $A^{(k)}$ and $\set{\alpha^{(r)}}_{r \in \sR_k}$ are functionals of the conditional distributions of $X_k|\xbar_{k-1}$ that satisfy the conditions of Theorem~\ref{thm:apdx_nonpar_ISS_tangent}. The case when some or all conditional models are locally nonparametric is similar. 

Write
$$
A^{(k)}_0=A^{(k)}(\Pkcon),
\qquad
\alpha^{(r)}_0=\alpha^{(r)}\left(\bQ^{(r)}_{0,k|k-1}\right), \quad r \in \sR_k.$$
Let $H^{(k)}_0$ and $h^{(r)}_0$ denote their conditional efficient
influence functions relative to suitable locally nonparametric models. Here and below, arguments $\xbar_k$ of scores and influence
functions are suppressed inside conditional expectations. By Theorem~\ref{thm:apdx_nonpar_ISS_tangent},
$$
\bE_{\Pkcon}
\left[\skcon H^{(k)}_0\mid\xbar_{k-1}\right]=0,
\qquad
\bE_{\bQ^{(r)}_{0,k|k-1}}
\left[\skrjcon h^{(r)}_0\mid\xbar_{k-1}\right]=0, \quad r \in \sR_k.$$
Moreover, because the components of $\Gkzero$ and
$\gkrjzero$ belong to the conditional tangent spaces relative to their respective conditional models,
$$
\bE_{\Pkcon}
\left[H^{(k)}_0\Gkzero^\top\mid\xbar_{k-1}\right]=0,
\qquad
\bE_{\bQ^{(r)}_{0,k|k-1}}
\left[h^{(r)}_0\gkrjzero^\top\mid\xbar_{k-1}\right]=0.
$$

We construct a parametric conditional model with the prescribed
conditional scores.
Define
$$
\begin{aligned}
\*V_A
&=
\bE_{\Pkcon}
\left[
H^{(k)}_0H^{(k)\top}_0
\mid\xbar_{k-1}
\right],\\
\*V_{\alpha,r}
&=
\bE_{\bQ^{(r)}_{0,k|k-1}}
\left[
h^{(r)}_0h^{(r)\top}_0
\mid\xbar_{k-1}
\right],\\
\*V_{\beta,r}
&=
\bE_{\bQ^{(r)}_{0,k|k-1}}
\left[
\gkrjzero\gkrjzero^\top
\mid\xbar_{k-1}
\right].
\end{aligned}
$$
These matrices are positive definite almost surely.

Let $\Phi: \bR \to \bR^+$ be any bounded continuously differentiable function with bounded derivative $\Phi^\prime$, $\Phi(0) = \Phi^\prime(0) = 1$ and bounded $\frac{\Phi^\prime}{\Phi}$. Consider the following parametric conditional models
$$
\begin{aligned}
p_{(t,u),k|k-1}(\lxbar_k)
&=
\frac{
p_{0,k|k-1}(\lxbar_k)
\Phi\left(
t\skcon(\lxbar_k)
+u^\top H^{(k)}_0(\lxbar_k)
\right)
}{
C_P(t,u;\lxbar_{k-1})
},\\
q^{(r)}_{(t,v_r,w_r),k|k-1}(\lxbar_k)
&=
\frac{
q^{(r)}_{0,k|k-1}(\lxbar_k)
\Phi\left(
t\skrjcon(\lxbar_k)
+v_r^\top h^{(r)}_0(\lxbar_k)
+w_r^\top\gkrjzero(\lxbar_k)
\right)
}{
C_r(t,v_r,w_r;\lxbar_{k-1})
},
\end{aligned}
$$
where $C_P$ and $C_r$ are normalizing constants.
The dimensions of $u$, $v_r$, and $w_r$ are those of
$A^{(k)}$, $\alpha^{(r)}$, and $\betakr$, respectively. Because each likelihood ratio relative to its true conditional density is bounded, these are submodels of locally nonparametric models.  Moreover, they are both conditionally
regular and jointly regular when paired with their fixed
true marginals at the origin with score functions
$$
\begin{pmatrix}
\skcon\\ H^{(k)}_0
\end{pmatrix},
\qquad
\begin{pmatrix}
\skrjcon\\ h^{(r)}_0\\ \gkrjzero
\end{pmatrix},
\quad r\in\sR_k.$$

Fix an ordering of $\sR_k$ and let
$$
\xi=
\left(
u,\{v_r\}_{r\in\sR_k},\{w_r\}_{r\in\sR_k}
\right).
$$
For $\Pk$-almost surely every $\lxbar_{k-1}$, define
\[
f(t,\xi;\lxbar_{k-1})
=
\begin{pmatrix}
A^{(k)}\left(p_{(t,u),k|k-1}\right)(\lxbar_{k-1})
-A^{(k)}_0(\lxbar_{k-1})
\\[2mm]
\left\{
\alpha^{(r)}
\left(q^{(r)}_{(t,v_r,w_r),k|k-1}\right)
(\lxbar_{k-1})
-\alpha^{(r)}_0(\lxbar_{k-1})
\right\}_{r \in \sR_k}
\\[2mm]
\left\{
\betakr\left(p_{(t,u),k|k-1}\right)(\lxbar_{k-1})
-
\betakr
\left(q^{(r)}_{(t,v_r,w_r),k|k-1}\right)
(\lxbar_{k-1})
\right\}_{r\in\sR_k}
\end{pmatrix}.
\]
Therefore, $f=0$ is equivalent to satisfying all initial functional constraints and all target--source exchangeability constraints. 
In particular, $f(0,0;\lxbar_{k-1})=0$.

The Jacobian with respect to $\xi$ can be expressed as
$$
D_\xi f(0,0;\lxbar_{k-1})
=
\begin{pmatrix}
\*V_A & 0 & 0\\
0 &
\operatorname{diag}_{r\in\sR_k}(\*V_{\alpha,r})
& 0\\
\ast & \ast &
-\operatorname{diag}_{r\in\sR_k}(\*V_{\beta,r})
\end{pmatrix},
$$
where all covariance matrices are evaluated at
$\lxbar_{k-1}$. 

The rightmost zero block in the second block row follows from
$\bE_{\bQ^{(r)}_{0,k|k-1}}[h^{(r)}_0\gkrjzero^\top
\mid\xbar_{k-1}]=0$. The blocks denoted by $\ast$ are
$$
\bE_{\Pkcon}
\left[
\Tilde{G}^{(k,r)}_0H^{(k)\top}_0
\mid\xbar_{k-1}
\right]
\quad\text{and}\quad
-\bE_{\bQ^{(r)}_{0,k|k-1}}
\left[
\Tilde{g}^{(r)}_0h^{(r)\top}_0
\mid\xbar_{k-1}
\right]
$$
which may not be zero. 
To verify the last diagonal block, recall that
$\Tilde{g}^{(r)}_0$ is the conditional efficient influence function
relative to the locally nonparametric model $\Tilde{\sQ}_{k|k-1}^{(r)}$. Consequently, by \eqref{eq:apdx_difference_cEIF_orthogonal_2},
\[
\bE_{\bQ^{(r)}_{0,k|k-1}}
\left[
\Tilde{g}^{(r)}_0\gkrjzero^\top
\mid\xbar_{k-1}
\right]
=
\bE_{\bQ^{(r)}_{0,k|k-1}}
\left[
\gkrjzero\gkrjzero^\top
\mid\xbar_{k-1}
\right]
=
\*V_{\beta,r}.
\]
Therefore, the Jacobian is non-singular almost surely because its diagonal blocks are non-singular and its blocks above the diagonal are zero almost surely.

Further,
$$\scalebox{0.9}{$
D_t f(0,0;\lxbar_{k-1})
=
\begin{pmatrix}
\bE_{\Pkcon}
\left[
H^{(k)}_0\skcon
\mid\xbar_{k-1}=\lxbar_{k-1}
\right]
\\[2mm]
\left\{
\bE_{\bQ^{(r)}_{0,k|k-1}}
\left[
h^{(r)}_0\skrjcon
\mid\xbar_{k-1}=\lxbar_{k-1}
\right]
\right\}_{r \in \sR_k}
\\[2mm]
\left\{
\bE_{\Pkcon}
\left[
\Gkrzero\skcon
\mid\xbar_{k-1}=\lxbar_{k-1}
\right]
-
\bE_{\bQ^{(r)}_{0,k|k-1}}
\left[
\gkrjzero\skrjcon
\mid\xbar_{k-1}=\lxbar_{k-1}
\right]
\right\}_{r \in \sR_k}
\end{pmatrix}
=0.$}
$$

By the implicit function theorem, for almost every
$\lxbar_{k-1}$ there exist $\delta(\lxbar_{k-1})>0$
and a continuously differentiable function
\[
\xi_{\lxbar_{k-1}}(t)
=
\left(
u_{\lxbar_{k-1}}(t),
\{v_{r,\lxbar_{k-1}}(t)\}_{r\in\sR_k},
\{w_{r,\lxbar_{k-1}}(t)\}_{r\in\sR_k}
\right)
\]
for $|t|<\delta(\lxbar_{k-1})$ such that
\[
\xi_{\lxbar_{k-1}}(0)=0,
\qquad
f\left(t,\xi_{\lxbar_{k-1}}(t);
\lxbar_{k-1}\right)=0.
\]
Moreover,
\[
\dot\xi_{\lxbar_{k-1}}(0)
=
-
\left\{
D_\xi f(0,0;\lxbar_{k-1})
\right\}^{-1}
D_t f(0,0;\lxbar_{k-1})
=0.
\]

For all $|a|<\delta(\lxbar_{k-1})$, define 
\[
\begin{aligned}
\widetilde p_{a,k|k-1}(\lxbar_k)
&=
p_{(a,u_{\lxbar_{k-1}}(a)),k|k-1}(\lxbar_k),\\
\widetilde q^{(r)}_{a,k|k-1}(\lxbar_k)
&=
q^{(r)}_{
(a,v_{r,\lxbar_{k-1}}(a),
w_{r,\lxbar_{k-1}}(a)),k|k-1
}(\lxbar_k).
\end{aligned}
\]
These densities satisfy all the required functional constraints, and since $\dot\xi_{\lxbar_{k-1}}(0)=0$, their conditional scores
at $a=0$ are $\skcon$ and $\skrjcon$, respectively.

The rest of the proof follows the argument in the last part of the proof of Theorem~\ref{thm:apdx_nonpar_ISS_tangent} where we obtain a common parameter interval (that does not depend on $\lxbar_{k-1}$) and prove joint
regularity. By continuity of the conditional square-root derivatives,
shrink $\delta(\lxbar_{k-1})$, if necessary, so that
$$
\sup_{|a|<\delta(\lxbar_{k-1})}
\left\|
\frac{\partial}{\partial a}
\sqrt{
\widetilde p_{a,k|k-1}(\lxbar_{k-1},\cdot)
}
\right\|_{\sL^2(\mu_k)}
\le
1+\frac12
\left\{
\bE_{\Pkcon}
\left[
\skcon^2
\mid\xbar_{k-1}=\lxbar_{k-1}
\right]
\right\}^{1/2}
=:M_P(\lxbar_{k-1}),
$$
and, simultaneously for every $r\in\sR_k$,
$$
\sup_{|a|<\delta(\lxbar_{k-1})}
\left\|
\frac{\partial}{\partial a}
\sqrt{
\widetilde q^{(r)}_{a,k|k-1}(\lxbar_{k-1},\cdot)
}
\right\|_{\sL^2(\mu_k)}
\le
1+\frac12
\left\{
\bE_{\bQ^{(r)}_{0,k|k-1}}
\left[
(\skrjcon)^2
\mid\xbar_{k-1}=\lxbar_{k-1}
\right]
\right\}^{1/2}
=:M_{Q,r}(\lxbar_{k-1}).
$$
Here $\mu_k$ is the dominating measure for $X_k$. Then, by conditional square integrability,
$$
M_P\in\sL^2(\Pk),
\qquad
M_{Q,r}\in\sL^2(\Qk), \quad r \in \sR_k.
$$

Let $\Psi: \bR \to (-1,+1)$ be any bounded continuously differentiable function with $\Psi(0) = 0$ and  $\Psi^\prime(0) = 1$. 
Define
$$
\tau_{\lxbar_{k-1}}(t)
=
\delta(\lxbar_{k-1})
\Psi\left\{
\frac{t}{\delta(\lxbar_{k-1})}
\right\}.
$$
Then
$$
\tau_{\lxbar_{k-1}}(0)=0,
\qquad
\tau'_{\lxbar_{k-1}}(0)=1,
\qquad
|\tau'_{\lxbar_{k-1}}(t)|\le1,
\qquad
|\tau_{\lxbar_{k-1}}(t)|
<\delta(\lxbar_{k-1}).
$$
Let
$$
\begin{aligned}
p_{t,k|k-1}(\lxbar_k)
&:=
\widetilde p_{
\tau_{\lxbar_{k-1}}(t),k|k-1
}(\lxbar_k),\\
q^{(r)}_{t,k|k-1}(\lxbar_k)
&:=
\widetilde q^{(r)}_{
\tau_{\lxbar_{k-1}}(t),k|k-1
}(\lxbar_k),
\end{aligned}
$$
for all
$t \in (-\epsilon,\epsilon)$.
Then, for all
$t \in (-\epsilon,\epsilon)$,
\[
\begin{aligned}
A^{(k)}(p_{t,k|k-1})&=A^{(k)}_0,\\
\alpha^{(r)}(q^{(r)}_{t,k|k-1})&=\alpha^{(r)}_0,\\
\betakr(p_{t,k|k-1})
&=\betakr(q^{(r)}_{t,k|k-1}),
\qquad r\in\sR_k,
\end{aligned}
\]
almost surely.
Thus, they belong to the constrained conditional
models and satisfy functional exchangeability.

By the chain rule, the conditional square-root derivatives
of the reparameterized models are bounded by $M_P$ and
$M_{Q,r}$, respectively.
The same envelopes bound their conditional difference quotients.
Conditional continuous Fr\'echet differentiability and dominated
convergence therefore imply that
$$
t\longmapsto
\sqrt{\Bar p_{0,k-1}p_{t,k|k-1}},
\qquad
t\longmapsto
\sqrt{\Bar q^{(r)}_{0,k-1}q^{(r)}_{t,k|k-1}}
$$
are continuously Fr\'echet differentiable in their respective
joint $\sL^2$ spaces.
Their scores at $t=0$ remain $\skcon$ and $\skrjcon$. Therefore, these are conditional parametric models that are both conditionally regular and jointly regular when paired with their corresponding true marginal distributions.

Combining these results, by
Lemma~\ref{lem:apdx_LAN}, 
$$
\skcon(\lxbar_{k,\Target})
+
\sum_{r\in\sR_k}
\gamma_r\skrjcon(\lxbar_{k,\Source})
$$
is the score of a regular parametric submodel of $\sS_k$ at $\nu_{0,k}$.

\end{proof}

Combining the tangent spaces for the conditional models, we obtain the full tangent space. 
\begin{corollary}[Tangent space]
\label{thm:cor_tangent}
Suppose that Assumption~\ref{asu:exchangeable}, ~\ref{asu:var_indep}, ~\ref{asu:path_diff}, ~\ref{asu:path_cont_diff} and~\ref{asu:initial_model_class} hold. Then, the tangent space $\sT_{\nu_0}(\sS)$ is the direct sum $\bigoplus_{k=1}^K\sT_{\nu_{0,k}}(\sS_k)$ where $\sT_{\nu_{0,k}}(\sS_k)$ is defined as \eqref{eq:apdx_k_tangent}.
\end{corollary}

\paragraph{Gradients and influence functions.} Recall that $\Gkzero$ denotes the conditional efficient
influence function of $\betak(\cdot)$ at $\Pkcon$, where
$\betak(\cdot)$ is the concatenation of the functionals
$\betakr(\cdot)$ for $r \in \sR_k$. We define gradients/influence functions under our external borrowing setting. The general definition of a gradient for non-identically distributed data can be found in equation 3.3 of \cite{bickel1993efficient}.
\begin{definition}[Gradients/influence functions]
\label{def:apdx_gradients}
A function $D\left(x_\Target, \set{x_{\Source}}_{r=1}^R\right) \in \sH$ is a gradient of $\theta(\cdot)$ at $\nu_0$ relative to $\sS$ if for any parametric submodel $\set{\frac{d\nu_t}{d\mu} = p_t \times \prod_{r=1}^Rq^{(r)}_t: t \in (-\epsilon, \epsilon)}$ of $\sS$ (Definition~\ref{def:apdx_submodel}) with score function $l_0\left(x_\Target, \set{x_{\Source}}_{r=1}^R\right) \in \sH$ at $\nu_0$, $\theta(\nu_t)$ is differentiable at $t=0$ with derivative
$$\frac{d \theta(\nu_t)}{dt}\Big{|}_{t=0} = \langle D, l_0 \rangle_{\sH}.$$
\end{definition}

We derive the efficient influence function under our external borrowing setting, which is the projection of any gradient/influence function on the tangent space $\sT_\nu(\sS)$.

\begin{theorem}[Efficient influence function]
\label{thm:apdx_EIF}
Suppose that Assumption~\ref{asu:exchangeable}, ~\ref{asu:var_indep},  
~\ref{asu:path_diff}, \ref{asu:bounded_DR}, ~\ref{asu:path_cont_diff} and~\ref{asu:initial_model_class} hold. Recall that $\vp(x)$ is the efficient influence function of $\theta_0$ at $\Pstar$ relative to $\sP$. Then, the efficient influence function of $\theta(\cdot)$ at $\nu_0$ relative to $\sS$ is
\begin{equation}
\label{eq:apdx_EIF}
\begin{aligned}
\vp(x_\Target) + \sum_{k=1}^K\Lambdak(\lxbar_{k-1,\Target})\Gkzero(\lxbar_{k,\Target})-\sum_{r=1}^R\lambdakrj(\lxbar_{k-1,\Source})\Lambdakrj(\lxbar_{k-1,\Source})\gkrjzero\left(\lxbar_{k(r),\Source}\right).   
\end{aligned}
\end{equation}
\end{theorem}
\begin{proof}
Let $\nu_t$ be any regular  parametric submodel $\set{\frac{d\nu_t}{d\mu} = p_t \times \prod_{r=1}^Rq^{(r)}_t: t \in (-\epsilon, \epsilon)}$ of $\sS$ according to Definition~\ref{def:apdx_submodel}. Let $s_0$ denote the score function of $p_t$ at $t=0$, and let $s_0^{(r)}$ denote the score function of $q^{(r)}_t$ at $t=0$ for each $r \in [R]$. By Lemma~\ref{lem:apdx_LAN}, the score function of $\nu_t$ at $\nu_0$ is $$l_0 := s_0(x_{\text{T}}) + \sum_{r=1}^R\gamma_{r}s^{(r)}_{0,k(r)|k(r)-1}(\lxbar_{k(r), \Source}).$$ Because $\theta(\cdot)$ is only a functional of the target distribution, $\theta(\nu_t) = \theta(p_t)$. 
By pathwise differentiability of $\theta(\cdot)$,  
$$\frac{d \theta(\nu_t)}{dt}\Big{|}_{t=0}
=\frac{d \theta(p_t)}{dt}\Big{|}_{t=0} = \langle s_0, \vp \rangle_{\sL^2_0(\Pstar)} = \langle l_0,\vp \rangle_{\sH}.$$
Hence, the target-only efficient influence function $\vp(x_\Target) \in \sH$ is a gradient of $\theta(\cdot)$ at $\nu_0$ relative to $\sS$.

Then it remains to derive the projection of $\vp$ onto the tangent space $\sT_\nu(\sS)$ in $\sH$. Recall that by Lemma~\ref{lem:apdx_direct_sum},  $\sH$ can be decomposed as the direct sum $\sH =\bigoplus_{k=1}^K\sH_k$, where each $\sH_k$ is defined as \eqref{eq:apdx_Hk}. By Lemma~\ref{lem:adpx_EIF_decomposition} , $\vp(x_\Target) = \sum_{k=1}^K\phi_k(\lxbar_{k,\Target})$, where $\phi_k(\lxbar_k)$ is defined as \eqref{eq:conditional_EIF}.Since $\vp(x_\Target) \in \sH$ and $\phi_k(\lxbar_{k,\Target}) \in \sH_k$ for each $k \in [K]$, the direct sum decomposition allows us to consider the projection of $\phi_k(\lxbar_{k,\Target})$ onto
$\sT_{\nu_{0,k}}(\sS_k)$ separately for each $k$. By Theorem~\ref{thm:apdx_tangent}, the projection problem can be written as
\begin{equation}
\notag
\begin{aligned}
&\min \norm{\phi_k(\lxbar_{k,\Target})- f_k(\lxbar_{k, \Target}) - \sum_{r \in \sR_k}\gamma_{r}f_{r}(\lxbar_{k, \Source})}^2_\sH \\
&\text{s.t. } f_k(\lxbar_k) \in \sT_{\Pkcon}(\sPkcon);
\\ 
&\quad \quad f_{(r)}(\lxbar_k) \in \sT_{\bQ^{(r)}_{0,k|k-1}}(\sQ^{(r)}_{k|k-1});\\
&\quad \quad \bE_{\Pkcon}\left[f_k(\xbar_k)\Gkrzero(\xbar_k)^\top\mid \xbar_{k-1} = \lxbar_{k-1}\right] =\bE_{\bQ^{(r)}_{0,k|k-1}}\left[f_{(r)}(\xbar_k)\gkrjzero(\xbar_k)^\top\mid \xbar_{k-1} = \lxbar_{k-1}\right].
\end{aligned}
\end{equation}
By the definition of $\norm{\cdot}_\sH$, this can be further written as:
\begin{equation}
\notag
\begin{aligned}
&\min\Bigg{\{}\norm{f_k(\lxbar_k)-\phi_k(\lxbar_k)}^2_{\lpzero(\Pstar)} + \sum_{r \in \sR_k}\gamma_{r}\norm{f_{(r)}(\lxbar_k)}^2_{\lpzero\left(\Qkrj\right)} \Bigg{\}}\\
&\text{s.t. } f_k(\lxbar_k) \in \sT_{\Pkcon}(\sPkcon);
\\ 
&\quad \quad f_{(r)}(\lxbar_k) \in \sT_{\bQ^{(r)}_{0,k|k-1}}(\sQ^{(r)}_{k|k-1});\\
&\quad \quad \bE_{\Pkcon}\left[f_k(\xbar_k)\Gkrzero(\xbar_k)^\top\mid \xbar_{k-1} = \lxbar_{k-1}\right] =\bE_{\bQ^{(r)}_{0,k|k-1}}\left[f_{(r)}(\xbar_k)\gkrjzero(\xbar_k)^\top\mid \xbar_{k-1} = \lxbar_{k-1}\right].
\end{aligned}
\end{equation}
To solve this constrained optimization problem, notice that its solution is the solution of 
\begin{equation}
\label{eq:apdx_projection_conditional}
\begin{aligned}
&\min\Bigg\{\bE_{\Pkcon}\set{[f_k(\xbar_k)-\phi_k(\xbar_k)][f_k(\xbar_k)-\phi_k(\xbar_k)]^\top\mid \xbar_{k-1}=\lxbar_{k-1}} \\
&\quad\quad + \sum_{r \in \sR_k}\gamma_{r}\lambdakrj(\lxbar_{k-1})^{-1}\bE_{\bQ^{(r)}_{0,k|k-1}}\left[f_{(r)}(\xbar_k)f_{(r)}(\xbar_k)^\top\mid \xbar_{k-1}=\lxbar_{k-1}\right]\Bigg\},
\end{aligned}
\end{equation}
pointwise for $\Pk$-almost surely every $\lxbar_{k-1}$ by conditioning on $\xbar_{k-1} = \lxbar_{k-1}$. To solve \eqref{eq:apdx_projection_conditional}, we apply the Lagrange multiplier method in $\sL^2$-space. Specifically, for $\Pk$-almost surely every $\lxbar_{k-1}$, and any measurable functions $\Delta_k(\lxbar_k) \in \sT_{\Pkcon}(\sPkcon)$ and $\set{\Delta_{(r)}(\lxbar_k) \in \sT_{\bQ^{(r)}_{0,k|k-1}}\left(\sQ^{(r)}_{k|k-1}\right)}_{r \in \sR_k}$, consider real-valued parameters $\alpha_k$ and $\set{\alpha_{(r)}}_{r \in \sR_k}$,  and matrix-valued measurable functions $\set{\Lambdakrjnonzero:\Bar{\sX}_{k-1} \to \bR^{p \times p_{r}}}_{ r \in \sR_k}$. The Lagrangian is defined for $\Pk$-almost surely every $\lxbar_{k-1}$ as
\begin{equation}
\notag
\begin{aligned}
&L\left(\alpha_k, \set{\alpha_{(r)}}_{r \in \sR_k}; \set{\Lambdakrjnonzero}_{ r \in \sR_k}; \lxbar_{k-1} \right)\\
&= \bE_{\Pkcon}\set{[f_k(\xbar_k) + \alpha_k\Delta_k(\xbar_k)-\phi_k(\xbar_k)][f_k(\xbar_k)+ \alpha_k\Delta_k(\xbar_k)-\phi_k(\xbar_k)]^\top\mid \xbar_{k-1}=\lxbar_{k-1}}\\
&\quad + \sum_{r \in \sR_k}\gamma_{r}\lambdakrj(\lxbar_{k-1})^{-1}\bE_{\bQ^{(r)}_{0,k|k-1}}\set{\left[f_{(r)}(\xbar_k) + \alpha_{(r)}\Delta_{(r)}(\xbar_k)\right]\left[f_{(r)}(\xbar_k) + \alpha_{(r)}\Delta_{(r)}(\xbar_k)\right]^\top\mid \xbar_{k-1}=\lxbar_{k-1}}\\
&
\scalebox{0.9}{$\quad - \sum_{r \in \sR_k}\set{\bE_{\Pkcon}\left[f_k(\xbar_k)\Gkrzero(\xbar_k)\mid \xbar_{k-1} = \lxbar_{k-1}\right] -\bE_{\bQ^{(r)}_{0,k|k-1}}\left[f_{(r)}(\xbar_k)\gkrjzero(\xbar_k)\mid \xbar_{k-1} = \lxbar_{k-1}\right]}\Lambdakrjnonzero(\lxbar_{k-1})^\top.$}
\end{aligned}
\end{equation}
Differentiating at $\alpha_k = 0$ and $\alpha_{(r)} = 0$ for all $r \in \sR_k$, we have that the solution of \eqref{eq:apdx_projection_conditional} satisfies:
\begin{equation}
\label{eq:apdx_Lagrangian_conditions}
\begin{aligned}
&\bE_{\Pkcon}\set{[f_k(\xbar_k)-\phi_k(\xbar_k)]\Delta_k(\xbar_k)^\top-\sum_{r \in \sR_k}\Lambdakrjnonzero(\xbar_{k-1})\Gkrzero(\xbar_k)\Delta_k(\xbar_k)^\top\Big{|}\xbar_{k-1} = \lxbar_{k-1}} = 0;\\
&\bE_{\bQ^{(r)}_{0,k|k-1}}\left[ \gamma_{r}\lambdakrj(\lxbar_{k-1})^{-1}f_{(r)}(\xbar_k)\Delta_{(r)}(\xbar_k)^\top+\Lambdakrjnonzero(\xbar_{k-1})\gkrjzero(\xbar_k)\Delta_{(r)}(\xbar_k)^\top\mid \xbar_{k-1} = \lxbar_{k-1}\right] = 0;\\
&\bE_{\Pkcon}\left[f_k(\xbar_k)\Gkrzero(\xbar_k)^\top\mid \xbar_{k-1} = \lxbar_{k-1}\right] - \bE_{\bQ^{(r)}_{0,k|k-1}}\left[f_{(r)}(\xbar_k)\gkrjzero(\xbar_k)^\top\mid \xbar_{k-1} = \lxbar_{k-1}\right] = 0.
\end{aligned}
\end{equation}
We now solve \eqref{eq:apdx_Lagrangian_conditions} to obtain $\Lambdakrjnonzero(\lxbar_{k-1})$. Since $f_k(\lxbar_k)$ and $\phi_k(\lxbar_k) + \sum_{r\in\sR_k}\Lambdakrjnonzero(\lxbar_{k-1})\Gkrzero(\lxbar_k)$ are both elements of the tangent space $\sT_{\Pkcon}(\sPkcon)$, by the fact that the tangent space is a closed linear subspace and \eqref{eq:apdx_Lagrangian_conditions} holds for all $\Delta_k(\lxbar_k)\in \sT_{\Pkcon}(\sPkcon)$, 
it follows that
\begin{equation}
f_k(\lxbar_k) = \phi_k(\lxbar_k) + \sum_{r\in\sR_k}\Lambdakrjnonzero(\lxbar_{k-1})\Gkrzero(\lxbar_k).    
\end{equation}
Following a similar argument, we also have
\begin{equation}
\notag
\begin{aligned}
f_{(r)}(\lxbar_{k}) = -\gamma_{r}^{-1} \lambdakrj(\lxbar_{k-1})\Lambdakrjnonzero(\lxbar_{k-1})\gkrjzero(\lxbar_{k}).
\end{aligned}
\end{equation}
Recall the definitions of $\Ak(\lxbar_{k-1})$ \eqref{eq:A_matrix}, $\Sigmak(\lxbar_{k-1})$ \eqref{eq:conditional_var}, $\Omegak(\lxbar_{k-1})$, and  $\Omegakr(\lxbar_{k-1})$ \eqref{eq:conditional_pre}. We further define
\begin{equation}
\*A^{(k,r)}_0(\lxbar_{k-1}) = \bE_{\Pkcon}\left[\vp(X)\Gkrzero(\xbar_k)\mid\xbar_{k-1} = \lxbar_{k-1}\right],
\end{equation}
\begin{equation}
\*\Sigma^{(k,r,r^\prime)}_0(\lxbar_{k-1}) = \bE_{\Pkcon}\left[\Gkrzero(\xbar_k)G^{(k,r^\prime)}_0(\xbar_k)^\top\mid \xbar_{k-1} = \lxbar_{k-1}\right].
\end{equation}
Then, by Theorem~\ref{thm:apdx_tangent}, for each $r \in \sR_k$,
\begin{equation}
\notag
\begin{aligned}
&\bE_{\Pkcon}\left[f_k(\xbar_k)\Gkrzero(\xbar_k)^\top\mid \xbar_{k-1} = \lxbar_{k-1}\right] \\
&= \bE_{\bQ^{(r)}_{0,k|k-1}}\left[f_{(r)}(\xbar_k)\gkrjzero(\xbar_k)^\top\mid \xbar_{k-1} = \lxbar_{k-1}\right] \\
&= -\gamma_{r}^{-1}\lambdakrj(\lxbar_{k-1})^{-1}\Lambdakrjnonzero(\lxbar_{k-1})\bE_{\bQ^{(r)}_{0,k|k-1}}\left[\gkrjzero(\xbar_k)\gkrjzero(\xbar_k)^\top\mid \xbar_{k-1}=\lxbar_{k-1}\right] \\
&= -\lambdakrj(\lxbar_{k-1})\Omegakrj(\lxbar_{k-1})^{-1}.
\end{aligned}
\end{equation}
Further,
\begin{equation}
\notag
\begin{aligned}
\bE_{\Pkcon}\left[f_k(\xbar_k)\Gkrzero(\xbar_k)^\top\mid \xbar_{k-1} = \lxbar_{k-1}\right]
&= \*A^{(k,r)}_0(\lxbar_{k-1}) + \sum_{r^\prime \in \sR_k}\*\Lambda^{(k,r^\prime)}(\lxbar_{k-1})\*\Sigma^{(k,r^\prime, r)}_0(\lxbar_{k-1}).
\end{aligned}
\end{equation}
Combining the two equations, we have
\begin{equation}
\notag
\begin{aligned}
\Lambdakrjnonzero(\lxbar_{k-1}) 
&= -\*A^{(k,r)}_0(\lxbar_{k-1})\Omegakrj(\lxbar_{k-1}) - \set{\sum_{r^\prime \in \sR_k}\*\Lambda^{(k,r^\prime)}(\lxbar_{k-1})\*\Sigma^{(k,r^\prime ,r)}_0(\lxbar_{k-1})}\Omegakrj(\lxbar_{k-1}).
\end{aligned}
\end{equation}
Since the above equation holds for each $r \in \sR_k$, we can combine all $\lvert\sR_k\rvert$ equations and rewrite them in the following matrix form:
$$\Lambdaknonzero(\lxbar_{k-1}) = -\Ak(\lxbar_{k-1})\Omegak(\lxbar_{k-1})-\Lambdaknonzero(\lxbar_{k-1})\Sigmak(\lxbar_{k-1})\Omegak(\lxbar_{k-1}),$$
where we define
$$\Lambdaknonzero(\lxbar_{k-1}) = \left[\*\Lambda^{(k,r_1)}(\lxbar_{k-1}), \ldots, \*\Lambda^{\left(k,r_{|\sR_k|}\right)}(\lxbar_{k-1})\right]$$
as the column-concatenation of $\set{\Lambdakrjnonzero(\lxbar_{k-1})}_{r\in\sR_k}$. 
Solving this equation and we have
\begin{equation}
\Lambdaknonzero(\lxbar_{k-1}) = -\Ak(\lxbar_{k-1})\left[\Omegak(\lxbar_{k-1})^{-1} + \Sigmak(\lxbar_{k-1})\right]^{-1} = \Lambdak(\lxbar_{k-1}),
\end{equation}
as defined in \eqref{eq:Lambda_k}, 
and
\begin{equation}
\notag
\begin{aligned}
f_k(\lxbar_k) &= \phi_k(\lxbar_k) + \sum_{r\in \sR_k}\Lambdakrjnonzero(\lxbar_{k-1})\Gkrzero(\lxbar_k)\\
&= \phi_k(\lxbar_k) - \Ak(\lxbar_{k-1})\left[\Omegak(\lxbar_{k-1})^{-1} + \Sigmak(\lxbar_{k-1})\right]^{-1}\Gkzero(\lxbar_k)\\
&= \phi_k(\lxbar_k) + \Lambdak(\lxbar_{k-1})\Gkzero(\lxbar_k).
\end{aligned}
\end{equation}
Further, for each $r \in \sR_k$,
\begin{equation}
\notag
f_{(r)}(\lxbar_{k}) = -\gamma_{r}^{-1}\lambdakrj(\lxbar_{k-1})\*\Lambda_0^{(k,r)}(\lxbar_{k-1})\gkrjzero(\lxbar_{k}).
\end{equation}
This yields the projection for each $k$. Summing the results over  $k \in [K]$ completes the proof.
\end{proof}

\begin{proof}[Proof of Theorem~\ref{thm:efficiency}]
Now we calculate the semiparametric efficiency lower bound. 

For a vector $D=(D_1,\ldots,D_p)^\top$ whose components
belong to $\sH$, we use the notation
\[
\norm{D}_{\sH}^{\otimes 2}
:=
\left(\langle D_a,D_b\rangle_{\sH}\right)_{a,b=1}^p
\]
for the matrix of componentwise inner products.
We use the analogous convention for a mean-zero,
square-integrable vector-valued function $D$ under $\bP$:
\[
\norm{D}_{\lpzero(\bP)}^{\otimes 2}
=
\bE_{\bP}\left[D(X)D(X)^\top\right].
\]
The semiparametric efficiency bound is therefore
$\norm{D}_{\sH}^{\otimes 2}$ when $D$ is the efficient
influence function in \eqref{eq:apdx_EIF}.

Recall the efficient influence function \eqref{eq:apdx_EIF} derived in Theorem~\ref{thm:apdx_EIF}.  Denote
$f_k(\lxbar_k) = \phi_k(\lxbar_k) + \Lambdak(\lxbar_{k-1})\Gkzero(\lxbar_k)$ for each $k \in [K]$, and $f_{(r)}(\lxbar_{k}) = -\gamma_{r}^{-1}\lambdakrj(\lxbar_{k-1})\Lambdakrj(\lxbar_{k-1})\gkrjzero(\lxbar_{k})$ for each $r \in [R]$. The efficient influence function can be written as 
$$\sum_{k=1}^K\left[f_k(\lxbar_{k, \text{T}}) + \sum_{r \in \sR_k}\gamma_{r}f_{(r)} (\lxbar_{k, \Source})\right],$$
where $f_k(\lxbar_{k, \text{T}}) + \sum_{r \in \sR_k}\gamma_{r}f_{(r)} (\lxbar_{k, \Source}) \in \sH_k$ for each $k\in [K]$. By the direct sum decomposition of $\sH$, it remains to calculate the $\sH$-outer product of $f_k(\lxbar_{k, \text{T}}) + \sum_{r \in \sR_k}\gamma_{r}f_{(r)} (\lxbar_{k, \Source}) \in \sH_k$ and sum them together. For each $k \in [K]$, by the definition of $\sH$, we have:
\begin{equation}
\notag
\begin{aligned}
\norm{f_k(\lxbar_{k, \text{T}}) + \sum_{r \in \sR_k}\gamma_{r}f_{(r)} (\lxbar_{k, \Source})}^{\otimes 2}_{\sH}=\norm{f_k(\lxbar_{k})}_{\lpzero(\Pstar)}^{\otimes 2} + \sum_{r \in \sR_k}\gamma_{r}\norm{f_{(r)}(\lxbar_{k})}_{\lpzero\left(\Qkrj\right)}^{\otimes 2}.
\end{aligned}
\end{equation}
Denote $\Sk(\lxbar_{k-1}) = \Omegak(\lxbar_{k-1})^{-1} + \Sigmak(\lxbar_{k-1})$. 
First consider the term $\norm{f_k(\lxbar_{k})}_{\lpzero(\Pstar)}^{\otimes 2}$. We have:
\begin{equation}
\notag
\begin{aligned}
&\norm{f_k(\lxbar_{k})}_{\lpzero(\Pstar)}^{\otimes 2}\\
&= \norm{\phi_k(\lxbar_k) - \Ak(\lxbar_{k-1})\Sk(\lxbar_{k-1})^{-1}\Gkzero(\lxbar_k)}_{\lpzero(\Pstar)}^{\otimes 2}\\
&= \norm{\phi_k(\lxbar_k) - \Bk(\lxbar_{k-1})\Gkzero(\lxbar_k) + \set{\Bk(\lxbar_{k-1}) - \Ak(\lxbar_{k-1})\Sk(\lxbar_{k-1})^{-1}}\Gkzero(\lxbar_k)}_{\lpzero(\Pstar)}^{\otimes 2}\\
&= \norm{\phi_k(\lxbar_k) - \Bk(\lxbar_{k-1})\Gkzero(\lxbar_k)}_{\lpzero(\Pstar)}^2 + \norm{\set{\Bk(\lxbar_{k-1}) - \Ak(\lxbar_{k-1})\Sk(\lxbar_{k-1})^{-1}}\Gkzero(\lxbar_k)}_{\lpzero(\Pstar)}^{\otimes 2}\\
&= \Var_{\Pstar}[\phi_k(\xbar_k)] - \bE_{\Pstar}\left[\Ak(\xbar_{k-1})\Sigmak(\xbar_{k-1})^{-1}\Ak(\xbar_{k-1})^\top\right] \\
&+ \bE_{\Pstar}\set{\Ak(\xbar_{k-1})\left[\Sigmak(\xbar_{k-1})^{-1} - \Sk(\xbar_{k-1})^{-1}\right]\Sigmak(\xbar_{k-1})\left[\Sigmak(\xbar_{k-1})^{-1} - \Sk(\xbar_{k-1})^{-1}\right]\Ak(\xbar_{k-1})^\top}\\
&=\Var_{\Pstar}[\phi_k(\xbar_k)] -\bE_{\Pstar}\set{\Ak(\xbar_{k-1})\left[2\Sk(\xbar_{k-1})^{-1}-\Sk(\xbar_{k-1})^{-1}\Sigmak(\xbar_{k-1})\Sk(\xbar_{k-1})^{-1}\right]\Ak(\xbar_{k-1})^\top}\\
&=\Var_{\Pstar}[\phi_k(\xbar_k)] -\bE_{\Pstar}\set{\Ak(\xbar_{k-1})\Sk(\xbar_{k-1})^{-1}\left[2\Omegak(\xbar_{k-1})^{-1}+\Sigmak(\xbar_{k-1})\right]\Sk(\xbar_{k-1})^{-1}\Ak(\xbar_{k-1})^\top}\\
&= \scalebox{0.8}{$\Var_{\Pstar}[\phi_k(\xbar_k)] -\bE_{\Pstar}\set{\Ak(\xbar_{k-1})\Sk(\xbar_{k-1})^{-1}\Ak(\xbar_{k-1})^\top}-\bE_{\Pstar}\set{\Ak(\xbar_{k-1})\Sk(\xbar_{k-1})^{-1}\Omegak(\xbar_{k-1})^{-1}\Sk(\xbar_{k-1})^{-1}\Ak(\xbar_{k-1})^\top}$}\\
&= \scalebox{0.9}{$\Var_{\Pstar}[\phi_k(\xbar_k)] -\bE_{\Pstar}\set{\Ak(\xbar_{k-1})\Sk(\xbar_{k-1})^{-1}\Ak(\xbar_{k-1})^\top}-\sum_{r \in \sR_k}\bE_{\Pstar}\set{\*\Lambda_0^{(k,r)}(\xbar_{k-1})\Omegakrj(\xbar_{k-1})^{-1}\*\Lambda_0^{(k,r)}(\xbar_{k-1})^\top}.$}
\end{aligned}
\end{equation}
The term $\sum_{r \in \sR_k}\bE_{\Pstar}\set{\*\Lambda_0^{(k,r)}(\xbar_{k-1})\Omegakrj(\xbar_{k-1})^{-1}\*\Lambda_0^{(k,r)}(\xbar_{k-1})^\top}$ can be re-expressed as
\begin{equation}
\notag
\begin{aligned}
&\sum_{r \in \sR_k}\bE_{\Pstar}\set{\*\Lambda_0^{(k,r)}(\xbar_{k-1})\Omegakrj(\xbar_{k-1})^{-1}\*\Lambda_0^{(k,r)}(\xbar_{k-1})^\top} \\
&=\sum_{r \in \sR_k}\bE_{\Pstar}\set{\*\Lambda_0^{(k,r)}(\xbar_{k-1})\Omegakrj(\xbar_{k-1})^{-1}\Omegakrj(\xbar_{k-1})\Omegakrj(\xbar_{k-1})^{-1}\*\Lambda_0^{(k,r)}(\xbar_{k-1})^\top}\\
&=\sum_{r \in \sR_k}\bE_{\Pstar}\set{\*\Lambda_0^{(k,r)}(\xbar_{k-1})\Omegakrj(\xbar_{k-1})^{-1}\Omegakrj(\xbar_{k-1})\Omegakrj(\xbar_{k-1})^{-1}\*\Lambda_0^{(k,r)}(\xbar_{k-1})^\top}\\
&=\sum_{r \in \sR_k}\bE_{\Pstar}\set{\*\Lambda_0^{(k,r)}(\xbar_{k-1})\Omegakrj(\xbar_{k-1})^{-1}\*\Lambda_0^{(k,r)}(\xbar_{k-1})^\top}
\end{aligned}
\end{equation}
Next, for the term $\sum_{r \in \sR_k}\gamma_{r}\norm{f_{(r)}(\lxbar_{k})}_{\lpzero\left(\Qkrj\right)}^{\otimes 2}$, we have
\begin{equation}
\notag
\begin{aligned}
&\sum_{r \in \sR_k}\gamma_{r}\norm{f_{(r)}(\lxbar_{k})}_{\lpzero\left(\Qkrj\right)}^{\otimes 2}\\
&= \sum_{r \in \sR_k}\bE_{\Qkrj}\left[\lambdakrj(\xbar_{k-1})\*\Lambda_0^{(k,r)}(\xbar_{k-1})\Omegakrj(\xbar_{k-1})^{-1}\*\Lambda_0^{(k,r)}(\xbar_{k-1})^\top\right]\\
&= \sum_{r \in \sR_k}\bE_{\Pstar}\left[\*\Lambda_0^{(k,r)}(\xbar_{k-1})\Omegakrj(\xbar_{k-1})^{-1}\*\Lambda_0^{(k,r)}(\xbar_{k-1})^\top\right].\\
\end{aligned}
\end{equation}
Combining the results above, it follows that the semiparametric efficiency bound is
\begin{equation}
\notag
\begin{aligned}
&\sum_{k=1}^K \set{\Var_{\Pstar}[\phi_k(\xbar_k)] -\bE_{\Pstar}\set{\Ak(\xbar_{k-1})\Sk(\xbar_{k-1})^{-1}\Ak(\xbar_{k-1})^\top}}\\
&=\sum_{k=1}^K\Var_{\Pstar}[\phi_k(\xbar_k)] - \sum_{k=1}^K\bE_{\Pstar}\set{\Ak(\xbar_{k-1})\Sk(\xbar_{k-1})^{-1}\Ak(\xbar_{k-1})^\top}\\
&= \Var_{\Pstar}[\vp(X)] - \sum_{k=1}^K\bE_{\Pstar}\set{\Ak(\xbar_{k-1})\left[\Omegak(\xbar_{k-1})^{-1} + \Sigmak(\xbar_{k-1})\right]^{-1}\Ak(\xbar_{k-1})^\top}.
\end{aligned}
\end{equation}
This completes the proof.
\end{proof}

\section{Proof of Theorem~\ref{thm:est}}
\label{sec:apdx_est}
We remind readers of the following notations:
$$\Gkzero(\lxbar_k) := G^{(k)}\left(x_k;\Pkcon(
\lxbar_{k-1}
)\right) = G^{(k)}\left(x_k; \betakzero(\lxbar_{k-1}), \etakzero(\lxbar_{k-1})\right),$$
$$\Gkhat(\lxbar_k) := G^{(k)}\left(x_k; \betakhat(\lxbar_{k-1}), \etakhat(\lxbar_{k-1})\right),$$
$$\gkrjzero(\lxbar_{k(r)}) = \gkrj\left(x_{k(r)};\Qkcon(
\lxbar_{{k(r)}-1}
)\right) := \gkrj\left(x_{k(r)}; \betakrzero(\lxbar_{{k(r)}-1}), \etakrjzero(\lxbar_{{k(r)}-1})\right),$$
and
$$\gkrjhat(\lxbar_{k(r)}) = \gkrj\left(x_{k(r)}; \betakrhat(\lxbar_{{k(r)}-1}), \etakrjhat(\lxbar_{{k(r)}-1})\right).$$

Further, we adopt the following empirical process notations: for a measurable function $f: \sX \to \bR^p$, let $\bP_n f = \frac{1}{n}\sum_{i=1}^nf(X_i)$ denote the empirical mean of $f$ on the target data, let $\Pstar f = \bE_{\Pstar}[f(X)]$ denote the true mean of $f$ on the target distribution $\Pstar$, and let $\bG_nf = \sqrt{n}\left(\bP_nf - \Pstar f\right)$ denote the empirical process. Similarly, for each $r \in \bR$, $\bQ^{(r)}_{n_r}f = \frac{1}{n_r}\sum_{i=1}^{n_r}f\left(X_i^{(r)}\right)$, $\Qkrj f = \bE_\Qkrj[f(X)]$, and $\bG_{n_r}^{(r)}f = \sqrt{n_r}\left(\bQ^{(r)}_{n_r}f - \Qkrj f\right)$

\subsection{Additional assumptions}
We state additional assumptions for Theorem~\ref{thm:est}. Recall Assumption~\ref{asu:est_derivative}. For each $k \in [K]$, let 
\begin{equation}
\label{eq:apdx_second_order_bias_target}
\begin{aligned}
&R_{k}\left(\lxbar_{k-1}; \betakzero, \etakzero, \betakhat, \etakhat \right)\\
&= \bE_{\Pkcon}\left[\Gkhat-\Gkzero\mid \xbar_{k-1} = \lxbar_{k-1}\right] +\left(\betakhat - \betakzero\right)(\lxbar_{k-1})\\
&\quad - \partial_{\etak, \etakhat - \etakzero}\bE_{\Pkcon}\left[G^{(k)}\left(X_k; \betakzero(\lxbar_{k-1}), \etakzero(\lxbar_{k-1})\right)\mid \xbar_{k-1} = \lxbar_{k-1}\right]
\end{aligned}
\end{equation}
denote the second-order remainder term of the bias from estimating $\Gkzero$. Similarly, for each $r \in [R]$, let
\begin{equation}
\label{eq:apdx_second_order_bias_source}
\begin{aligned}
&R_{(r)}\left(\lxbar_{k(r)-1}; \betakrzero, \etakrjzero, \betakrhat, \etakrjhat \right)\\
&= \bE_{\Qkcon}\left[\gkrjhat-\gkrjzero\mid \xbar_{k(r)-1} = \lxbar_{k(r)-1}\right] +\left(\betakrhat - \betakrzero\right)(\lxbar_{k(r)-1})\\
&\quad - \partial_{\etakrj, \etakrjhat - \etakrjzero}\bE_{\Qkcon}\left[\gkrjzero\left(X_{k(r)}; \betakrzero(\lxbar_{k(r)-1}), \etakrjzero(\lxbar_{k(r)-1})\right)\mid \xbar_{k(r)-1} = \lxbar_{k(r)-1}\right]
\end{aligned}
\end{equation}
denote the second-order remainder term of the bias from estimating $\gkrj$. 

\begin{assumption}[Rate of the second-order bias terms]
\label{asu:apdx_second_order}
For each $k \in [K]$,
$$\Pstar \norm{R_k\left(\xbar_{k-1}; \betakzero, \etakzero, \betakhat, \etakhat \right)}_1 = \littleO_p(n^{-1/2}).$$
For each $r \in [R]$,
$$\Pstar \norm{R_{(r)}\left(\xbar_{k(r)-1}; \betakrzero, \etakrjzero, \betakrhat, \etakrjhat \right)}_1 = \littleO_p(n^{-1/2}).$$
\end{assumption}
Assumption~\ref{asu:apdx_second_order} requires that the second-order remainder terms of the biases are sufficiently small. This depends on the convergence rate of nuisance estimators $\set{\etakhat}_{k=1}^K$ and $\set{\etakrjhat}_{r=1}^R$ and is usually achieved under a set of product-rate conditions.

\begin{assumption}[Additional rate requirements]
\label{asu:apdx_rate}
The following holds.
\begin{enumerate}
    \item [(i)] For all $k \in [K]$:
    \begin{enumerate}
        \item [(a)] $\norm{\Lambdakhat(\lxbar_{k-1}) - \Lambdak(\lxbar_{k-1})}_{\sL^2(\Pstar)} = \littleO_p(1)$,
        \item [(b)] $\norm{\Gkhat(\lxbar_{k}) - \Gkzero(\lxbar_{k})}_{\sL^2(\Pstar)} = \littleO_p(1)$.
    \end{enumerate}
    \item [(ii)] For all $r \in [R]$:
    \begin{enumerate}
        \item [(a)] $\norm{\lambdakrjhat(\lxbar_{k(r)-1}) - \lambdakrj(\lxbar_{k(r)-1})}_{\sL^2\left(\Qkrj\right)} = \littleO_p(1)$,
        \item [(b)] $\norm{\gkrjhat(\lxbar_{k(r)}) - \gkrjzero(\lxbar_{k(r)})}_{\sL^2\left(\Qkrj\right)} = \littleO_p(1)$,
        \item [(c)] $\norm{\lambdakrjhat(\lxbar_{k(r)-1}) - \lambdakrj(\lxbar_{k(r)-1})}_{\sL^2\left(\Qkrj\right)}\norm{\gkrjhat(\lxbar_{k(r)}) - \gkrjzero(\lxbar_{k(r)})}_{\sL^2\left(\Qkrj\right)} = \littleO_p(n^{-1/2})$.
    \end{enumerate}
\end{enumerate}
\end{assumption}
(i)(a), (i)(b), (ii)(a) and (ii)(b) require consistent estimation of unknown functionals. (ii)(c) is an additional product-rate requirement. We note that neither Assumptions~\ref{asu:apdx_second_order} and~\ref{asu:apdx_rate} requires estimation of an infinite-dimensional functional at the parametric $n^{-\frac{1}{2}}$ rate. We translate these assumptions to specific rate requirements in our examples.

\begin{assumption}[Asymptotically uniformly bounded estimators]
\label{asu:apdx_bounded_est}
For each $r \in [R]$, 
$$\norm{\lambdakrjhat\left(\lxbar_{k(r)-1}\right)}_{\sL^\infty(\Pstar)} = \bigO_p(1), \quad \norm{\lambdakrjhat\left(\lxbar_{k(r)-1}\right)^{-1}}_{\sL^\infty(\Pstar)} = \bigO_p(1).$$
For each $k \in [K]$,
$$\norm{\Lambdakhat\left(\lxbar_{k-1}\right)}_{\sL^\infty(\Pstar)} = \bigO_p(1).$$
\end{assumption}

\subsection{Proof of Theorem~\ref{thm:est}}
\begin{proof}
Without loss of generality, we assume that all unknown parameters are estimated on independent data, and consider the following estimator
\begin{equation}
\label{eq:apdx_re_est}
\hat{\theta}^{\text{borrow}} = \hat{\theta}_n + \sum_{k=1}^K\bP_n\Lambdakhat\Gkhat- \sum_{r=1}^R\bQ^{(r)}_{n_r}\lambdakrjhat\Lambdakrhat\gkrjhat,
\end{equation}
which is asymptotically equivalent to the cross-fitting estimator \eqref{eq:est}. For each $k \in [K]$, $\sqrt{n}\bP_n\left(\Lambdakhat\Gkhat\right)$ can be written as
\begin{equation}
\label{eq:apdx_decomp_target}
\begin{aligned}
&\sqrt{n}\bP_n\left(\Lambdakhat\Gkhat\right)\\
&= \sqrt{n}\bP_n\left[\Lambdakhat\Gkzero\right] + \sqrt{n}\bP_n\left[\Lambdakhat\left(\Gkhat-\Gkzero\right)\right]\\
&= \sqrt{n}\bP_n\Lambdak\Gkzero + \underbrace{{\bG_n\left[\left(\Lambdakhat-\Lambdak\right)\Gkzero\right]}}_{\text{T.I}} + \underbrace{\sqrt{n}\Pstar\left[\left(\Lambdakhat-\Lambdak\right)\Gkzero\right]}_{\text{T.II}} \\
&\quad + \underbrace{\bG_n\left[\Lambdakhat\left(\Gkhat-\Gkzero\right)\right]}_{\text{T.III}}+\underbrace{\sqrt{n}\Pstar\left[\Lambdakhat\left(\Gkhat-\Gkzero\right)\right]}_{\text{T.IV}}.
\end{aligned}
\end{equation}
T.I and T.III are empirical process terms, and we will show later that they both converge to $0$ in probability. T.II is exactly $0$ because, by the property of conditional efficient influence functions, $$\bE_{\Pkcon}\left[\Gkzero(\xbar_{k})\mid \xbar_{k-1} = \lxbar_{k-1}\right] = 0$$ 
for all $\lxbar_{k-1}$. T.IV is the bias of $\Gkhat$. We will discuss how to deal with T.IV later in the proof. Combining these results, we have that
\begin{equation}
\sqrt{n}\bP_n\left(\Lambdakhat\Gkhat\right) =  \sqrt{n}\bP_n\Lambdak\Gkzero + \underbrace{\sqrt{n}\Pstar\left[\Lambdakhat\left(\Gkhat-\Gkzero\right)\right]}_{\text{T.IV}} + \littleO_p(1). 
\end{equation}

Similarly, we decompose $\Qnkrj\left(\lambdakrjhat\Lambdakrjhat\gkrjhat\right)$ as
\begin{equation}
\label{eq:apdx_decomp_source}
\begin{aligned}
&\Qnkrj\left(\lambdakrjhat\Lambdakrjhat\gkrjhat\right) \\
&= \Qnkrj\left(\lambdakrj\Lambdakrj\gkrjzero\right) + \frac{1}{{\sqrt{n_r}}}\underbrace{\Gnkrj\left[\left(\lambdakrjhat\Lambdakrjhat - \lambdakrj\Lambdakrj\right)\gkrjzero\right]}_{\text{S.I}}\\
&\quad + \underbrace{\Qkrj\left[\left(\lambdakrjhat\Lambdakrjhat - \lambdakrj\Lambdakrj\right)\gkrjzero\right]}_{\text{S.II}} + \frac{1}{\sqrt{n_r}}\underbrace{\Gnkrj\left[\lambdakrjhat\Lambdakrjhat\left(\gkrjhat-\gkrjzero\right)\right]}_{\text{S.III}}\\
&\quad + \underbrace{\Qkrj\left[\lambdakrjhat\Lambdakrjhat\left(\gkrjhat-\gkrjzero\right)\right]}_{\text{S.IV}}.
\end{aligned}
\end{equation}
S.I and S.III are empirical process terms that we later show converge to $0$ in probability. S.II is exactly $0$ because $\gkrjzero$ is a conditional efficient influence function. S.IV is the bias of $\gkrjhat$, which we discuss in detail later in the proof. Therefore, we have
\begin{equation}
\begin{aligned}
&\Qnkrj\left(\lambdakrjhat\Lambdakrjhat\gkrjhat\right) \\
&= \Qnkrj\left(\lambdakrj\Lambdakrj\gkrjzero\right) + \underbrace{\Qkrj\left[\lambdakrjhat\Lambdakrjhat\left(\gkrjhat-\gkrjzero\right)\right]}_{\text{S.IV}} + \littleO_p\left(\frac{1}{\sqrt{n_r}}\right). 
\end{aligned}
\end{equation}

\paragraph{Bias terms.} We now consider the bias terms T.IV and S.IV. T.IV can be written as
\begin{equation}
\notag
\begin{aligned}
\text{T.IV} = \sqrt{n}\Pstar\left[\Lambdakhat\left(\Gkhat-\Gkzero\right)\right] = \sqrt{n}\bE_{\Pstar}\left[\Lambdakhat(\xbar_{k-1})\bE_{\Pkcon}\left(\Gkhat-\Gkzero\mid \xbar_{k-1}\right)\right],
\end{aligned}
\end{equation}
where we take the conditional expectation given $\xbar_{k-1}$. We now look at the conditional expectation $\bE_{\Pkcon}\left[\Gkhat-\Gkzero\mid \xbar_{k-1}\right]$. Consider the function $$a \to \bE_{\Pkcon}\left[G^{(k)}\left(X_k; (1-a)\betakzero(\lxbar_{k-1}) +  a\betakhat(\lxbar_{k-1}), (1-a)\etakzero(\lxbar_{k-1}) + a\etakhat(\lxbar_{k-1})\right)\right]$$ for $a \in [0,1]$ and  differentiate with respect to $a$ at $a = 0$. By Taylor's expansion and Assumption~\ref{asu:est_derivative},
\begin{equation}
\notag
\begin{aligned}
&\bE_{\Pkcon}\left(\Gkhat-\Gkzero\mid \xbar_{k-1} = \lxbar_{k-1}\right) \\
&= -\left(\betakhat - \betakzero\right)(\lxbar_{k-1}) + \partial_{\etak, \etakhat - \etakzero}\bE_{\Pkcon}\left[G^{(k)}\left(X_k; \betakzero(\lxbar_{k-1}), \etakzero(\lxbar_{k-1})\right)\mid \xbar_{k-1} = \lxbar_{k-1}\right]\\
&\quad + R_k\left(\lxbar_{k-1}; \betakzero, \etakzero, \betakhat, \etakhat \right) \\
&= -\left(\betakhat - \betakzero\right)(\lxbar_{k-1}) + R_{k}\left(\lxbar_{k-1}; \betakzero, \etakzero, \betakhat, \etakhat \right),
\end{aligned}
\end{equation}
where $\partial_{\etak, \etakhat - \etakzero}\bE_{\Pkcon}\left[G^{(k)}\left(X_k; \betakzero(\lxbar_{k-1}), \etakzero(\lxbar_{k-1})\right)\mid \xbar_{k-1} = \lxbar_{k-1}\right]$ is the G\^ateaux derivative of the conditional expectation with respect to $\etak$ at $\etakzero$ in the direction
$\etakhat - \etakzero$. This term is $0$ by Assumption~\ref{asu:est_orthogonality}. The term $R_{k}\left(\lxbar_{k-1}; \betakzero, \etakzero, \betakhat, \etakhat \right)$ defined in \eqref{eq:apdx_second_order_bias_target} is the second-order remainder. Then,
\begin{equation}
\notag
\begin{aligned}
&\norm{\Pstar\left[\Lambdakhat R_{k}\left(\xbar_{k-1}; \betakzero, \etakzero, \betakhat, \etakhat \right)\right]}\\
&\le \norm{\Pstar\norm{\Lambdakhat R_{k}\left(\xbar_{k-1}; \betakzero, \etakzero, \betakhat, \etakhat \right)}_1}\\
&\le \norm{\Pstar\norm{\Lambdakhat}_1\norm{ R_{k}\left(\xbar_{k-1}; \betakzero, \etakzero, \betakhat, \etakhat \right)}_1}\\
& \lesssim \norm{\Lambdakhat}_{\sL^{\infty}(\Pstar)}\norm{ \Pstar \norm{ R_{k}\left(\lxbar_{k-1}; \betakzero, \etakzero, \betakhat, \etakhat \right)}_1}\\
&= \littleO_p(n^{-1/2}),
\end{aligned}
\end{equation}
where $\norm{\Lambdakhat(\xbar_{k-1})}_{\sL^\infty(\Pstar)} = \bigO_p(1)$ and $\Pstar \norm{ R_{k}\left(\lxbar_{k-1}; \betakzero, \etakzero, \betakhat, \etakhat \right)}_1 = \littleO_p(n^{-1/2})$ follows from  Assumption\ref{asu:apdx_bounded_est} and~\ref{asu:apdx_second_order}.
Thus,
\begin{equation}
\label{eq:apdx_bias_target}
\begin{aligned}
\text{T.IV} &= -\sqrt{n}\Pstar\left[\Lambdakhat\left(\betakhat - \betakzero\right)\right] + \sqrt{n}\Pstar\left[\Lambdakhat R_{k}\left(\lxbar_{k-1}; \betakzero, \etakzero, \betakhat, \etakhat \right)\right]\\
&= -\sqrt{n}\Pstar\left[\Lambdakhat\left(\betakhat - \betakzero\right)\right] + \littleO_p(1)\\
&= -\sum_{r\in\sR_k}\sqrt{n}\Pstar\left[\Lambdakrhat\left(\betakrhat - \betakrzero\right)\right] + \littleO_p(1).
\end{aligned}
\end{equation}

Similarly, for S.IV we have
\begin{equation}
\notag
\begin{aligned}
\text{S.IV} &= \Qkrj\left[\lambdakrj\Lambdakrjhat\left(\gkrjhat - \gkrjzero\right)\right] + \Qkrj\left[\left(\lambdakrjhat - \lambdakrj\right)\Lambdakrjhat\left(\gkrjhat - \gkrjzero\right)\right] \\
&=\Qkrj\left[\lambdakrj\Lambdakrjhat\bE_{\Qkcon}\left(\gkrjhat - \gkrjzero\mid \xbar_{k(r)-1} = \lxbar_{k(r)-1}\right)\right]\\
&\quad+ \Qkrj\left[\left(\lambdakrjhat - \lambdakrj\right)\Lambdakrjhat\left(\gkrjhat - \gkrjzero\right)\right]\\
&=\Pstar\left[\Lambdakrjhat\bE_{\Qkcon}\left(\gkrjhat - \gkrjzero\mid \xbar_{k(r)-1} = \lxbar_{k(r)-1}\right)\right]\\
&\quad + \Qkrj\left[\left(\lambdakrjhat - \lambdakrj\right)\Lambdakrjhat\left(\gkrjhat - \gkrjzero\right)\right],
\end{aligned}
\end{equation}
where in the second-to-last equality we take the conditional expectation given $\xbar_{k(r)-1}$, and in the last equality we use the density ratio $\lambdakrj$ to convert the marginal expectation from $\Qk$ to $\Pk$. By Taylor's expansion and Assumption~\ref{asu:est_derivative}, the conditional expectation $\bE_\Qkcon\left(\gkrjhat-\gkrjzero\mid \xbar_{k-1} = \lxbar_{k-1}\right)$ can be written as
\begin{equation}
\notag
\begin{aligned}
&\bE_\Qkcon\left(\gkrjhat-\gkrjzero\mid \xbar_{k(r)-1} = \lxbar_{k(r)-1}\right) \\
&= -\left(\betakrhat - \betakrzero\right)(\lxbar_{k(r)-1})\\
&\quad+ \partial_{\etakrj, \etakrjhat - \etakrjzero}\bE_\Qkcon\left[\gkrj\left(X_{k(r)}; \betakrzero(\lxbar_{k(r)-1}), \etakrjzero(\lxbar_{k(r)-1})\right)\mid \xbar_{k(r)-1} = \lxbar_{k(r)-1}\right]\\
&\quad + R_{(r)}\left(\lxbar_{k(r)-1}; \betakrzero, \etakrjzero, \betakrhat, \etakrjhat \right) \\
&= -\left(\betakrhat - \betakrzero\right)(\lxbar_{k(r)-1}) + R_{(r)}\left(\lxbar_{k(r)-1}; \betakrzero, \etakrjzero, \betakrhat, \etakrjhat \right),
\end{aligned}
\end{equation}
where again we use Assumption~\ref{asu:est_orthogonality} to show that the Gateaux derivative term is $0$. Similarly,
\begin{equation}
\notag
\begin{aligned}
&\norm{\Pstar\left[\Lambdakrjhat R_{(r)}\left(\lxbar_{k(r)-1}; \betakrzero, \etakrjzero, \betakrhat, \etakrjhat \right)\right]}\\
&\le\norm{\Pstar\norm{\Lambdakrjhat R_{(r)}\left(\lxbar_{k(r)-1}; \betakrzero, \etakrjzero, \betakrhat, \etakrjhat \right)}_{1}}\\
&\le\norm{\Pstar\norm{\Lambdakrjhat}_1\norm{R_{(r)}\left(\lxbar_{k(r)-1}; \betakrzero, \etakrjzero, \betakrhat, \etakrjhat \right)}_{1}}\\
& \lesssim \norm{\Lambdakrjhat}_{\sL^\infty(\Pstar)}\norm{\Pstar \norm{R_{(r)}\left(\xbar_{k(r)-1}; \betakrzero, \etakrjzero, \betakrhat, \etakrjhat \right)}_1}\\
&= \littleO_p(n^{-1/2}),
\end{aligned}
\end{equation}
where $\norm{\Lambdakhat(\xbar_{k-1})}_{\sL^\infty(\Pstar)} = \bigO_p(1)$ and $\Pstar \norm{ R_{k}\left(\lxbar_{k-1}; \betakzero, \etakzero, \betakhat, \etakhat \right)}_1 = \littleO_p(n^{-1/2})$ follows from  Assumption\ref{asu:apdx_bounded_est} and~\ref{asu:apdx_second_order}.

We further have
\begin{equation}
\notag
\begin{aligned}
&\norm{\Qkrj\left[\left(\lambdakrjhat - \lambdakrj\right)\Lambdakrjhat\left(\gkrjhat - \gkrjzero\right)\right]}\\
&\le\norm{\Qkrj\norm{\left(\lambdakrjhat - \lambdakrj\right)\Lambdakrjhat\left(\gkrjhat - \gkrjzero\right)}_1}\\
&\le\norm{\Qkrj\left\lvert\lambdakrjhat - \lambdakrj\right\rvert_1\norm{\Lambdakrjhat}_1\norm{\left(\gkrjhat - \gkrjzero\right)}_1}\\
&\lesssim \norm{\Lambdakrjhat}_{\sL^\infty(\Pstar)} \norm{\lambdakrjhat - \lambdakrj}_{\sL^2\left(\Qkrj\right)} \norm{\left(\gkrjhat - \gkrjzero\right)}_{\sL^2\left(\Qkrj\right)}\\
&= \littleO_p\left(\frac{1}{\sqrt{n}}
\right),
\end{aligned}
\end{equation}
which follows from Assumption~\ref{asu:apdx_bounded_est} and Assumption~\ref{asu:apdx_rate}.

Combining these results, we have that
\begin{equation}
\label{eq:apdx_bias_source}
\begin{aligned}
\text{S.IV} &= -\Pstar\left[\Lambdakrjhat\left(\betakrhat - \betakrzero\right)\right] + \Pstar\left[\Lambdakrjhat R_{(r)}\left(\lxbar_{k(r)-1}; \betakrzero, \etakrjzero, \betakrhat, \etakrjhat \right)\right]\\
&\quad +  \Qkrj\left[\left(\lambdakrjhat - \lambdakrj\right)\Lambdakrjhat\left(\gkrjhat - \gkrjzero\right)\right]\\
&= -\Pstar\left[\Lambdakrjhat\left(\betakrhat - \betakrzero\right)\right] + \littleO_p(n^{-1/2}).
\end{aligned}
\end{equation}

\paragraph{Empirical process terms.} We consider the terms T.I, T.III, S.I, and S.III. $\Lambdakrjhat$, $\Gkhat$, $\lambdakrjhat$, and $\gkrj$ are treated as fixed sequences of functions conditional on the data they were trained on. 

We show that these terms all converge to $0$ in probability in the same way. In general, consider fixed sequences of functions $\hat{f}_n$ and $\Tilde{f}_n$ in $\sL^2(\Pstar)$ such that
$$\norm{\hat{f}_n-\Tilde{f}_n}_{\sL^2(\Pstar)} = \littleO(1).$$
Then, by Markov's inequality, for any $\epsilon > 0$ we have
\begin{equation}
\notag
\begin{aligned}
\bP\set{\norm{\bG_n\left(\hat{f}_n-\Tilde{f}_n\right)} > \epsilon} &=
\bP\set{\norm{\frac{1}{n}\sum_{i=1}^n\left[\hat{f}_n(X_i)-\Tilde{f}_n(X_i)\right] - \bE\left[\hat{f}_n(X)-\Tilde{f}_n(X)\right]}^2 > \frac{\epsilon^2}{n}}\\
&\le \frac{n\Var\left[\hat{f}_n(X) - \Tilde{f}_n(X)\right] }{n\epsilon^2}\\
&\le \frac{\norm{\hat{f}_n-\Tilde{f}_n}_{\sL^2(\Pstar)}}{\epsilon^2} \\
& = \littleO(1).
\end{aligned}
\end{equation}

Now, to show that T.I, T.III, S.I, and S.III are all of the order $\littleO_p(1)$, we only need to show that the corresponding fixed sequence of functions in each term converges to $0$ in $\sL^2$. For T.I, by Assumption~\ref{asu:apdx_rate}, 
\begin{equation}
\notag
\begin{aligned}
&\norm{\left(\Lambdakhat(\lxbar_{k-1})-\Lambdak(\lxbar_{k-1})\right)\Gkzero(\lxbar_{k})}^2_{\sL^2(\Pstar)} \\
&= 
\scalebox{0.9}{$\text{tr}\left(\bE_{\Pstar}\set{\left(\Lambdakhat(\xbar_{k-1})-\Lambdak(\xbar_{k-1})\right)^\top\left(\Lambdakhat(\xbar_{k-1})-\Lambdak(\xbar_{k-1})\right) \bE_{\Pkcon}\left[\Gkzero(\xbar_{k})\Gkzero(\xbar_{k})^\top \mid \xbar_{k-1}\right]}\right)$} \\
&\lesssim \bE\norm{\Lambdakhat(\lxbar_{k-1})-\Lambdak(\lxbar_{k-1})}^2_{F} \\
&= \littleO_p(1).
\end{aligned}
\end{equation}
For T.III, by Assumption~\ref{asu:apdx_bounded_est} and Assumption~\ref{asu:apdx_rate}, 
\begin{equation}
\notag
\begin{aligned}
&\norm{\Lambdakhat(\lxbar_{k-1})\left(\Gkhat(\lxbar_{k}) - \Gkzero(\lxbar_{k})\right)}^2_{\sL^2(\Pstar)} \\
&\lesssim \norm{\Gkhat(\lxbar_{k}) - \Gkzero(\lxbar_{k})}^2_{\sL^2(\Pstar)} \\
&= \littleO_p(1).
\end{aligned}
\end{equation}
For S.I, by
Assumption~\ref{asu:apdx_bounded_est} and Assumption~\ref{asu:apdx_rate},
\begin{equation}
\notag
\begin{aligned}
&\norm{\left[\lambdakrjhat\Lambdakrjhat-\lambdakrj\Lambdakrj\right]\gkrjzero}^2_{\sL^2\left(\Qkrj\right)} \\
&\le 2\norm{\lambdakrjhat\left[\Lambdakrjhat-\Lambdakrj\right]\gkrjzero}^2_{\sL^2\left(\Qkrj\right)}\\
&\quad+ 2\norm{\Lambdakrj\left[\lambdakrjhat-\lambdakrj\right]\gkrjzero}^2_{\sL^2\left(\Qkrj\right)}\\
&={\scalebox{0.95}{$ 2\text{tr}\left( \bE_{\Qk}\set{\left(\lambdakrjhat\right)^2\left(\Lambdakrjhat-\Lambdakrj\right)^\top\left(\Lambdakrjhat-\Lambdakrj\right) \bE_{\Qkcon}\left[\gkrjzero\gkrjzero^\top \mid \xbar_{k(r)-1}\right]}\right)$}} \\
&\quad + {\scalebox{0.95}{$2\text{tr}\left(\bE_{\Qk}\set{\left(\lambdakrjhat-\lambdakrj\right)^2\left(\Lambdakrj\right)^\top\Lambdakrj \bE_{\Qkcon}\left[\gkrjzero\gkrjzero^\top \mid \xbar_{k(r)-1}\right]}\right) $}}\\
&\lesssim \bE_{\Qkrj}\norm{\Lambdakrjhat(\lxbar_{k(r)-1})-\Lambdakrj(\lxbar_{k(r)-1})}^2_{F} +  \norm{\lambdakrjhat(\lxbar_{k(r)-1})-\lambdakrj(\lxbar_{k(r)-1})}^2_{\sL^2\left(\Qkrj\right)} \\
&= \littleO_p(1).
\end{aligned}
\end{equation}
Finally, for S.III, 
\begin{equation}
\notag
\begin{aligned}
&\norm{\lambdakrjhat\Lambdakrjhat(\lxbar_{k(r)-1})\left(\gkrjhat - \gkrjzero\right)}^2_{\sL^2\left(\Qkrj\right)} \\
&\lesssim  \norm{\gkrjhat(\lxbar_{k(r)}) - \gkrjzero(\lxbar_{k(r)})}^2_{\sL^2\left(\Qkrj\right)} \\
&= \littleO_p(1)
\end{aligned}
\end{equation}
by
Assumption~\ref{asu:apdx_bounded_est} and Assumption~\ref{asu:apdx_rate}.

\textit{Proof of asymptotic normality.}
Recall that $\hat{\theta}_n$ is the efficient target data-only estimator with influence function $\vp(x)$. We have shown that, for each $k \in [K]$,
$$
\sqrt{n}\bP_n\left(\Lambdakhat\Gkhat\right) =  \sqrt{n}\bP_n\Lambdak\Gkzero -\sum_{r\in\sR_k}\sqrt{n}\Pstar\left[\Lambdakrhat\left(\betakrhat - \betakrzero\right)\right] + \littleO_p(1),$$
and, for each $r\in [R]$,  
$$\Qnkrj\left(\lambdakrjhat\Lambdakrjhat\gkrjhat\right) = \Qnkrj\left(\lambdakrj\Lambdakrj\gkrjzero\right) -\Pstar\left[\Lambdakrjhat\left(\betakrhat - \betakrzero\right)\right] + \littleO_p(n^{-1/2}) + \littleO_p\left(\frac{1}{\sqrt{n_r}}\right).$$
Because $\frac{n_r}{n} \to \gamma_r \in (0,\infty]$ for each $r \in [R]$, $\littleO_p\left(\frac{1}{\sqrt{n_r}}\right) = \littleO_p(n^{-1/2})$.

Therefore, the external borrowing estimator $\hat{\theta}^{\text{borrow}}$ \eqref{eq:apdx_re_est} can be written as
\begin{equation}
\begin{aligned}
&\sqrt{n}\left(\hat{\theta}^{\text{borrow}} - \theta\right) \\
&= \sqrt{n}\bP_n(\vp) + \sum_{k=1}^K\sqrt{n}\bP_n\left(\Lambdakhat\Gkhat\right) - \sum_{r=1}^R\sqrt{n}\Qnkrj\left(\lambdakrjhat\Lambdakrjhat\gkrjhat\right) + \littleO_p(1)\\
&= \sqrt{n}\bP_n(\vp) + \sum_{k=1}^K\sqrt{n}\bP_n\left(\Lambdak\Gkzero\right)- \sum_{r=1}^R\sqrt{n}\Qnkrj\left(\lambdakrj\Lambdakrj\gkrjzero\right)\\
&\quad + \underbrace{\sum_{r=1}^R\set{-\sqrt{n}\Pstar\left[\Lambdakrjhat\left(\betakrhat - \betakrzero\right)\right] + \sqrt{n}\Pstar\left[\Lambdakrjhat\left(\betakrhat - \betakrzero\right)\right]}}_{0} + \littleO_p(1)\\
&= \sqrt{n}\bP_n(\vp) + \sum_{k=1}^K\sqrt{n}\bP_n\left(\Lambdak\Gkzero\right)- \sum_{r=1}^R\gamma_{r}^{-\frac{1}{2}}\sqrt{n_r}\Qnkrj\left(\lambdakrj\Lambdakrj\gkrjzero\right) + \littleO_p(1)\\
&= \sqrt{n}\bP_n\left(\vp + \sum_{k=1}^K\Lambdak\Gkzero\right) - \sum_{r=1}^R\sqrt{n_r}\Qnkrj\left(\gamma_{r}^{-\frac{1}{2}}\lambdakrj\Lambdakrj\gkrjzero\right) + \littleO_p(1)\\
\end{aligned}
\end{equation}
completing the proof.
\end{proof}

\section{Technical details of the motivating case study}
\label{sec:apdx_case}

In this section, we provide omitted technical details for the motivating case study in Section~\ref{subsec:motivating_case} of the main text. We formulate sufficient conditions for the case-study model and estimators then show that these conditions imply the assumptions required by the general theorems. Consequently, the efficiency and estimation results reported in the main text follow directly from our general theory. 

\begin{theorem}
\label{thm:apdx_case_ate_efficiency}
Suppose that there exists constants $C \in (0,\infty)$, $c \in (0,1)$, and $\epsilon\in(0,1/2)$ such that the following conditions hold. The target distribution $\Pstar$ satisfies:
\begin{enumerate}
    \item[(i)]  $\bE_{\Pstar}\left[\norm{U}^2\right] < \infty$;
    \item[(ii)] For all $u \in \sU$, $\epsilon < p_0(u) < 1-\epsilon$;
    \item[(iii)] For all $(u,a) \in \sU \times \set{0,1}$, $$\bE_{\bP_{0,2|1}}\left[S^2|U=u, A=a\right] < C, \quad \Var_{\bP_{0,2|1}}\left[S|U=u, A=a\right] > c;$$
    \item[(iv)] For all $(u,a,s) \in \sU \times \set{0,1} \times \sS$, $$\bE_{\bP_{0,3|2}}\left[Y^2|U=u, A=a, S=s\right] < C, \quad \Var_{\bP_{0,3|2}}\left[Y|U=u, A=a, S=s\right] > c.$$
\end{enumerate}
The (S1) source distribution $\bQ^{(1)}_{0}$ satisfies:
\begin{enumerate}
    \item[(i)] For all $(u,a) \in \sU \times \set{0,1}$, $\lambda_0^{(1)}(u,a) \in \left(c,c^{-1}\right)$.;
    \item[(ii)] for all $(u,a) \in \sU \times \set{0,1}$, $$\bE_{\bQ^{(1)}_{0,2|1}}\left[S^2|U=u, A=a\right] < C, \quad Var_{\bQ^{(1)}_{0,2|1}}\left[S|U=u, A=a\right] > c.$$
\end{enumerate}
The (S2) source distribution $\bQ^{(2)}_{0}$ satisfies:
\begin{enumerate}
    \item[(i)] for all $(u,a,s) \in \sU \times \set{0,1} \times \sS$, $\lambda_0^{(1)}(u,a,s) \in \left(c,c^{-1}\right)$.;
    \item[(ii)]  for all $(u,a,s) \in \sU \times \set{0,1} \times \sS$, $$\bE_{\bQ^{(2)}_{0,3|2}}\left[Y^2|U=u, A=a, S=s\right] < C, \quad \Var_{\bQ^{(2)}_{0,3|2}}\left[Y|U=u, A=a, S=s\right] > c.$$
\end{enumerate}
If $n_r/n\to\gamma_r\in(0,\infty]$ for $r=1,2$, the semiparametric efficiency bound for estimating $\theta_0$ using all data is \eqref{eq:efficiency_case}.
\end{theorem}

\begin{proof}
The models are variationally independent and locally nonparametric at the true distributions. By Corollary~\ref{cor:apdx_cond_moment_smooth}, the exchangeable conditional means are conditionally continuously pathwise differentiable and $\sL^2$-pathwise differentiable under both the target and the relevant source models. Their conditional efficient influence functions are $s-\beta_0^{(1)}(u,a)$ and $y-\beta_0^{(2)}(u,a,s)$, with positive conditional variances. The moment and propensity bounds also ensure pathwise differentiability of the ATE with efficient influence function \eqref{eq:ATE_EIF}. The efficiency bound then follows from Theorems~\ref{thm:efficiency}.
\end{proof}

\begin{theorem}
\label{thm:apdx_case_ate_estimation}
Suppose that the conditions of
Theorem~\ref{thm:apdx_case_ate_efficiency} hold.
Let $\hat{\theta}_n$ be a regular asymptotically linear target-data-only estimator with efficient influence function \eqref{eq:ATE_EIF}. Suppose that the estimators of the unknown conditional means, propensity score, density ratios, conditional variances, and conditional covariance are asymptotically uniformly bounded and consistent in $\sL^2$ under the corresponding target or source distributions, and their rates satisfy
\begin{enumerate}
    \item[(i)]
    $\norm{\hat{\lambda}^{(1)}-\lambda^{(1)}_0}_{\sL^2(\Pstar)}
    \norm{\hat{\beta}^{(1)}-\beta^{(1)}_0}_{\sL^2(\Pstar)}
    = \littleO_p(n^{-1/2})$;
    \item[(ii)]
    $\norm{\hat{\lambda}^{(2)}-\lambda^{(2)}_0}_{\sL^2(\Pstar)}
    \norm{\hat{\beta}^{(2)}-\beta^{(2)}_0}_{\sL^2(\Pstar)}
    = \littleO_p(n^{-1/2})$.
\end{enumerate}
Further, suppose that the estimated density ratios and conditional variances are asymptotically uniformly bounded away from zero, and the estimated target propensity score is asymptotically uniformly bounded away from $0$ and $1$. Then, the cross-fitted estimator \eqref{eq:est}, with plug-in coefficients from
\eqref{eq:Lambda_k}, is efficient with all data.
\end{theorem}

\begin{proof}
Both exchangeable functionals $\beta^{(1)}$ and $\beta^{(2)}$ are conditional means, with respective conditional efficient influence functions $s-\beta^{(1)}_0(u,a)$ and $y-\beta^{(2)}_0(u,a,s)$. Their conditional expectations under the true target and relevant source distributions are linear in the candidate conditional means, with derivative $-1$, and involve no nuisance functionals. Thus, Assumptions~\ref{asu:est_orthogonality} and~\ref{asu:est_derivative} hold, and all second-order remainders in Assumption~\ref{asu:apdx_second_order}
are exactly zero.

For $r=1,2$,$$
\hat G^{(r+1)}-G_0^{(r+1)}
=\hat g^{(r)}-g_0^{(r)}
=-\bigl(\hat\beta^{(r)}-\beta_0^{(r)}\bigr).$$
The bounded marginal density ratios imply equivalence of the target and source $\sL^2$ norms for functions of the corresponding marginal distributions. Hence, the assumed consistency gives $\sL^2$-consistency of the fitted conditional influence functions, and conditions~(i) and (ii) imply
$$
\begin{aligned}
&\norm{\hat\lambda^{(r)}-\lambda_0^{(r)}}_{\sL^2(\bQ_0^{(r)})}
 \norm{\hat g^{(r)}-g_0^{(r)}}_{\sL^2(\bQ_0^{(r)})}\\
&\qquad\asymp
 \norm{\hat\lambda^{(r)}-\lambda_0^{(r)}}_{\sL^2(\Pstar)}
 \norm{\hat\beta^{(r)}-\beta_0^{(r)}}_{\sL^2(\Pstar)}
 =\littleO_p(n^{-1/2}).
\end{aligned}
$$

Finally, the assumed bounds and consistency imply that the plug-in coefficient estimators $\Lambdakhat$, $k=2,3$, are uniformly bounded and $\sL^2$-consistent. This also holds when $\gamma_r=\infty$. Together with the density-ratio bounds, these facts verify Assumptions~\ref{asu:apdx_rate} and~\ref{asu:apdx_bounded_est}. The conclusion follows from Theorem~\ref{thm:est}.
\end{proof}

\section{Additional examples}
\label{sec:apdx_exmps}
\subsection{Causal effect estimation with external controls}
\label{subsec:apdx_ate_external_control}
We describe an additional example of causal effect estimation by borrowing from external controls. This problem has been thoroughly studied by \cite{li2023improving} and follow-up works \citep{valancius2024causal, gao2025improving, karlsson2025robust}. We show that this is a special case of our general framework proposed in the main text. Specifically, we recover the efficiency bound and efficient estimator in \cite{li2023improving}. 

We consider the setting of \cite{li2023improving}. Let $X = (U,A,Y) \sim \Pstar$ for covariates $U$, binary treatment $A$, and outcome $Y$. In this example, $K=2$, and we consider the partition $X_1 = U$, $X_2 = (A,Y)$. The inferential target, as in our main example, is the ATE
$$\theta_0 = \bE_{\Pstar}\left[\mu_0(U;1)-\mu_0(U;0)\right].$$ 
with efficient influence function \eqref{eq:ATE_EIF} at $\Pstar$.

We consider one source data under source distribution $\bQ^{(1)}_0$, which aligns with $\Pstar$ via the conditional mean of $Y$ in the control arm, i.e., 
$$\beta_0^{(1)}(u) = B^{(2)}_0(u) = \bE_{\bP_{0,2|1}}[Y\mid U=u, A=0] = \bE_{\bQ^{(1)}_{0,2|1}}[Y\mid U=u, A=0].$$
We assume that all conditional models $\sP_{2|1}$ and $\sQ^{(1)}_{2|1}$ are suitable nonparametric models. The exact regularity conditions are provided later. Let $p_0(u)$ and $p^{(1)}_0(u)$ denote the propensity scores at $\Pstar$ and $\bQ_{0}^{(1)}$, respectively. Then the respective conditional efficient influence functions of $\beta^{(1)}(\cdot)$ at $\Pstar$ and $\bQ^{(1)}_0$ can be expressed as
\begin{equation}
\label{eq:ATE_beta_EIF}
\begin{aligned}
&G^{(2)}(a,y;\beta_0^{(1)}(u), p_0(u)) = \frac{1-a}{1-p_0(u)}\left[y-\beta_0^{(1)}(u)\right];\\
& g^{(1)}\left(a,y;\beta_0^{(1)}(u), p^{(1)}_0(u)\right) = \frac{1-a}{1-p_0^{(1)}(u)}\left[y-\beta_0^{(1)}(u)\right].
\end{aligned}
\end{equation}

The efficiency and estimation results directly follow from our general theory.
\begin{theorem}
\label{thm:apdx_example_ate_efficiency}

Suppose that there exists constants $C \in (0,\infty)$, $c \in (0,1)$, and $\epsilon\in(0,1/2)$ such that the following conditions hold. The target distribution $\Pstar$ satisfies:
\begin{enumerate}
    \item[(i)]  $\bE_{\Pstar}\left[\norm{U}^2\right] < \infty$;
    \item[(ii)] For all $u \in \sU$, $\epsilon < p_0(u) < 1-\epsilon$;
    \item[(iii)] For all $u \in \sU$, $$\bE_{\bP_{0,2|1}}\left[Y^2|U=u\right] < C, \quad \Var_{\bP_{0,2|1}}\left[Y|U=u, A=0\right] > c.$$
\end{enumerate}
The source distribution $\bQ^{(1)}_{0}$ satisfies:
\begin{enumerate}
    \item[(i)] For all $u \in \sU$, $p^{(1)}_0(u) < 1-\epsilon$;
    \item[(ii)] For all $u \in \sU$, $$\bE_{\bQ^{(1)}_{0,2|1}}\left[Y^2|U=u\right] < C, \quad \Var_{\bQ^{(1)}_{0,2|1}}\left[Y|U=u, A=0\right] > c;$$
    \item[(iii)]  For all $u \in \sU$,  $\lambda_0^{(1)}(u) \in \left(c,c^{-1}\right)$.
\end{enumerate}
If $n_1/n\to\gamma_1\in(0,\infty]$ the semiparametric efficiency bound for estimating $\theta_0$ using all data can be expressed as
\begin{equation}
\label{eq:ATE_efficiency}
\Var_{\Pstar}[\vp(X;\Pstar)] - \bE_{\Pstar}\set{\frac{\left[\sigma_0(U)\right]^2}{1-p_0(U)} \times \frac{1}{1+\left[ \frac{\gamma_1}{\lambda_0^{(1)}(U)} \times \frac{1-p_0^{(1)}(U)}{1-p_0(U)} \times \frac{\sigma_0(U)^2}{\sigma_0^{(1)}(U)^2}\right]^{-1}}}.
\end{equation}
\end{theorem}
\begin{proof}
The models are variationally independent and locally nonparametric at the true distributions. For a generic conditional distribution $\bP_{2|1}$, the exchangeable functional can be written as
$$
\beta^{(1)}(\bP_{2|1})(u)
=
\frac{\bE_{\bP_{2|1}}[(1-A)Y\mid U=u]}
     {\bE_{\bP_{2|1}}[1-A\mid U=u]}.
$$
By the moment and propensity bounds, Corollary~\ref{cor:apdx_cond_moment_smooth} implies conditional continuous pathwise differentiability and $\sL^2$-pathwise differentiability under both the target and source models. The corresponding conditional efficient influence functions are given by \eqref{eq:ATE_beta_EIF}, with positive conditional variances. The moment and propensity bounds also ensure pathwise differentiability of the ATE with efficient influence function \eqref{eq:ATE_EIF}. Together with the density-ratio bounds, these conditions allow us to apply Theorem~\ref{thm:efficiency}.

Next, we derive $\*A_0^{(2)}(u)$, $\*\Sigma_0^{(2)}(u)$, and $\*\Omega_0^{(2)}(u)^{-1}$. Write
$$
\sigma_0^2(u)=\Var_{\bP_{0,2|1}}[Y\mid U=u,A=0],
\qquad
[\sigma_0^{(1)}(u)]^2
=\Var_{\bQ^{(1)}_{0,2|1}}[Y\mid U=u,A=0].
$$
The conditional component of the ATE efficient influence function is
$$
\phi_2(x;\Pstar)
=
\frac{a}{p_0(u)}[y-\mu_0(u;1)]
-\frac{1-a}{1-p_0(u)}[y-\mu_0(u;0)].
$$
Since $A(1-A)=0$ and $\beta_0^{(1)}(u)=\mu_0(u;0)$, we obtain
$$
\*A_0^{(2)}(u)=-\*\Sigma_0^{(2)}(u),
\qquad
\*\Sigma_0^{(2)}(u)=\frac{\sigma_0^2(u)}{1-p_0(u)},
\qquad
\*\Omega_0^{(2)}(u)^{-1}
=
\frac{\gamma_1^{-1}\lambda_0^{(1)}(u)[\sigma_0^{(1)}(u)]^2}
     {1-p_0^{(1)}(u)}.
$$
Therefore, by Theorem~\ref{thm:efficiency}, the efficiency gain is
\begin{equation}
\notag
\begin{aligned}
&\bE_{\Pstar}\set{
\*A_0^{(2)}(U)
\left[\*\Sigma_0^{(2)}(U)+\*\Omega_0^{(2)}(U)^{-1}\right]^{-1}
\*A_0^{(2)}(U)^\top}\\
&=
\bE_{\Pstar}\set{
\frac{\sigma_0^2(U)}{1-p_0(U)}
\left[
1+
\frac{\gamma_1^{-1}\lambda_0^{(1)}(U)[1-p_0(U)]
      [\sigma_0^{(1)}(U)]^2}
     {[1-p_0^{(1)}(U)]\sigma_0^2(U)}
\right]^{-1}}.
\end{aligned}
\end{equation}
Subtracting this gain from $\Var_{\Pstar}[\vp(X;\Pstar)]$ yields \eqref{eq:ATE_efficiency}.
\end{proof}
Consider the special case $p_0^{(1)}(u) = 0$, where the source dataset contains only controls, as in \cite{li2023improving}. The efficiency gain is then
\begin{equation}
\notag
\begin{aligned}
&\bE\set{\frac{\sigma_0(U)^2}{1-p_0(U)} \times \frac{1}{1+\left[ \frac{\gamma_1}{\lambda_0^{(1)}(U)} \times \frac{1}{1-p_0(U)} \times \frac{\sigma_0(U)^2}{\left[\sigma_0^{(1)}(U)\right]^2}\right]^{-1}}}\\
&= \bE\set{\sigma_0(U)^2 \times \left[\frac{1}{1-p_0(U)} - \frac{1}{1-p_0(U)+ \frac{\gamma_1}{\lambda_0^{(1)}(U)}  \times \frac{\sigma_0(U)^2}{\left[\sigma_0^{(1)}(U)\right]^2}}\right]},
\end{aligned}
\end{equation}
For $\gamma_1<\infty$, multiplying this gain by $1+\gamma_1$ gives the efficiency gain following Proposition 1 of \cite{li2023improving}, expressed relative to the total sample size. 

\begin{theorem}
\label{thm:apdx_example_ate_estimation}
Suppose that the conditions of Theorem~\ref{thm:apdx_example_ate_efficiency} hold. Let $\hat{\theta}_n$ be a regular asymptotically linear target-data-only estimator with efficient influence function \eqref{eq:ATE_EIF}. Suppose that the estimators of all unknown functionals are asymptotically uniformly bounded and $\sL^2$-consistent, and their rates satisfy the following product-rate conditions,
\begin{enumerate}
    \item[(i)]  $\max\set{\norm{\hat{p}-p_0}_{\sL^2(\Pstar)}, \norm{\hat{p}^{(1)}-p_0^{(1)}}_{\sL^2\left(\bQ^{(1)}_0\right)}}\times\norm{\hat{\beta}^{(1)}-\beta_0^{(1)}}_{\sL^2(\Pstar)} = \littleO_p(n^{-1/2})$;
    \item[(ii)] $\max\set{\norm{\hat{p}-p_0}_{\sL^2(\Pstar)}, \norm{\hat{p}^{(1)}-p_0^{(1)}}_{\sL^2\left(\bQ^{(1)}_0\right)}, \norm{\hat{\beta}^{(1)}-\beta_0^{(1)}}_{\sL^2(\Pstar)}}\times\norm{\hat{\lambda}^{(1)}-\lambda_0^{(1)}}_{\sL^2(\Pstar)} = \littleO_p(n^{-1/2})$.
\end{enumerate}
Further, suppose that the estimated density ratio and conditional variances are asymptotically uniformly bounded away from zero, and the target propensity score estimator is asymptotically uniformly bounded away from $0$ and $1$, while the source propensity score estimator is asymptotically uniformly bounded away from $1$. Then, the estimator \eqref{eq:est} is efficient with all data. 
\end{theorem}
\begin{proof}
We first validate Assumptions~\ref{asu:est_orthogonality}, \ref{asu:est_derivative}, and~\ref{asu:apdx_second_order}. For candidate functions $\beta^{(1)}$ and $p$,
$$
\bE_{\bP_{0,2|1}}
\left[G^{(2)}(A,Y;\beta^{(1)},p)\mid U=u\right]
=
\frac{1-p_0(u)}{1-p(u)}
\left[\beta_0^{(1)}(u)-\beta^{(1)}(u)\right].
$$
At the truth, its derivatives with respect to $p(u)$ and $\beta^{(1)}(u)$ are $0$ and $-1$, respectively. The same argument applies to the source distribution, establishing Assumptions~\ref{asu:est_orthogonality} and~\ref{asu:est_derivative}. The target second-order remainder is
$$
R_2\left(u;\beta_0^{(1)},p_0,\hat{\beta}^{(1)},\hat p\right)
=
\frac{\hat p(u)-p_0(u)}{1-\hat p(u)}
\left[\beta_0^{(1)}(u)-\hat{\beta}^{(1)}(u)\right].
$$
Hence, by the propensity bounds and condition~(i),
$$
\Pstar\norm{R_2}_1
\lesssim
\norm{\hat p-p_0}_{\sL^2(\Pstar)}
\norm{\hat{\beta}^{(1)}-\beta_0^{(1)}}_{\sL^2(\Pstar)}
=
\littleO_p(n^{-1/2}).
$$
The bounded marginal density ratios imply equivalence of the target and source $\sL^2$ norms for functions of $U$. Thus, the same argument gives $\Pstar\norm{R_{(1)}}_1=\littleO_p(n^{-1/2})$, verifying Assumption~\ref{asu:apdx_second_order}.

Next, we verify Assumption~\ref{asu:apdx_rate}. The moment and propensity bounds give
\begin{equation}
\notag
\begin{aligned}
\norm{\hat G^{(2)}-G_0^{(2)}}_{\sL^2(\Pstar)}
&\lesssim
\norm{\hat p-p_0}_{\sL^2(\Pstar)}
+\norm{\hat{\beta}^{(1)}-\beta_0^{(1)}}_{\sL^2(\Pstar)}
=\littleO_p(1),\\
\norm{\hat g^{(1)}-g_0^{(1)}}_{\sL^2(\bQ_0^{(1)})}
&\lesssim
\norm{\hat p^{(1)}-p_0^{(1)}}_{\sL^2(\bQ_0^{(1)})}
+\norm{\hat{\beta}^{(1)}-\beta_0^{(1)}}_{\sL^2(\Pstar)}
=\littleO_p(1).
\end{aligned}
\end{equation}
Condition~(ii) and equivalence of the marginal norms therefore imply
$$
\norm{\hat\lambda^{(1)}-\lambda_0^{(1)}}_{\sL^2(\bQ_0^{(1)})}
\norm{\hat g^{(1)}-g_0^{(1)}}_{\sL^2(\bQ_0^{(1)})}
=
\littleO_p(n^{-1/2}).
$$

Finally, since $\*A_0^{(2)}=-\*\Sigma_0^{(2)}$, use the plug-in estimators
$$
\hat{\*\Sigma}^{(2)}
=\frac{\hat\sigma^2}{1-\hat p},
\qquad
\bigl(\hat{\*\Omega}^{(2)}\bigr)^{-1}
=\frac{n}{n_1}
 \frac{\hat\lambda^{(1)}(\hat\sigma^{(1)})^2}
      {1-\hat p^{(1)}},
\qquad
\hat{\*\Lambda}^{(2)}
=
\frac{\hat{\*\Sigma}^{(2)}}
     {\hat{\*\Sigma}^{(2)}+\bigl(\hat{\*\Omega}^{(2)}\bigr)^{-1}}.
$$
The assumed consistency and bounds, together with $n/n_1\to\gamma_1^{-1}$, imply $\sL^2(\Pstar)$-consistency of $\hat{\*\Sigma}^{(2)}$ and $\bigl(\hat{\*\Omega}^{(2)}\bigr)^{-1}$, and hence of $\hat{\*\Lambda}^{(2)}$. This also holds when $\gamma_1=\infty$. Moreover, $0\le\hat{\*\Lambda}^{(2)}\le1$, so the density-ratio bound verifies Assumption~\ref{asu:apdx_bounded_est}. All conditions of Theorem~\ref{thm:est} are therefore satisfied.
\end{proof}

\subsection{Variance estimation with exchangeable conditional variance}
\label{subsec:apdx_example_var}
We consider improving variance estimation with source data under exchangeable conditional variance.

Let $X=(U,V)\sim\Pstar$ for covariates $U$ and response $V$. In this example, $K=2$, and we consider the partition $X_1=U$, $X_2=V$. The target is the variance of $V$,
$$\theta_0=\Var_{\Pstar}(V).$$
Write $m_0=\bE_{\Pstar}[V]$. Under a suitable nonparametric model $\sP$, the efficient influence function of $\theta_0$ at $\Pstar$ is
\begin{equation}
\label{eq:var_target_eif}
\vp(x;\Pstar)=(v-m_0)^2-\theta_0.
\end{equation}

We consider one source data under $\bQ^{(1)}_0$, which aligns with $\Pstar$ via the conditional variance of $V$ given $U$, i.e.,
$$\beta_0^{(1)}(u) = B^{(2)}_0(u) = \Var_{\bP_{0,2|1}}(V|U=u) = \Var_{\bQ^{(1)}_{0,2|1}}(V|U=u).$$
Under suitable nonparametric conditional models $\sP_{2|1}$ and $\sQ^{(1)}_{2|1}$, the respective conditional efficient influence functions of $\beta^{(1)}(\cdot)$ at $\Pstar$ and $\bQ^{(1)}_0$ are
\begin{equation}
\label{eq:var_conditional_eif}
\begin{aligned}
&G^{(2)}(u,v;\beta^{(1)}(u), \mu_0(u)) = \left[v-\mu_0(u)\right]^2 - \beta_0^{(1)}(u);\\
&g^{(1)}(u,v;\beta^{(1)}(u), \mu_0(u)) = \left[v-\mu_0^{(1)}(u)\right]^2 - \beta_0^{(1)}(u),
\end{aligned}
\end{equation}
where $\mu_0(u) = \bE_{\bP_{0,2|1}}[V|U=u]$ and $\mu_0^{(1)}(u) = \bE_{\bQ^{(1)}_{0,2|1}}[V|U=u]$ are the respective conditional mean of $V$ given $U$ on the target and source data.

Define
$$\tau_0(u)^2
:=\Var_{\bP_{0,2|1}}\left[(V-\mu_0(u))^2\mid U=u\right],\quad
\tau_0^{(1)}(u)^2
:=\Var_{\bQ_{0,2|1}^{(1)}}\left[\left(V-\mu_0^{(1)}(u)\right)^2\mid U=u\right].$$
Also, let
$$
\kappa_0(u) :=\bE_{\bP_{0,2|1}}\left[(V-\mu_0(u))^3\mid U=u\right],
\qquad
\*A_0^{(2)}(u):=\tau_0(u)^2+2[\mu_0(u)-m_0]\kappa_0(u).
$$

The efficiency and estimation results follow from our general theory.

\begin{theorem}
\label{thm:apdx_example_var_efficiency}
Suppose that there exist constants $C\in(0,\infty)$ and $c\in(0,1)$ such that
\begin{enumerate}
    \item[(i)] For all $u \in \sU$,
    $$ \bE_{\bP_{0,2|1}}[V^4\mid U=u] < C,
    \quad \tau_0(u)^2 > c;
    $$
    \item[(ii)]For all $u \in \sU$,
    $$
    \bE_{\bQ_{2|1}^{(1)}}[V^4\mid U=u] < C,
    \quad \bigl[\tau_0^{(1)}(u)\bigr]^2> c;
    $$
    \item[(iii)] For all $u \in \sU$, $\lambda_0^{(1)}(u) \in \left(c,c^{-1}\right)$.
\end{enumerate}
If $n_1/n\to\gamma_1\in(0,\infty]$, the semiparametric efficiency bound for estimating $\theta_0$ using all data is
\begin{equation}
\label{eq:var_efficiency}
\Var_{\Pstar}[\vp(X;\Pstar)]
-\bE_{\Pstar}\set{
\frac{\left[\*A_0^{(2)}(U)\right]^2}
{\tau_0(U)^2+\gamma_1^{-1}\lambda_0^{(1)}(U)
\left[\tau_0^{(1)}(U)\right]^2}}.
\end{equation}
\end{theorem}

\begin{proof}
The fourth-moment bounds imply conditional continuous pathwise differentiability and $\sL^2$-pathwise differentiability of the first two conditional moments. The identity
$$
\beta^{(1)}(\bP_{2|1})(u)
=\bE_{\bP_{2|1}}[V^2\mid U=u]
-\left\{\bE_{\bP_{2|1}}[V\mid U=u]\right\}^2,
$$
together with the uniformly bounded conditional means, gives the same smoothness properties for the conditional variance. The corresponding conditional efficient influence functions are given by \eqref{eq:var_conditional_eif}, with positive conditional variances. The moment bounds also ensure pathwise differentiability of $\theta_0$ with efficient influence function \eqref{eq:var_target_eif}.

It is straightforward to verify that
\begin{equation}
\notag
\begin{aligned}
\*A_0^{(2)}(u)
&=\tau_0(u)^2+2[\mu_0(u)-m_0]\kappa_0(u),\\
\*\Sigma_0^{(2)}(u)&=\tau_0(u)^2,\\
\*\Omega_0^{(2)}(u)^{-1}
&=\gamma_1^{-1}\lambda_0^{(1)}(u)
\left[\tau_0^{(1)}(u)\right]^2.
\end{aligned}
\end{equation}
Applying Theorem~\ref{thm:efficiency} yields \eqref{eq:var_efficiency}.
\end{proof}

\begin{theorem}
\label{thm:apdx_var_estimation}
Suppose that the conditions of Theorem~\ref{thm:apdx_example_var_efficiency}. Let $\hat{\theta}_n$ be a regular asymptotically linear target-data-only estimator with efficient influence function \eqref{eq:var_target_eif}. Suppose that the estimators of all unknown functionals are asymptotically uniformly bounded and $\sL^2$-consistent, and their rates satisfy the following conditions
\begin{enumerate}
    \item[(i)]
    $\max\set{
    \norm{\hat{\mu}-\mu_0}_{\sL^2(\Pstar)},
    \norm{\hat{\mu}^{(1)}-\mu_0^{(1)}}_{\sL^2(\bQ_0^{(1)})}}
    =\littleO_p(n^{-1/4});$
    \item[(ii)]
    $\norm{\hat{\lambda}^{(1)}-\lambda_0^{(1)}}_{\sL^2(\Pstar)} \times
    \max\set{
    \norm{\hat{\beta}^{(1)}-\beta_0^{(1)}}_{\sL^2(\Pstar)},
    \norm{\hat{\mu}^{(1)}-\mu_0^{(1)}}_{\sL^2(\bQ_0^{(1)})}}
    =\littleO_p(n^{-1/2}).$
\end{enumerate}
Further, suppose the estimated density ratio, $\hat{\tau}(u)^2$, and $\hat{\tau}^{(1)}(u)^2$ are asymptotically uniformly bounded away from zero. Then, the estimator \eqref{eq:est} 
is efficient with all data.
\end{theorem}

\begin{proof}
Throughout, we use the fact that the bounded density ratios imply equivalence of the target and source $\sL^2$ norms for marginal functions of $U$. 

We first validate Assumptions~\ref{asu:est_orthogonality}, \ref{asu:est_derivative}, and~\ref{asu:apdx_second_order}. For candidate functions $\beta^{(1)}$ and $\mu$,
$$
\bE_{\bP_{0,2|1}}
\left[G^{(2)}(U,V;\beta^{(1)},\mu)\mid U=u\right]
=\beta_0^{(1)}(u)-\beta^{(1)}(u)
+[\mu(u)-\mu_0(u)]^2.
$$
At the truth, the derivatives with respect to $\mu(u)$ and $\beta^{(1)}(u)$ are $0$ and $-1$, respectively. The same argument applies to the source distribution. The second-order remainders are therefore
$$
R_2(u)=[\hat\mu(u)-\mu_0(u)]^2,
\qquad
R_{(1)}(u)=[\hat\mu^{(1)}(u)-\mu_0^{(1)}(u)]^2.
$$
By condition~(i) and the bounded density ratios,
$$
\Pstar|R_2|+\Pstar|R_{(1)}|
\lesssim
\norm{\hat\mu-\mu_0}_{\sL^2(\Pstar)}^2
+\norm{\hat\mu^{(1)}-\mu_0^{(1)}}_{\sL^2(\bQ_0^{(1)})}^2
=\littleO_p(n^{-1/2}).
$$

Next, the moment bounds and uniform boundedness of the estimated functions give
\begin{equation}
\notag
\begin{aligned}
\norm{\hat G^{(2)}-G_0^{(2)}}_{\sL^2(\Pstar)}
&\lesssim
\norm{\hat\mu-\mu_0}_{\sL^2(\Pstar)}
+\norm{\hat\beta^{(1)}-\beta_0^{(1)}}_{\sL^2(\Pstar)}
=\littleO_p(1),\\
\norm{\hat g^{(1)}-g_0^{(1)}}_{\sL^2(\bQ_0^{(1)})}
&\lesssim
\norm{\hat\mu^{(1)}-\mu_0^{(1)}}_{\sL^2(\bQ_0^{(1)})}
+\norm{\hat\beta^{(1)}-\beta_0^{(1)}}_{\sL^2(\Pstar)}
=\littleO_p(1).
\end{aligned}
\end{equation}
Condition~(ii) then implies
$$
\norm{\hat\lambda^{(1)}-\lambda_0^{(1)}}_{\sL^2(\bQ_0^{(1)})}
\norm{\hat g^{(1)}-g_0^{(1)}}_{\sL^2(\bQ_0^{(1)})}
=\littleO_p(n^{-1/2}).
$$

Finally, use the plug-in estimators
\begin{equation}
\notag
\begin{aligned}
\hat{\*A}_0^{(2)}(u)
&=\hat\tau_0(u)^2+2[\hat\mu_0(u)-\hat{m}_0]\hat{\kappa}_0(u),\\
\hat{\*\Sigma}_0^{(2)}(u)&=\hat{\tau}_0(u)^2,\\
\hat{\*\Omega}_0^{(2)}(u)^{-1}
&=\frac{n}{n_1}\hat\lambda_0^{(1)}(u)
\left[\hat\tau_0^{(1)}(u)\right]^2.
\end{aligned}
\end{equation}
The assumed consistency and bounds, together with $n/n_1\to\gamma_1^{-1}$, imply $\sL^2(\Pstar)$-consistency of $\hat{\*\Sigma}^{(2)}$ and $\left(\hat{\*\Omega}^{(2)}\right)^{-1}$, and hence of $\hat{\*\Lambda}^{(2)}$. This also holds when $\gamma_1=\infty$. Moreover, the bounded numerator and denominator bounded away from zero imply $\norm{\hat{\*\Lambda}^{(2)}}_{\infty} = \bigO_p(1)$. This together with the estimated density-ratio bound verify Assumption~\ref{asu:apdx_bounded_est}. All conditions of Theorem~\ref{thm:est} are therefore satisfied.
\end{proof}
\end{document}